\documentclass[a4paper,11pt]{article}
\usepackage{jheppub} 
\usepackage{lineno}
\usepackage[dvipsnames]{xcolor}
\usepackage{amsthm}
\usepackage{subcaptionlite}
\usepackage{booktabs}
\usepackage{adjustbox}
\usepackage{float}
\usepackage{dsfont}

\newtheorem{theorem}{Theorem}[section]

\newtheorem{proposition}[theorem]{Proposition}
\newtheorem{corollary}[theorem]{Corollary}
\theoremstyle{definition}
\newtheorem{remark}[theorem]{Remark}
\newtheorem{example}[theorem]{Example}
\newtheorem*{example*}{Example}

\DeclareMathOperator{\tr}{tr}
\DeclareMathOperator{\dlog}{dlog}

\newcommand{\rd}{\mathrm{d}}

\newcommand{\CC}{\mathbb{C}}
\newcommand{\KK}{\mathbb{K}}
\newcommand{\PP}{\mathbb{P}}
\newcommand{\RR}{\mathbb{R}}

\title{\boldmath Nonlinear Algebra of Feynman Integrands}

\author{Sven F. Stawinski,}
\author{Bernd Sturmfels}
\affiliation{Max Planck Institute for Mathematics in the Sciences, Leipzig, Germany}

\emailAdd{sven.stawinski@mis.mpg.de, bernd@mis.mpg.de}

\abstract{
We study arrangements of hypersurfaces associated with Feynman integrals.
Nonlinear algebra sheds light on the geometries underlying the different  representations
of the integral. Our main focus lies on the critical points of the integrands. 
The general notion of propagator employed here includes the standard Feynman propagators in various sets of variables.
Arrangements of spheres, which arise in the one-loop case, serve as~our running example.
The Cayley-Feynman trick leads to Symanzik and Lee-Pomeransky polynomials in a unified general setting,
and it yields a correspondence theorem for critical points.

 The second focus of this paper is Landau analysis. 
 Tracking the critical points reveals the singularities of Feynman integrals.
 We show how this relates to the Landau equations.
 Combining these with our critical point equations creates a tension, which we resolve by
 introducing   loop-momentum propagators that are  dimensionally regulated.
   Our theory is applied to explain the relationship between
    Landau analysis in the Grassmannian  and Landau analysis from Lee-Pomeransky polynomials.
    This answers a question posed in \cite{Hollering:2026gjz}. 
    
The relationship between the Euler characteristic and the number of critical points (ML degree)
is delicate, in spite of Huh's Theorem for very affine varieties. This is discussed in an extended outlook.
        We also initiate a geometric study of the Baikov representation,
        revolving around the fact, first noted by Chen \cite{Chen:2023eqx},
        that Baikov polynomials are homaloidal.
}
\begin{document}
\maketitle

\flushbottom

\section{Introduction}

Feynman integrals \cite{Weinzierl:2022eaz} are the basic building blocks of perturbative quantum field theory (QFT). They are
of importance for both precision physics and for the study of formal properties of QFT. In the last few years,
the development of Feynman integral calculus has benefited greatly from connections to 
 areas of mathematics such as algebraic geometry and number theory. This rests on the
 realization that Feynman integrals fit naturally into the framework of \emph{(twisted) periods} \cite{blochGraphPolyMotive,Bogner:2007mn,Mastrolia:2018uzb}. 
Inspired by this  geometric viewpoint,
 one now derives  properties of the integrals by studying the algebraic varieties specified by the integrand. 

These varieties generally take the form of \emph{hypersurface arrangements}.
The integration variables are coordinates on the ambient space $\mathfrak{Y}$, and the hypersurfaces are 
defined by the zeros and poles of the integrand. Explicitly, if the integrand equals  $I=f_1^{\nu_1}\cdots f_m^{\nu_m}$ for some polynomials $f_1,\ldots ,f_m$ and some exponents $\nu_1,\ldots ,\nu_m$, then the associated  variety is
\begin{equation} \label{eq:Ux}
    \mathbb{F}_x\,\,=\,\,\mathfrak{Y} \setminus V(f_1\cdots f_m).
\end{equation}
Here $V(g)$ denotes the zero set of the polynomial $g$. The arrangement typically depends on a set of parameters $x$, the kinematic
variables, which we indicate by a subscript. They take values in some other algebraic variety  $\mathfrak{X}$.
This is the kinematic space for the integral.

An important point to note is that Feynman integrals admit many different representations
\cite[\S 2.5]{Weinzierl:2022eaz}.
 While the analytic relations between these representations are well understood, they give rise to seemingly very different arrangements.
  Looking at these geometries, it is not at all obvious that the different representations lead to the same answer. 

This paper explains how the different arrangements for Feynman integrals are related, focusing on critical points of the integrands. These are solutions in $\mathbb{F}_x$ to the equations
\begin{equation}
    \mathrm{dlog}(f_1^{\nu_1}\cdots f_m^{\nu_m})\,\,=\,\,0,
\end{equation}
for generic exponents $\nu_i$. The derivative $\mathrm{d}$ is taken with respect to the integration variables.

The critical points are a good target since they  encode valuable information about the Feynman integral, and yet are
 easy to approach with nonlinear algebra \cite{MS}.
   Their number is the \emph{maximum likelihood (ML) degree} \cite{cataneseMLDeg}, which
             often equals the absolute value of the Euler characteristic of $\mathbb{F}_x$.
      It indicates the complexity of a Feynman integral, as
 it counts the master integrals  \cite{Lee:2013hzt,Bitoun:2017nre,Duhr:2026elp}.
The critical points also play a key role in Landau analysis, i.e., for the study of the singularities of Feynman integrals. As the kinematical parameters $x$ vary in $\mathfrak{X}$, the arrangement $\mathbb{F}_x$ varies as well, and the critical points move around.

It was conjectured in \cite{Fevola:2023fzn} and proved in \cite{Matsubara-Heo:2025lrq} that
the Euler discriminant describes the Landau singularities in the Lee-Pomeransky representation.
The relation to critical points escaping to the boundary was used to compute Euler discriminants
in \cite[Algorithm~5]{Telen:2024sep}. The article \cite{Chestnov:2026mpo}
   turned the connection to critical points into an effective computational~tool.

We start in Section \ref{sec:props} by setting up the loop-momentum representation. 
This is done in a fairly general manner. We introduce a notion of \emph{propagator} that encompasses both the usual loop-momentum space propagators as well as propagators in other widely used variables, such as dual momenta, embedding-space variables, or momentum twistors.
This follows \cite[Definition 1]{Bitoun:2017nre}.
 All results in this paper are valid for this generalized notion and can be expressed immediately in any of these variables. 
Theorem~\ref{thm:mulm} underscores that the propagators in \eqref{eq:propDef}
   provide a mathematically interesting class of quadratic polynomials.

Section \ref{sec:cayleyFeynman} derives relationships between the critical points in different integral representations, starting from our generalized loop-momentum representation and moving to the Feynman and Lee-Pomeransky representations. 
Theorem \ref{th:critPtBijections} gives bijections for critical points in the various representations, but we will also highlight noteworthy mismatches.

The connection to Landau analysis is developed in Section \ref{sec:LandauAnalysis}. We explain how our approach via
escaping critical points relates to the more traditional formulation via the Landau equations. 
Namely, the limits of the critical points are solutions to these equations. 
We present a dictionary which links the two approaches.
One aim is to offer a point of entry to readers from mathematics who are unfamiliar with Landau~analysis.

Sections \ref{sec:Spheres} and \ref{sec:Grassmannian} present detailed case studies.
We begin with generic one-loop integrals. These correspond to arrangements of spheres
in complex affine space. We then turn to arrangements in
the Grassmannian $\mathrm{Gr}(2,4)$ or its products. Line incidences and  Schubert arrangements are
    relevant for $4$-dimensional Feynman integrals with massless propagators, and they arise in the amplituhedron geometry
     \cite{Arkani-Hamed:2017vfh}. The Grassmannian $\mathrm{Gr}(2,4)$ 
     is also the setting of recent work on Landau analysis in \cite{Hollering:2026gjz}.
     We carefully explain how this is related to the discriminants that are studied in \cite{Mizera:2021icv,Fevola:2023fzn}.
     This answers Question 1 in  \cite[\S 13]{Hollering:2026gjz}.

In Section \ref{sec:DimReg} we return to the discrepancies,
seen in Section \ref{sec:cayleyFeynman}, between the critical points in the different representations.
At first, the implications for Landau analysis seem confusing. 
We argue that the apparent mismatches arise
because we start off from loop momenta in an integer number of spacetime dimensions. 
Theorem \ref{thm:dimregBijections}
shows that, for a dimensionally regulated version of the loop-momentum representation, the critical points in all considered representations are in perfect bijection. Here, Landau analysis via escaping critical points manifestly yields the same results 
for all the Feynman integrands in Section~\ref{sec:cayleyFeynman}.

In Section \ref{sec:EulerCharacteristic} we shine some light on a subtlety that is ignored in the rest of the paper. 
Namely, the number of critical points can fail to agree with the Euler characteristic. It can even be infinite.
This provides complications for counting master integrals or for Landau analysis, and
 it is interesting to understand when exactly this happens. 
 We will make the problem explicit and review what is known. In particular, the well-established theorem
 due to Huh \cite{huhMLDeg} often does not apply, since the variety $\mathbb{F}_x$ need not be very affine. In Theorem \ref{thm:beyondhu} we offer a slight improvement. The section can be viewed as an extended outlook.

Section \ref{sec:Baikov} addresses the Baikov representation.
We explain the duality between the Baikov and Lee-Pomeransky polynomials
found by Chen \cite{Chen:2023eqx}.
This rests on the concept of homaloidal polynomials from algebraic geometry \cite{dolgachevHomaloidal}.
We initiate the geometric study of Baikov polynomials, starting from the one-loop case.
  Higher-loop Baikov geometry is left for future work.
   In Section \ref{sec:Conclusion} we draw our conclusions, and we suggest future directions.

\section{Generic Propagators}
\label{sec:props}

This is an article about the algebraic geometry of Feynman integrals. We will examine
different representations in \cite[\S 2.5]{Weinzierl:2022eaz} through the lens of nonlinear algebra \cite{MS}. 
The main object of study is the complement of certain hypersurfaces in affine or projective space, dictated by the integrand. We 
refer to these hypersurface complements as \emph{arrangements}.

The most natural arrangement associated with a Feynman integral consists of
the quadratic hypersurfaces defined by the propagators in the loop-momentum representation.
  While the concrete arrangement depends on the Feynman graph, it is a natural mathematical question what the generic arrangement looks like. From there one can then specialize to more specific scenarios that appear in the concrete application of interest. For 
 example, the arrangement of generic hyperplanes serves as a good proxy for the more special hyperplane arrangements appearing e.g., in recent studies of cosmological correlators \cite{Arkani-Hamed:2023kig,De:2023xue}.

In this section we propose such a definition (following \cite[Definition 1]{Bitoun:2017nre}), and we show how it encompasses the familiar propagators for different common choices of variables. We then start our study of critical points, namely  for the integrand in the loop-momentum representation. 
The ML degrees of generic propagator arrangements, shown in Tables \ref{tab:MLdegvalues} and \ref{tab:comparison},
lead to some interesting first discoveries. These are summarized in
Theorem \ref{thm:mulm}.

\subsection{Definition}

We now state our definition of a propagator. Let $Y$ be a $d\times \ell$ matrix of variables. Here $d$ represents the spacetime dimension and $\ell$ the loop number. The columns of $Y$ should be thought of as the loop momenta. 
A \emph{propagator} is any quadratic polynomial of the form
\begin{equation}
\label{eq:propDef}
    D(Y)\,=\,\tr(Y^TYQ)+2\tr(Y^TL)+C\, \,=\,\sum_{i,j=1}^\ell (Y^TY)_{ij}Q_{ij}+2\sum_{i=1}^d\sum_{j=1}^\ell Y_{ij}L_{ij}+C ,
\end{equation}
where $Q\in \KK^{\ell\times \ell}$, $L\in \KK^{d\times \ell}$ and $C\in \KK$ are parameters.\footnote{Without loss of generality we will always choose $Q$ to be symmetric.}
Here $\KK$ is a field. This is~usually
   the field $\mathbb{Q}(x)$ of rational functions in all external parameters, such as masses and momenta. 

The crux of our definition is the quadratic part  $\tr(Y^TYQ)$.
 It distinguishes propagators $D(Y)$ from arbitrary quadratic polynomials.
  Namely, the quadratic part 
   is a $\KK$-linear combination of the entries of the Gram matrix $Y^TY$. Here we leave implicit a choice of non-degenerate quadratic form $q$ on the $d$-dimensional column space of $Y$. We always write $Y^TY$ instead of $Y^TqY$. Our definition thus ensures that propagators are invariant under the orthogonal group with respect to $q$ (as long as the matrix $L$ transforms accordingly).

\begin{example}[$\ell=1$]
\label{ex:l1Props}
    We illustrate our definition in (\ref{eq:propDef})  for the case $\ell=1$.
    For simplicity, we set $q$ to be the identity. Furthermore we can set the $1\times 1$ matrix $Q$ to $Q=1$. 
    Here, a general propagator is a 
    quadratic polynomial in $d$ variables of the special form
    \begin{equation}
    \label{eq:genSphere}
        D(Y)\,\,=\,\,y_1^2+\cdots +y_d^2\,+\,2(l_1 y_1 +\cdots +l_d y_d)\,+\,C.
    \end{equation}
    This is the equation of a sphere with midpoint $(-l_1,\dots ,-l_d)$ and radius $(l_1^2+\dots +l_d^2-C)^{1/2}$. Hence, 
     propagators form a proper subspace of all quadrics, namely those defining spheres.
\end{example}

\subsection{Propagators from Feynman Graphs}

Let us now explicitly see how propagators familiar from physics fit into our definition. 
The forms that propagators take in various common choices of variables are all covered by \eqref{eq:propDef}.
  Section \ref{sec:cayleyFeynman} will develop the algebra for
     moving between different representations of Feynman integrands. This is usually presented in the momentum-space formulation 
     of propagators and integrals. While it is not difficult to perform the analogous steps in other variables, our 
     approach makes these parallels completely manifest. In particular, it provides definitions of Symanzik polynomials that can immediately be applied to any formulation. 
        To begin, we show how the usual momentum-space propagators fit into the definition \eqref{eq:propDef}.

\begin{example}[Momentum-space propagators]
\label{ex:momSpaceProps} Given a Feynman graph,
    we write the momentum $q_i$ running through a directed edge $i$ 
    in terms of the loop variables $Y$ as follows:
        \begin{equation}
    \label{eq:edgeMomGraph}
        q_i=Y\mathcal{C}_i+\mathcal{P}_i.
    \end{equation}
    Here $\mathcal{P}_i$ is the linear combination of external momenta  through the edge $i$ and $\mathcal{C}_i\in \mathbb{Z}^{\ell}$ is the $i$th column of the cycle basis matrix. This records the contribution of the $i$th edge to the $\ell$ loops of the graph, including orientation.
     See  e.g., \cite[\S 3.2]{Duhr:2026elp} for more details. From \eqref{eq:edgeMomGraph} we can conclude that the $i$th propagator $D_i(Y)=q_i^Tq_i-m_i^2$ is of the form \eqref{eq:propDef} with
    \begin{equation}
    \label{eq:rankone}
        Q_i\,=\,\mathcal{C}_i\mathcal{C}_i^T, \quad L_i\,=\,\mathcal{P}_i\mathcal{C}_i^T, 
        \quad C_i\,=\,\mathcal{P}_i^T\mathcal{P}_i-m_i^2.
    \end{equation}
    Note that $Q_i$ and $L_i$ have rank one and share a factor, i.e.~the matrix $\left( Q_i \,\,\, L_i^T\right)$ has rank~one.
\end{example}

Similarly, the propagators of a planar Feynman graph in dual momentum variables 
have the form  \eqref{eq:propDef}. Propagators in embedding space (see e.g., \cite{Simmons-Duffin:2012juh}) 
also fit into our definition. Another convenient way to express (massless) propagators in $d=4$ is via \emph{twistor variables}. In these variables, propagators define Schubert and incidence divisors in the Grassmannian $\mathrm{Gr}(2,4)$ or products thereof. 
We now show how these fit into our propagator definition.

\begin{example}[Propagators in momentum twistor space]
\label{ex:momentumtwistor}
As in \cite{Hollering:2026gjz},
we represent internal and external (dual) momenta by lines in $\PP^3$, i.e., points in the Grassmannian $\mathrm{Gr}(2,4)$. 
In the notation of Section \ref{sec:Grassmannian},
  we represent the internal and external lines by $2\times 4$ matrices 
\begin{equation}
\label{ex:YU1}
    Y_i=\begin{pmatrix}
        1 & 0 & y_{1i} & y_{2i} \\ 0 & 1 & y_{3i} & y_{4i}
    \end{pmatrix}, \qquad 
    U_i=\begin{pmatrix}
        1 & 0 & u_{1i} & u_{2i} \\ 0 & 1 & u_{3i} & u_{4i}
    \end{pmatrix}.
\end{equation}
The propagators in momentum twistor space are the $4 \times 4$-determinants
\begin{equation}
\label{eq:momTwistorProps}
    \langle Y_iU_j\rangle \,:=\, \det \begin{pmatrix}
        Y_i \\ U_j
    \end{pmatrix}, \quad \text{or} \quad \langle Y_iY_j\rangle \,:=\, \det \begin{pmatrix}
        Y_i \\ Y_j
    \end{pmatrix}.
\end{equation}
The former corresponds to an external edge in the dual Feynman graph, while the latter corresponds to an internal edge. 
We write $Y=(y_{ij})$ and use the quadratic form given by
\begin{equation}
  q \,\,=\,\,
  \mbox{\footnotesize \(
    \begin{pmatrix}
      0 &  0 &  0 & 1 \\
      0 &  0 & -1 & 0 \\
      0 & -1 &  0 & 0 \\
      1 &  0 &  0 & 0
    \end{pmatrix}
  \)}.
\end{equation}
The two polynomials in \eqref{eq:momTwistorProps} are propagators in the sense of (\ref{eq:propDef}).
For $ \langle Y_iU_j\rangle$ we use
\begin{equation}
    Q_{ij}^{\mathrm{ext}}=\frac{1}{2}e_ie_i^T, \quad 
    L_{ij}^{\mathrm{ext}}=-\frac{1}{2}
    \begin{pmatrix}
        u_{1j} & u_{2j} & u_{3j} & u_{4j} 
    \end{pmatrix}^Te_i^T, \quad 
    C_{ij}^{\mathrm{ext}}=u_{1j}u_{4j}-u_{2j}u_{3j}.
\end{equation}
Here $e_1,\dots e_\ell$ is the standard basis of $\KK^\ell$.
To write $\langle Y_iY_j\rangle$ in the form (\ref{eq:propDef}), we use
\begin{equation}
    Q_{ij}^{\mathrm{int}}=\frac{1}{2}(e_i-e_j)(e_i-e_j)^T, \quad
    L_{ij}^{\mathrm{int}}=0, \quad 
    C_{ij}^{\mathrm{int}}=0 .
\end{equation}
\end{example}

\smallskip

One common feature of all usual propagators coming from Feynman graphs is the property already noted in Example \ref{ex:momSpaceProps}. Namely the matrix $\left(\, Q_i \,\,\, L_i^T\,\right)$ is of rank one. This motivates to define a \emph{rank-one propagator} to be a propagator $D(Y)$ as in \eqref{eq:propDef} for which 
\begin{equation}
    \mathrm{rank}\begin{pmatrix} Q & L^T \end{pmatrix}=1.
\end{equation}
This holds for \underline{one} propagator. However, a Feynman integral
has many propagators, and their sum is a propagator too, but now of arbitrary rank.
In particular, the linear combination in (\ref{eq:summedProp}) is a propagator
over the field $\KK(a)$. Its matrix 
$(\, Q \, L^T\,)$ usually has rank~$\ell$.

Every propagator is a quadratic polynomial. We represent it by a symmetric matrix:
\begin{equation}
\label{eq:D(Y)}
    D(Y)=\begin{pmatrix}
        y & 1
    \end{pmatrix}\overline{D} \begin{pmatrix}
        y \\ 1
    \end{pmatrix} ,
\end{equation}
with $y=(y_{11}, \ldots, y_{1\ell},y_{21},\ldots, y_{d\ell})$. 
The symmetric $(d\ell+1)\times (d\ell+1)$ matrix in \eqref{eq:D(Y)}~equals 
\begin{equation}
\label{eq:nicematrix}
    \overline{D}\,\,=\,\,\begin{pmatrix}
        I_d\otimes Q & l^T \\ l & C
    \end{pmatrix}\,\,=\,\, \mbox{\small \(
    \begin{pmatrix}
    Q & \cdots & 0 & l_1^T \\
   \vdots & \ddots & \vdots & \vdots  \\
    0 & \cdots & Q & l_d^T  \\
   l_1 &\cdots & l_d & C  \,
\end{pmatrix}\)}.
\end{equation}
Here $I_d$ is the $d\times d$ identity matrix and $l_1,\dots ,l_d$ are the rows of $L$. The determinant of the matrix $\overline{D}$ takes a suggestive form. Namely, using the Schur complement we compute
\begin{equation}
\label{eq:propDetFactorization}
    \det \overline{D}\,\,=\,\,\det(Q)^{d-1} \cdot [C\det Q-\tr(L\,\mathrm{adj}(Q)L^T)].
\end{equation}
As we will see in Section \ref{sec:cayleyFeynman}, these two factors give rise to the Symanzik polynomials  \eqref{eq:symanzikPolys}.

\subsection{Critical Points}

Equipped with our general definition in (\ref{eq:propDef}),
 we now return to the arrangement in (\ref{eq:Ux}).
Given $m$ propagators $D_1,\ldots,D_m$, their
{\em loop-momentum space arrangement} is
\begin{equation}
\label{eq:loopMomArr}
    \mathbb{U}_x\,\,=\,\,\CC^{d\times \ell}\setminus V(D_1\cdots D_m) .
\end{equation}
The subscript $x$ highlights the dependence of $\mathbb{U}_x$ on the parameters of the propagators.
 
Many aspects of the arrangement $\mathbb{U}_x$ are of interest. In this paper we focus on one of them, namely the critical points. To $\mathbb{U}_x$ we associate the multivalued function
\begin{equation}
\label{eq:loopMomIntegrand}
    I_U\,\,=\,\,D_1^{-\nu_1}\cdots \,D_m^{-\nu_m} ,
\end{equation}
for generic exponents $\nu_1,\dots ,\nu_m \in \CC$. For us, $I_U$ is the Feynman integrand in the loop-momentum representation. In the context of algebraic statistics,
 the function $I_U$ is known as the \emph{likelihood function} of $\mathbb{U}_x$.\footnote{For  $I_U$ to only depend on the arrangement
 $\mathbb{U}_x$, the propagators should be irreducible polynomials.}
The critical points of $I_U$ are solutions to the equation
\begin{equation} \label{eq:dlog}
    \dlog I_U\,=\,0 ,
\end{equation}
where $\rd$ is the total derivative with respect to the $Y$ variables. 
Following \cite{cataneseMLDeg}, we refer to the number of critical points of $I_U$ as the \emph{maximum likelihood (ML) degree}
of $\mathbb{U}_x$.\footnote{This number should be counted with multiplicity. In Proposition \ref{prop:redCritPts} we will see that for arrangements of quadrics, such as $\mathbb{U}_x$, the critical points always have multiplicity $1$ for generic exponents.} This is denoted
 $\mathrm{MLdeg}(\mathbb{U}_x)$. We will throughout the paper assume that the ML degree is finite.  This is a non-trivial assumption and we will return to it in Section \ref{sec:EulerCharacteristic}.

As a warm-up, we consider the critical point equations for a single propagator ($m=1$). 
For generic parameters, the equation $\dlog D(Y)^{\nu}=0$ has the unique solution 
\begin{equation}
\label{eq:onePropCritPt}
    Y^*=-LQ^{-1}.
\end{equation}
 Plugging this back into the propagator $D(Y)$, we find that the critical value equals
\begin{equation}
\label{eq:onePropCritValue}
    D(Y^*)\,\,=\,\,C\,-\,\tr(LQ^{-1}L^T).
\end{equation}
Note that this is essentially the ratio of the two irreducible factors in \eqref{eq:propDetFactorization}.

The ML degree is closely related, but not always equal, to  the (signed) Euler characteristic $|\chi(\mathbb{U}_x)|$. 
The latter provides a measure for the number of master integrals in the associated family \cite{Lee:2013hzt,Bitoun:2017nre}.\footnote{While it often computes this number exactly, it generally only provides an upper bound, see e.g., \cite{Duhr:2026elp}.}
If $\mathbb{U}_x$ is a  very affine variety, then Huh's Theorem \cite{huhMLDeg} says that
ML degree and signed Euler characteristic are equal. This hypothesis is met if the ambient space of the arrangement is $(\CC^*)^n$ or if $m$ is sufficiently large. However, for small $m$ this hypothesis usually fails and the relationship between the two numbers is delicate. 
Since our focus is on algebraic aspects of the arrangement,
 we study the ML degree, using it as a proxy for the Euler characteristic. We will come back to this issue in Section \ref{sec:EulerCharacteristic}.

\subsection{Generic Arrangements}
\label{sec:genericarr}

We fix an arrangement of $m \geq 2$ generic propagators $D_1,\ldots,D_m$.
This means that the matrices $Q_i,L_i,C_i$ have real or complex entries which are generic over $\mathbb{Q}$. The ML degree of $\mathbb{U}_x$ 
is then a function only of the integers $\ell,d,m$.  We seek to determine that function. For starters, we show some values in Table \ref{tab:MLdegvalues}. The ML degrees were computed by solving the critical point equations numerically using \texttt{HomotopyContinuation.jl} \cite{HomotopyContinuation.jl} in \texttt{Julia} \cite{julia}.

\begin{table}[H]
\centering
\small
\setlength{\tabcolsep}{4pt}

\begin{subtable}[t]{0.49\textwidth}
\centering
\begin{tabular}{c|rrrrrr}
\toprule
$d \backslash m$ & 2 & 3 & 4 & 5 & 6 & 7 \\
\midrule
2 & 3 & 7 & 13 & 21 & 31 & 43 \\
3 & 3 & 7 & 15 & 29 & 51 & 83 \\
4 & 3 & 7 & 15 & 31 & 61 & 113 \\
5 & 3 & 7 & 15 & 31 & 63 & 125 \\
6 & 3 & 7 & 15 & 31 & 63 & 127 \\
7 & 3 & 7 & 15 & 31 & 63 & 127 \\
\bottomrule
\end{tabular}
\caption*{$\ell = 1$}
\end{subtable}%
\hfill
\begin{subtable}[t]{0.49\textwidth}
\centering
\begin{tabular}{c|rrrrrr}
\toprule
$d \backslash m$ & 2 & 3 & 4 & 5 & 6 & 7 \\
\midrule
2 & 5 & 19 & 55 & 131 & 271 & 505 \\
3 & 5 & 19 & 63 & 183 & 471 & 1093 \\
4 & 5 & 19 & 63 & 193 & 549 & 1445 \\
5 & 5 & 19 & 63 & 193 & 561 & 1553 \\
6 & 5 & 19 & 63 & 193 & 561 & 1567 \\
7 & 5 & 19 & 63 & 193 & 561 & 1567 \\
\bottomrule
\end{tabular}
\caption*{$\ell = 2$}
\end{subtable}

\bigskip

\begin{subtable}[t]{0.49\textwidth}
\centering
\begin{tabular}{c|rrrrrr}
\toprule
$d \backslash m$ & 2 & 3 & 4 & 5 & 6 & 7 \\
\midrule
2 & 7 & 37 & 147 & 471 & 1281 & 3067 \\
3 & 7 & 37 & 167 & 651 & 2225 & 6783 \\
4 & 7 & 37 & 167 & 681 & 2543 & 8715 \\
5 & 7 & 37 & 167 & 681 & 2585 & 9219 \\
6 & 7 & 37 & 167 & 681 & 2585 & 9275 \\
7 & 7 & 37 & 167 & 681 & 2585 & 9275 \\
\bottomrule
\end{tabular}
\caption*{$\ell = 3$}
\end{subtable}%
\hfill
\begin{subtable}[t]{0.49\textwidth}
\centering
\begin{tabular}{c|rrrrrr}
\toprule
$d \backslash m$ & 2 & 3 & 4 & 5 & 6 & 7 \\
\midrule
2 & 9 & 61 & 309 & 1251 & 4251 & 12559 \\
3 & 9 & 61 & 349 & 1711 & 7315 & 27747 \\
4 & 9 & 61 & 349 & 1781 & 8253 & 34929 \\
5 & 9 & 61 & 349 & 1781 & 8365 & 36609 \\
6 & 9 & 61 & 349 & 1781 & 8365 & 36777 \\
7 & 9 & 61 & 349 & 1781 & 8365 & 36777 \\
\bottomrule
\end{tabular}
\caption*{$\ell = 4$}
\end{subtable}

\caption{The ML degree of $\mathbb{U}_x$ for $m$ generic propagators with $\ell = 1,2,3,4$.
The rows of each table are indexed by the spacetime dimension $d$ and the columns are indexed by $m$.}
\label{tab:MLdegvalues}
\end{table}

It is instructive to compare these numbers in Table \ref{tab:MLdegvalues} to the ML degrees of other natural arrangements, such as the arrangements of quadrics or hyperplanes. In Table \ref{tab:comparison} we compare the ML degrees of arrangements of generic propagators for $\ell=1$ (i.e., spheres) with those of arrangements of $m$ generic quadrics and $m$ generic hyperplanes in $\mathbb{C}^d$.

Table \ref{tab:comparison} shows that propagators, while more complicated than
hyperplanes, behave much better than general quadrics.
The ML degree of an arrangement of $m$ generic hyperplanes in $\CC^d$ equals
  $\binom{m-1}{d}$ and hence vanishes for $d\geq m$, as seen in panel (c).
  Turning to panel (a),
       Theorem 1 of \cite{cataneseMLDeg}  tells us that the ML degree of an arrangement of
       $m$ generic quadrics in $\CC^d$ is the
       coefficient of $z^d$ in $(1-z)^d/(1-2z)^m$. This is the   \emph{Delannoy number}
\begin{equation}
     D(d,m-1) \quad =\sum_{k=0}^{\mathrm{min}(d,m-1)} \binom{d}{k} \binom{m-1}{k} \,2^k.
\end{equation}
For fixed $m$, this is a polynomial of degree $m-1$ in $d$, so 
the ML degree grows rapidly.

\begin{table}[H]
\centering
\footnotesize
\setlength{\tabcolsep}{2.5pt}

\begin{subtable}[t]{0.42\textwidth}
\centering
\begin{adjustbox}{max width=\linewidth}
\begin{tabular}{c|rrrrrr}
\toprule
$d \backslash m$ & 2 & 3 & 4 & 5 & 6 & 7 \\
\midrule
2 & 5  & 13  & 25  & 41   & 61   & 85    \\
3 & 7  & 25  & 63  & 129  & 231  & 377   \\
4 & 9  & 41  & 129 & 321  & 681  & 1289  \\
5 & 11 & 61  & 231 & 681  & 1683 & 3653  \\
6 & 13 & 85  & 377 & 1289 & 3653 & 8989  \\
7 & 15 & 113 & 575 & 2241 & 7183 & 19825 \\
\bottomrule
\end{tabular}
\end{adjustbox}
\caption{General quadrics}
\end{subtable}%
\hfill
\begin{subtable}[t]{0.29\textwidth}
\centering
\begin{adjustbox}{max width=\linewidth}
\begin{tabular}{c|rrrrrr}
\toprule
$d \backslash m$ & 2 & 3 & 4 & 5 & 6 & 7 \\
\midrule
2 & 3 & 7 & 13 & 21 & 31 & 43  \\
3 & 3 & 7 & 15 & 29 & 51 & 83  \\
4 & 3 & 7 & 15 & 31 & 61 & 113 \\
5 & 3 & 7 & 15 & 31 & 63 & 125 \\
6 & 3 & 7 & 15 & 31 & 63 & 127 \\
7 & 3 & 7 & 15 & 31 & 63 & 127 \\
\bottomrule
\end{tabular}
\end{adjustbox}
\caption{Spheres}
\end{subtable}%
\hfill
\begin{subtable}[t]{0.27\textwidth}
\centering
\begin{adjustbox}{max width=\linewidth}
\begin{tabular}{c|rrrrrr}
\toprule
$d \backslash m$ & 2 & 3 & 4 & 5 & 6 & 7 \\
\midrule
2 & 0 & 1 & 3 & 6 & 10 & 15 \\
3 & 0 & 0 & 1 & 4 & 10 & 20 \\
4 & 0 & 0 & 0 & 1 & 5  & 15 \\
5 & 0 & 0 & 0 & 0 & 1  & 6  \\
6 & 0 & 0 & 0 & 0 & 0  & 1  \\
7 & 0 & 0 & 0 & 0 & 0  & 0  \\
\bottomrule
\end{tabular}
\end{adjustbox}
\caption{Hyperplanes}
\end{subtable}

\caption{ML degree for generic arrangements of quadrics, spheres and hyperplanes in~$\mathbb{C}^d$.}
\label{tab:comparison}
\end{table}

Arrangements of spheres
(\ref{eq:genSphere}) provide a nice middle ground.
Here, the ML degrees stabilize at $2^m-1$  for $d\geq m-1$.
This stabilization of complexity is a characteristic feature of  propagators among all quadrics.
We saw this for $\ell \leq 4$ in Table \ref{tab:MLdegvalues}, and it holds for all $\ell$.

\begin{theorem} \label{thm:mulm}
For $d \gg m$, the ML degree for $m$ generic propagators
is independent of the spacetime dimension $d$.  It is a positive integer $\mu_{\ell,m}$ that
 depends only on $\ell$ and $m$.
 \end{theorem}
 
 \begin{example}[$m \leq 4$]
 If $m \leq 3$ then we find $\mu_{\ell,m} = (\ell+1)^m - \ell^m$.
 For $m \geq 4$ this quantity is an upper bound.
 For four propagators, we find $\mu_{\ell,4} =  (\ell+1)^4 - \ell^4 - 2 \binom{\ell+1}{3}$.
 For instance, we see $\mu_{4,4} = 5^4-4^4-20=349$ in the lower right panel in Table \ref{tab:MLdegvalues}. 
 \end{example}

\begin{proof}[Proof of Theorem \ref{thm:mulm}]
We use some facts that are derived later, in Section \ref{sec:cayleyFeynman}. We here simply state them. 
  The crucial fact is that the critical points of $I_U$ are in bijection with those of the integrand $I'_V$ in  \eqref{eq:redFeynmanIntegrand}.
This is justified by Corollary \ref{eq:critPtBijGeneric}. The two polynomials in \eqref{eq:redFeynmanIntegrand} are defined in \eqref{eq:symanzikPolys} in terms of some generic linear forms $C(a),L(a),Q(a)$. In particular, the second polynomial equals
 $\mathcal{F}(a) = C(a) {\rm det} (Q(a)) - {\rm tr}\bigl( {\rm adj}(Q(a)) R(a) \bigr)$,
 where $R(a) = L(a)^T L(a)$ is a symmetric $\ell \times \ell$ matrix whose entries are quadratic forms in~$a$. 
 
 For fixed $\ell,m$, when $d$ is large enough, the entries of $R(a)$ are generic quadratic forms. 
 We can thus view $R(a)$ as a biquadratic form
 in $\ell+m$ variables whose $\binom{\ell+1}{2} \binom{m+1}{2}$
 coefficients are generic complex numbers.
 We define $\mu_{\ell,m}$ as the number of critical points of $I_V'$ in that case.
 None of the ingredients in $I_V'$  depends on
 $d$. Hence $\mu_{\ell,m}$ has the desired property.
\end{proof}

\begin{remark} \label{rmk:stastny}
Theorem \ref{thm:mulm} holds verbatim under the hypothesis $d \geq m-1$.
That result, along with a formula for $\mu_{\ell,m}$, is the subject 
of a subsequent article in algebraic geometry. Our approach rests 
on the Chow ring in the space of {\em complete quadrics} in $\mathbb{P}^\ell$, where 
 the classes of $Q(a)$ and ${\rm adj}(Q(a))$ are multiplied with certain logarithmic  tangent Chern classes.
For instance, at two loops ($\ell=2$) we find $\mu_{2,m} = 2^{m-1}  (m^2-7m+26) - (m^2+5m+13)$.
\end{remark}

\section{The Cayley-Feynman Trick}
\label{sec:cayleyFeynman}

Our starting point in the previous section was the loop-momentum representation of a Feynman integral. However,
these integrals admit many other interesting representations.
We know from  \cite{Weinzierl:2022eaz}
 how to pass from one representation to another via some analytical tricks, but it remains  unclear how the geometry of the respective integrands is related. In this section we present first steps in that direction, by establishing concrete relationships between the critical points of the different integrands (Theorem \ref{th:critPtBijections}).
  We will however also encounter subtleties and mismatches between the different representations (Example \ref{ex:masslessKite2}).
 
\subsection{From Propagators to Symanzik Polynomials}

Our first goal is to derive the Feynman representation from the loop-momentum integrand.
In physics, one connects the two integrals analytically via the \emph{Feynman trick}, replacing a product of polynomials by their linear combination at the expense of integrations over the coefficients. We here show a purely algebraic relation between the
 critical point equations.

The relevant tool in nonlinear algebra is the \emph{Cayley trick}. This term was coined in~\cite{gkzBook}. 
The idea is that degenerations of a system of polynomial equations $f_1,\dots ,f_m$ in $\mathbb{C}^n$ are equivalent to degenerations of the single hypersurface $a_1f_1+\dots +a_mf_m$, taken together with the coordinate hyperplanes $a_i=0$, in the larger space $\mathbb{C}^n\times \PP^{m-1}$. Here $a_1,\dots ,a_m$ are the additional homogeneous coordinates. The Cayley trick is
an algebraic version of the Feynman trick. We here suggest the term \emph{Cayley-Feynman trick}.
 See also \cite[\S 3.A]{Kapranov:2026ohe}.

On the level of critical points, the Cayley-Feynman trick works as follows. Let $f_1,\dots ,f_m$ be polynomials in 
the variables $y_1,\dots ,y_n$. The ML degree of the hypersurface arrangement  (\ref{eq:Ux})
 is the number of solutions to the critical point equations for generic $\nu_1,\dots ,\nu_m \in \CC$:
 \begin{equation}
\label{eq:critPtEqsGenArrangement}
    \sum_{i=1}^m \frac{\nu_i}{f_i}\,\rd f_i\,\,=\,\,0.
\end{equation}
The Cayley-Feynman trick posits that the solutions to \eqref{eq:critPtEqsGenArrangement} are in bijection with the solutions to the critical point equations of an arrangement in the larger space $\CC^n\times \PP^{m-1}$.
The arrangement is given by the $m$ coordinate hyperplanes $a_i = 0$, plus one new hypersurface
\begin{equation}
    \mathcal{L}(a,y) \,\,:=\,\, a_1f_1(y)+\dots +a_mf_m(y)\,\,=\,\,0.
\end{equation}

To find the critical points of the new arrangement in $\CC^n\times \PP^{m-1}$, we consider the new integrand 
$\,a_1^{\nu_1}\cdots a_m^{\nu_m} \mathcal{L}(a,y)^{-\nu}\,$ with $\nu=\nu_1+\dots +\nu_m$.
Its critical point equations are
\begin{equation}
\label{eq:critPtsEqsGenCayleyFeyn}
    \frac{\nu_j}{a_j}-\frac{\nu\, f_j(y)}{\mathcal{L}(a,y)}\,=\,\,0 \quad\text{for $j=1,\dots ,m$},
    \qquad {\rm and} \qquad \sum_{i=1}^m a_i  \,\rd f_i \, = \, 0.
\end{equation}
We solve the left equation for $a_j$. This shows
that every critical point $(y^*,a^*)$ satisfies
\begin{equation}
\label{eq:cayleyFeynmanBij}
\qquad   \qquad  a_j^* \,\,=\,\, \frac{\nu_j}{f_j(y^*)} 
\qquad \hbox{(after projective rescaling).}
    \end{equation}
 Note that $f_j(y^*)\neq 0$, since $\nu_j\neq 0$. Plugging \eqref{eq:cayleyFeynmanBij} into the right equation of \eqref{eq:critPtsEqsGenCayleyFeyn} recovers the critical point equations \eqref{eq:critPtEqsGenArrangement} of 
 the integrand $f_1^{\nu_1} \cdots f_m^{\nu_m}$.
   This shows that the critical points of the original and the new arrangement are in bijection with the map 
   given by~\eqref{eq:cayleyFeynmanBij}.

While the Cayley-Feynman trick is completely general, we now apply it to our setting, namely to the
 Feynman integrand $I_U$ in (\ref{eq:loopMomIntegrand}). We fix an arrangement of $m$ propagators
\begin{equation}
\label{eq:propDi}
\qquad    D_i(Y)\,\,=\,\,\tr(Y^TYQ_i)\,+\,2\tr(Y^TL_i)\,+\,C_i \qquad {\rm for} \,\,\, i = 1,\ldots,m.
\end{equation}
Here $Q_i,L_i,C_i$ are parameters as before.
According to the Cayley-Feynman trick,
the critical points of the given integrand $I_U$ are in bijection with those of the new integrand
\begin{equation}
\label{eq:hybridRep}
    I_T\,\,=\,\,a_1^{\nu_1}\cdots \,a_m^{\nu_m}\,\mathcal{L}(a,Y)^{-\nu}.
\end{equation}
This gives a \emph{hybrid representation} of the Feynman integral. It
defines the new arrangement
\begin{equation}
\label{eq:TArr}
    \mathbb{T}_x\,\,=\,\,\bigl(\CC^{d\times\ell}\times \PP^{m-1} \bigr)\setminus V(a_1\cdots a_m \mathcal{L}(a,Y)).
\end{equation}
The nonlinear hypersurface on the right is the linear combination of the given propagators:
\begin{equation}
\label{eq:summedProp}
    \mathcal{L}(a,Y)\,\,=\,\,a_1D_1(Y)+\dots +a_mD_m(Y).
\end{equation}
This is again a propagator according to our definition (\ref{eq:propDef}). Its parameters are given by
\begin{equation}
\label{eq:summedPropParams}
    Q(a)\,=\,\sum_{i=1}^m a_iQ_i, \quad L(a)\,=\,\sum_{i=1}^m a_iL_i, \quad C(a)\,=\,\sum_{i=1}^m a_iC_i.
\end{equation}
While the $D_i$ are often rank-one propagators, the propagator 
$\mathcal{L}(a,Y)$ is more general.

The bijection between the critical points of $I_U$ in $\mathbb{U}_x$ and of $I_T$ in $\mathbb{T}_x$ is given by \eqref{eq:cayleyFeynmanBij}:
\begin{equation}
\label{eq:hybridCritPtBij}
    a_i^*\,=\,\frac{\nu_i}{D_i(Y^*)}  \quad {\rm for} \quad i=1,\dots ,m.
\end{equation}
The critical point equations of \eqref{eq:hybridRep} with respect to $Y$ are those of a single propagator.
Each critical point $(a^*,Y^*)$ of the integrand $I_T$ with $\det Q(a^*)\neq 0$ thus satisfies (cf.~\eqref{eq:onePropCritPt})
\begin{equation}
\label{eq:critPtYElim}
    Y^*\,=\,-L(a^*)Q(a^*)^{-1}.
\end{equation}
 We now plug this matrix back into the critical point equations. From \eqref{eq:onePropCritValue} we infer
 \begin{equation} \label{eq:LaY}
    \mathcal{L}(a^*,Y^*)\,\,=\,\,\frac{C(a^*)\det Q(a^*)\,-\,\tr \bigl(\,L(a^*)\,\mathrm{adj}(Q(a^*))\,L(a^*)^T\,\bigr)}{\det Q(a^*)}.
\end{equation}
The denominator and numerator yield the two Symanzik polynomials \cite[eq.~(2.157)]{Weinzierl:2022eaz} for our notion of propagators.
They are homogeneous in $a$ of degree $\ell$ and $\ell+1$, respectively:
\begin{equation}
\label{eq:symanzikPolys}
    \mathcal{U}(a)\,=\,\det Q(a), \qquad \mathcal{F}(a)\,=\,C(a)\det Q(a)-\tr(L(a)\mathrm{adj}(Q(a))L(a)^T).
\end{equation}
Thus the critical value in (\ref{eq:LaY})  equals
$    \mathcal{L}(a^*,Y^*)=\mathcal{F}(a^*) / \mathcal{U}(a^*)$.
Using this, the remaining critical point equations for $I_T$ 
in (\ref{eq:hybridRep}) are those stemming from our next integrand
\begin{equation}
\label{eq:redFeynmanIntegrand}
    I'_V\,\,=\,\,a_1^{\nu_1} \cdots a_m^{\nu_m}\,\mathcal{U}(a)^{\nu}\,\mathcal{F}(a)^{-\nu}.
\end{equation}
This expression is homogeneous in $m$ variables, and it is associated to the arrangement
\begin{equation}
\label{eq:feynmanRepArr}
    \mathbb{V}_x\,\,=\,\,\PP^{m-1}\setminus V \bigl( a_1\cdots a_m \,\mathcal{U}(a)\mathcal{F}(a) \bigr). 
\end{equation}
Note however that $I'_V$ is not the general likelihood function on $\mathbb{V}_x$ 
because the exponents of $\mathcal{U}(a)$ and $\mathcal{F}(a)$ sum to zero. Furthermore, the exponents of $I_V'$ are not the usual ones appearing in the Feynman representation. The general likelihood function of $\mathbb{V}_x$ equals
\begin{equation}
\label{eq:feynmanIntegrand}
    I_V\,\,=\,\, a_1^{\nu_1}\cdots a_m^{\nu_m}\,\mathcal{U}(a)^{\nu-(\ell+1)\mu}\,\mathcal{F}(a)^{-\nu+\ell\mu},
\end{equation}
where $\mu$ is an additional parameter. In the usual Feynman representation, we have $\mu=d/2$.

\subsection{The Lee-Pomeransky Polynomial}

Starting from the integrand $I_V$, we now apply the Cayley-Feynman trick once more, 
namely to the polynomials $\mathcal{U}$ and $\mathcal{F}$. 
This leads us to the  critical point equations of the integrand
\begin{equation}
\label{eq:lpIntegrand}
    I_W\,\,=\,\,a_0^{\lambda}a_1^{\nu_1}\cdots a_m^{\nu_m}\,\mathcal{G}(a)^{-\mu}.
\end{equation}
Here we abbreviate $\lambda=(\ell+1)\mu-\nu$, and we introduce the \emph{Lee-Pomeransky polynomial}
\begin{equation}
\label{eq:LPpoly}
    \mathcal{G}(a)\,\,=\,\,a_0\,\mathcal{U}(a)\,+\,\mathcal{F}(a).
\end{equation}
For details on this rewriting step see \cite[\S 3]{Fevola:2023fzn}. The identification of critical points is given~by
\begin{equation}
\label{eq:LPCritPtBij}
    a_0^*\,\,=\,\,\frac{\lambda}{\mu-\lambda}\frac{\mathcal{F}(a^*)}{\mathcal{U}(a^*)}.
\end{equation}
Our final  arrangement is that associated with the Lee-Pomeransky polynomial:
\begin{equation}
\label{eq:Warrangement}
    \mathbb{W}_x\,\,=\,\,\PP^m\setminus V(a_0a_1\cdots a_m \mathcal{G}(a)).
\end{equation}
We  combined the projective coordinates $a_1,\dots ,a_m$ with an affine coordinate $a_0$ for the additional $\PP^1$ factor from the Cayley-Feynman trick to get projective coordinates on $\mathbb{W}_x$.

\begin{example}[Massless two-dimensional kite]
\label{ex:masslessKite1}
    We show the computation of the Symanzik and Lee-Pomeransky polynomials in a concrete example,
    namely the two-dimensional massless kite integral. For this, we set $d=\ell=2$, and we introduce the $m=5$ propagators
    \begin{equation}
    \label{eq:kite5}
        D_1=y_1^2, \quad D_2=y_2^2, \quad D_3=(y_1-y_2)^2, \quad D_4=(y_1-p)^2, \quad D_5=(y_2-p)^2.
    \end{equation}
    Here $y_1,y_2$ are the columns of the $2\times2$ matrix $Y = (y_{ij}) $, and $p\in \CC^2$ is a vector of parameters. We 
    use     the standard Euclidean quadratic form. So, for instance, $y_1^2=y_{11}^2+y_{21}^2$.
    
    This Feynman integral 
     is somewhat pathological for two reasons. First, it has trivial kinematic dependence as it depends on a single scale. Second, it does not converge for $d=2$. We could resolve both issues by adding masses. This would complicate the analysis,
    but not change the conclusions of this and the next
         Example \ref{ex:masslessKite2}. We thus stick with (\ref{eq:kite5}).
         
    We begin by reading off the parameters $Q_i,L_i,C_i$ for all five propagators. For instance,
    \begin{equation}
    \begin{aligned}
        Q_3&= \mbox{\footnotesize \( \begin{pmatrix}
            \phantom{-}1 & -1 \\ -1 & \phantom{-}1
        \end{pmatrix}\)}, \quad &  L_3&=0, \quad & C_3&=0, \quad \text{and} \\
        Q_4&=  \mbox{\footnotesize \( \begin{pmatrix}
            1 & 0 \\ 0 & 0
        \end{pmatrix}\)},  \quad & L_4&= -\mbox{\footnotesize \(\begin{pmatrix}
            p_1 & 0 \\ p_2 & 0
        \end{pmatrix}\)}, \quad & C_4&\,=\,p^2=p_1^2+p_2^2        , 
    \end{aligned}
    \end{equation}
    From these parameters we compute the Symanzik polynomials as in \eqref{eq:symanzikPolys}. They are
        \begin{equation}
    \begin{split}
    \label{eq:kiteSymanzikPolys}
        \mathcal{U}(a)&\,=\,
a_1 a_2 + a_1 a_3 + a_1 a_5 + a_2 a_3 + a_2 a_4 + a_3 a_4 + a_3 a_5 + a_4 a_5,       \\  
        \mathcal{F}(a)&\,=\,  
 p^2\left[a_1a_4(a_2+a_5)+a_2a_5(a_1+a_4)+a_3(a_1+a_2)(a_4+a_5) \right].
    \end{split}
    \end{equation}
    The Lee-Pomeransky polynomial
$   \mathcal{G}(a)=a_0\,\mathcal{U}(a)+\mathcal{F}(a)$ is a cubic form in six variables.
\end{example}

\subsection{Bijections of Critical Points}

We recap the findings of Section~\ref{sec:cayleyFeynman} so far. 
Starting from loop-momentum propagators, we derived the hybrid, Feynman and Lee-Pomeransky representations.
This was done by manipulating the critical point equations. No analytic steps with~integrals were performed.
We found explicit correspondences between the critical points of the different integrands. 
However, not all  sets of critical points are in bijection. 
This will be shown in Example \ref{ex:masslessKite2}.

There are two concrete mismatches for the ML degrees in our derivation. The first arose in the map  \eqref{eq:critPtYElim} between the hybrid representation and the reduced  Feynman integrand  $I_V'$. 
A critical point $(a^*,Y^*) \in \mathbb{T}_x$ of the integrand $I_T$ has a counterpart
 in $\mathbb{V}_x$ only if  $\,\mathcal{U}(a^*) =  {\rm det}\, Q(a^*) $ is nonzero.
 For that reason,  $I_V'$ can have fewer critical points than $I_U$.
 
The second mismatch occurs between $I_V'$ and the true Feynman integrand $I_V$. Only the latter matches
 the Lee-Pomeransky integrand $I_W$.  
  The point is that the critical point equations (\ref{eq:dlog})
   depend only on the exponents $\nu_1,\dots ,\nu_m$.
  We are lacking one degree of freedom to match the number of exponents of the general likelihood function
  $I_V$ of $\mathbb{V}_x$.  For that we had to introduce another
     exponent $\mu$, i.e., we had to deform $I_V'$ to $I_V$. In general, this can increase the ML degree, since 
     critical points of $I_V$ can escape to the boundary for $\mu\rightarrow 0$. Thus the number of critical points of $I_V'$ can also be less than that of $I_V$ and $I_W$.

We summarize our discussion in a  theorem. This is our main result in Section~\ref{sec:cayleyFeynman}.

\begin{theorem}
\label{th:critPtBijections}
We have the following bijections between sets of critical points:
\begin{equation}
\label{eq:critPtBijections}
    \mathrm{Crit}(I_U)\,\simeq \,\mathrm{Crit}(I_T), \quad 
    \mathrm{Crit}(I_T)\cap \{\mathcal{U}(a)\neq 0\} \,\simeq\, \mathrm{Crit}(I_V'), \quad 
    \mathrm{Crit}(I_V)\simeq \mathrm{Crit}(I_W).
\end{equation}
The bijections are given in \eqref{eq:hybridCritPtBij}, \eqref{eq:critPtYElim} and \eqref{eq:LPCritPtBij}, respectively. In particular, we have
\begin{equation}
    \mathrm{MLdeg}(\mathbb{U}_x)\,=\,\mathrm{MLdeg}(\mathbb{T}_x), \quad 
    \mathrm{MLdeg}(\mathbb{V}_x)\,=\,\mathrm{MLdeg}(\mathbb{W}_x).
\end{equation}
\end{theorem}

The following example shows that all three sets in \eqref{eq:critPtBijections} can have different cardinalities.

\begin{example}[Massless two-dimensional kite]
\label{ex:masslessKite2}
    We return to the arrangement in Example \ref{ex:masslessKite1}.
        The critical point equations in the loop-momentum representation have four solutions, i.e., $\mathrm{MLdeg}(\mathbb{U}_x)=4$. 
        We display them for the specialization
         $\nu_1 = \cdots = \nu_5 = 1$. For this, no critical points escape, and all of our conclusions would hold for generic $\nu_i$. 
                  Our choice allows for simple  formulas. 
         The critical points are the $2 \times 2$ matrices (with $\Tilde{p}=(-p_2,p_1)^T$)
    \begin{equation}
    \begin{aligned}
    \label{eq:kiteLoopMomCritPts}
        Y_1^*& =\begin{pmatrix} \frac{p}{2}+ \frac{i\sqrt{5}}{10}\Tilde{p} \, &\,\frac{p}{2}-\frac{i\sqrt{5}}{10}\Tilde{p} \end{pmatrix}, \qquad &
        Y_2^*& =\begin{pmatrix} \frac{p}{2}- \frac{i\sqrt{5}}{10}\Tilde{p} \,&\, \frac{p}{2}+\frac{i\sqrt{5}}{10}\Tilde{p} \end{pmatrix}, \\
        Y_3^*&=\begin{pmatrix} \frac{5+\sqrt{5}}{10}p \,&\,\,
        \frac{5-\sqrt{5}}{10}p    \end{pmatrix}, \qquad &
        Y_4^*&=\begin{pmatrix} \frac{5-\sqrt{5}}{10}p \,&\,\,
        \frac{5+\sqrt{5}}{10}p    \end{pmatrix}.
    \end{aligned}
    \end{equation}
    Using  \eqref{eq:hybridCritPtBij}, we compute the associated critical points   $(Y^*_i,a_i^*)$
    in $\mathbb{T}_x$. We find
        \begin{equation}
    \begin{matrix}
        & a_1^*\,=\,a_2^*\,=\,[1:1:-1:1:1], \qquad \qquad  \qquad  \quad\\
        & a_3^*= \left[ 3-\sqrt{5}: 3+\sqrt{5}: 2 : 3+\sqrt{5} : 3-\sqrt{5}\right], \\
        & a_4^*= \left[ 3+\sqrt{5} : 3-\sqrt{5} : 2 : 3-\sqrt{5} : 3+\sqrt{5}\right]. \end{matrix}
\end{equation}
These satisfy
$ \,\mathcal{U}(a_1^*)=\mathcal{U}(a_2^*)=0 \,$ and $\, \mathcal{U}(a_3^*)=\mathcal{U}(a_4^*)\neq 0$.
The first two critical points do not carry over to the reduced Feynman representation in 
(\ref{eq:redFeynmanIntegrand}).
A computation verifies that the integrand $I_V'$ has only two critical points, which are precisely $a_3^*$ and $a_4^*$.

    The Feynman integrand $I_V$ 
     in \eqref{eq:feynmanIntegrand}
     has three critical points
     that now depend on $\mu$:
\begin{small}    \begin{equation}
      \label{eq:kiteFeynmanCritPts}
        \begin{split}
      \tilde{a}_1^*&= \left[1:1:\frac{1}{\mu-1}:1:1\right], \qquad \quad
        \tilde{a}_2^*=\left[1:\frac{1+\Delta}{1-\Delta} : \frac{3-2\mu}{2}(1+\Delta) : \frac{1+\Delta}{1-\Delta} : 1 \right], \\
                     \tilde{a}_3^*&=\left[1:\frac{1-\Delta}{1+\Delta} : \frac{3-2\mu}{2}(1-\Delta) : \frac{1-\Delta}{1+\Delta} : 1 \right] ,
           \quad {\rm with} \quad \Delta=\sqrt{\frac{2\mu^2-5\mu+5}{(3-\mu)(3-2\mu)}}.
    \end{split}  
    \end{equation} \end{small}
    For     $\mu\rightarrow 0$, the point $\tilde{a}_1^*$ escapes from $\mathbb{V}_x$,
        while $ \tilde{a}_2^*,  \tilde{a}_3^* $    converge to  the critical points
           $a_3^*, a_4^* $ of $I_{V}'$.
       The observation
        $\tilde{a}_1^* \rightarrow a_1^*=a_2^*$ seems to be an accident rather than a general fact.
          Finally, we can use  \eqref{eq:LPCritPtBij} to find 
                   the critical points of the Lee-Pomeransky integrand $I_W$:
          \begin{equation}
        (\tilde{a}_1^*)_0=\frac{p^2(3\mu-5)}{5-2\mu}, \quad 
        (\tilde{a}_2^*)_0=-\frac{p^2(3-\mu)}{2}(1+\Delta), \quad 
        (\tilde{a}_3^*)_0=-\frac{p^2(3-\mu)}{2}(1-\Delta).
    \end{equation}
    In conclusion, for our kite example, the cardinalities of the three sets in \eqref{eq:critPtBijections}
    are ${\bf 4}, {\bf 2}, {\bf 3}$.    
\end{example}

\begin{remark} \label{rmk:lowrank}
The formula \eqref{eq:critPtYElim} implies that
the rank of $Y^*$ equals the rank of $L(a^*)$, provided $\mathcal{U}(a^*) \not=0$.
This explains why the matrices $Y_3^*$ and $Y_4^*$  in (\ref{eq:kiteLoopMomCritPts}) have rank one.
\end{remark}

It is natural to wonder if such mismatches only appear in special situations or whether they also happen generically. 
Our next result says the mismatch between $\mathrm{Crit}(I_T)$ and $\mathrm{Crit}(I_V')$ indeed only appears in special scenarios.
By contrast, the mismatch between $\mathrm{Crit}(I_V')$ and $\mathrm{Crit}(I_V)$ is a generic feature, 
as we will see explicitly for $\ell=1$ in Section \ref{sec:Spheres}.

\begin{corollary}
\label{eq:critPtBijGeneric} 
Fix an arrangement that is generic in the sense of
Subsection \ref{sec:genericarr}.
Then
     the integrand $I_T$ has no critical points in $\mathbb{T}_x$ with $\mathcal{U}(a^*)=0$. Hence we have the bijections
    \begin{equation}
         \mathrm{Crit}(I_U)\,\simeq\, \mathrm{Crit}(I_T)\,\simeq \,\mathrm{Crit}(I_V').
    \end{equation}
\end{corollary}

\begin{proof}
    Consider the critical point equations of $I_T$ in the chart $\{a_m=1\}$. They are
        \begin{equation} \label{eq:CPE}
\!        YQ(a)+a_1L_1+\cdots +a_{m-1}L_{m-1}+L_m=0 \quad {\rm and} \quad a_iD_i(Y)=\frac{\nu_i}{\nu_m}D_m(Y)\,\,\,
        {\rm for}\, \,\, i < m. 
    \end{equation}
     Let us try to solve for the parameters of the propagators in terms of the critical point.
     The above equations determine the $d\ell+m-1$ parameters $L_m$ and $C_1,\dots ,C_{m-1}$ uniquely in terms of the $d\ell+m-1$ degrees of freedom of a critical point $(a^*,Y^*)$. The remaining parameters $Q_1,\dots ,Q_m,L_1,\dots ,L_{m-1},C_m$
     can be chosen freely. What we described is a 
           parametrization of the likelihood correspondence.
            If we now further impose that 
    \begin{equation}
        \mathcal{U}(a^*)=\det(a_1Q_1+\dots +a_{m-1}Q_{m-1}+Q_m)=0,
    \end{equation}
    then this implies a non-trivial constraint on the parameters in our parametrization.
    For generic parameters, the equations (\ref{eq:CPE}) have no
         solutions that also satisfy $\mathcal{U}(a^*)=0$. 
\end{proof}

We note that the relations in Theorem  \ref{th:critPtBijections} also hold for
 the Euler characteristics of the various arrangements. Since our focus is on nonlinear algebra rather than topology,
 we here only present the statement. A proof of the relations can be found in Appendix \ref{app:proofEulerCharRels}.

\begin{theorem}
\label{th:eulerCharRelations}
The Euler characteristics of the arrangements $\mathbb{U}_x$, $\mathbb{T}_x$, $\mathbb{V}_x$ and $\mathbb{W}_x$ satisfy
\begin{equation}
\label{eq:eulerCharRelations}
    \chi(\mathbb{T}_x)\,=\,(-1)^{m-1}\chi(\mathbb{U}_x) , \quad
     \chi(\mathbb{W}_x)\,=\,-\chi(\mathbb{V}_x), \quad \chi(\mathbb{T}_x)\,=\,(-1)^{d\ell}\chi(\mathbb{V}_x)
     \,+\,\chi(\mathcal{Q}_x),
\end{equation}
where $  \mathcal{Q}_x=\{(a,Y)\in \mathbb{T}_x : \mathcal{U}(a)=0\}$.
\end{theorem}

\section{Landau Analysis}
\label{sec:LandauAnalysis}

The ML degree is an interesting algebraic quantity associated with any given arrangement.
On the physics side, it is significant for Landau analysis, 
that is, for
 the study of the singularities of Feynman integrals. In this section we develop this observation further, and we make the connection to the more traditional notion of Landau analysis more precise. 
We provide a dictionary that reformulates Landau analysis in terms of critical points. 

\subsection{The Euler Discriminant}

The goal of Landau analysis is to predict the singularities of Feynman integrals  from singularities of the integrand. While traditionally this amounted to finding solutions to the Landau equations \cite{Landau:1959fi}, it has recently been shown that the singularities of a Feynman integral are captured precisely by the \emph{Euler discriminant} \cite{Matsubara-Heo:2025lrq}; see also \cite[Conjecture 3.6]{Fevola:2023fzn}.

The Euler discriminant is a polynomial in the parameters of an arrangement that vanishes when the Euler characteristic 
drops below its generic value. See \cite{esterovEulerDiscr, Fevola:2023fzn,Matsubara-Heo:2025lrq} for precise definitions. 
In practice, the most useful way to detect this drop
 is via the relation of the Euler characteristic to the ML degree. This relation was used with great success in
  \cite{Chestnov:2026mpo}  for computing the large Euler discriminants 
  arising from many Feynman integrals. 
  
  We will discuss the relation between the Euler characteristic and the ML degree in Section \ref{sec:EulerCharacteristic}. 
  For now we  simply use this as motivation to define the Euler discriminant as follows. 
  Let $\mathbb{F}_x$ be an arrangement of hypersurfaces (not necessarily propagators),
  which depend on some parameters $x\in \mathfrak{X}$.
  We now assume that the kinematic space $\mathfrak{X}$ is an irreducible affine variety 
whose coordinate ring is a unique factorization domain.
This includes the standard case when $\mathfrak{X}$ is an affine-linear space. We consider the subvariety
\begin{equation}
    \nabla(\mathbb{F}_x)\,\,=\,\,\overline{\bigl\{x\in \mathfrak{X}\,\,|\,\,\mathrm{MLdeg}(\mathbb{F}_x)<M^* \bigr\}} .
\end{equation}
The bar denotes the Zariski closure, i.e.~the smallest algebraic variety containing the set. 
We also set $M^*=\mathrm{MLdeg}(\mathbb{F}_{x_0})$ for $x_0\in \mathfrak{X}$ generic. 
The  \emph{Euler discriminant} is the unique squarefree polynomial $\Delta(\mathbb{F}_x)$ which vanishes on
the codimension one components of $\nabla(\mathbb{F}_x)$.  

At this point we need to make an important comment. 
It can happen that the critical locus is not zero-dimensional, i.e., the ML degree is infinite.
 Throughout this paper, we assume that this does not happen. Moreover, even if the critical locus is generically
 finite over $\mathfrak{X}$,  it can acquire a higher-dimensional component for special $x$. 
 While such phenomena do occur for Feynman integrals (see Example \ref{ex:eulerChatVsMLFeynmanInts} 
 or  \cite{Crisanti:2026rbc}), they are rather rare and we discard them in our 
 analysis. As long as the ML degree stays finite, it can only decrease under 
 specialization of parameters.    This follows from the parameter continuation theorem.

In cases where $\mathbb{F}_x$ is a very affine variety (e.g.~in the Feynman or Lee-Pomeransky representation), 
the signed Euler characteristic equals the ML degree \cite{huhMLDeg},
 and our definition of $\nabla(\mathbb{F}_x)$ matches precisely that of \cite{Matsubara-Heo:2025lrq}.
 In the very affine setting, the ML degree is always finite and there are no issues coming from higher-dimensional critical loci. 
 Furthermore, here the Euler discriminant variety $\nabla(\mathbb{F}_x)$ is of pure codimension one \cite[Theorem 1.1]{Matsubara-Heo:2025lrq}.

Given the relation between ML degree and Landau analysis, i.e., singularities of integrals, the mismatches in
Example \ref{ex:masslessKite2} are concerning.
Different integral representations should compute the same function and hence have the same singularities. Theorem \ref{th:critPtBijections} on the other hand suggests that there might be drops in the ML degree in one representation that do not occur in another, 
in which case the two representations have different Euler discriminants. In Section \ref{sec:Spheres} we will see in a concrete example that this does indeed happen. 

The reason for this mismatch is that the Euler discriminant detects the singularities of the integrated function for \emph{generic exponents}. In particular, in the Feynman or Lee-Pomeransky representation, $\mu=d/2$ is assumed to be generic, while in the loop-momentum representation, $d$ is a fixed integer. This suggests that the Euler discriminant of $\mathbb{V}_x$ or $\mathbb{W}_x$ finds the singularities of the \emph{dimensionally regulated} integral, while the Euler discriminant of $\mathbb{U}_x$ detects the singularities for the integral in a fixed dimension. We will illustrate this in Section \ref{sec:Spheres}, and we come back to the concept of dimensional regularization in Section \ref{sec:DimReg}.

We now give a concrete example of an Euler discriminant for generic propagators \eqref{eq:propDef}.

\begin{example}[Two generic propagators] \label{ex:twogenericprop}
    Fix $\ell=m=2$ and $d=3$. Our parameters are
        \begin{equation}
        \label{eq:twogenericprop}
        Q_1=(a_{ij}), \quad Q_2=(b_{ij}), \quad L_1=(l_{ij}), \quad L_2=(m_{ij}), \quad C_1, \quad C_2.
    \end{equation}
    One can compute the Euler discriminant of $\mathbb{U}_x$ with the algorithm in \cite{Chestnov:2026mpo}. The output is
    \begin{equation}
    \label{eq:eulerDiscTwoProps}
        \Delta(\mathbb{U}_x)\,\,=\,\,\Delta_1 \Delta_2 \cdots \Delta_7,
    \end{equation}
    where the $\Delta_i$ are irreducible polynomials.
        The simplest factors have two terms. They are
    \begin{equation}
        \Delta_1\,=\,a_{11}a_{22}-a_{12}^2, \quad \Delta_2\,=\,b_{11}b_{22}-b_{12}^2.
    \end{equation}
    These have  bidegrees $(2,0)$ and $(0,2)$ in the coefficients of the two propagators $D_1$ and $D_2$.
    
    The factor $\Delta_3$ 
    has seven terms, of bidegree $(2,2)$, and it reads $\,\Delta_3 = $
$a_{22}^2 b_{11}^2 + 4a_{11}a_{22}b_{12}^2- 4a_{12}a_{22}b_{11}b_{12}  + 4a_{12}^2b_{11}b_{22} - 2a_{11}a_{22}b_{11}b_{22} 
- 4a_{11}a_{12}b_{12}b_{22} + a_{11}^2b_{22}^2$.
    Also  $\Delta_4$ and $\Delta_5$ can be given explicitly. They have
     bidegrees $(3,0)$ and $(0,3)$. The first one has $11$ terms:
    \begin{equation}
    \begin{split}
        \Delta_4 &= 2a_{12}l_{11}l_{12}-a_{22} l_{11}^2   - a_{11}l_{12}^2 - a_{22}l_{21}^2 + 2a_{12}l_{21}l_{22} - a_{11}l_{22}^2 - a_{22}l_{31}^2  \\
        &\qquad + 2a_{12}l_{31}l_{32} - a_{11}l_{32}^2 - a_{12}^2 C_1 + a_{11}a_{22} C_1.
    \end{split}
    \end{equation}
    The factor $\Delta_5$ is the same for the second propagator, i.e.~found by replacing $(a_{ij},l_{ij},C_1)\rightarrow (b_{ij},m_{ij},C_2)$. 
    The last two factors are too large to display explicitly. They are of bidegree $(6,6)$ and have $6924$ and $101700$ terms, respectively. We will describe them explicitly below.
    
    All factors of the Euler discriminant $\Delta(\mathbb{U}_x)$ have nice interpretations. 
    To see this, we use the Cayley-Feynman trick  in Section \ref{sec:cayleyFeynman}. 
    We apply Corollary \ref{eq:critPtBijGeneric} to move from the critical points of 
    $I_U=D_1^{-\nu_1}D_2^{-\nu_2}$ to the critical points of the reduced Feynman integrand
    \begin{equation}
    \label{eq:redFeynmanIntegrandTwoProps}
        I_V'\,\,=\,\,t^{\nu_2}\,\mathcal{U}(t)^{\nu}\,\mathcal{F}(t)^{-\nu}.
    \end{equation}
    Here $\nu=\nu_1+\nu_2$ and we use affine coordinate $t=a_2/a_1$. The Symanzik polynomials $\mathcal{U},\mathcal{F}$ are computed as in \eqref{eq:symanzikPolys}. They are of degree two and three, respectively, so we can write
    \begin{equation}
        \mathcal{U}(t)=\mathcal{U}_0+\mathcal{U}_1 t+\mathcal{U}_2 t^2, \quad 
        \mathcal{F}(t)=\mathcal{F}_0+\mathcal{F}_1 t+\mathcal{F}_2 t^2 +\mathcal{F}_3 t^3,
    \end{equation}
    where $\mathcal{U}_0,\ldots, \mathcal{F}_3$ are polynomials in the parameters
    (\ref{eq:twogenericprop}).
     The critical point equation is
         \begin{equation}
    \label{eq:critPtEqTwoProps}
        \nu_2\,\mathcal{U}(t)\,\mathcal{F}(t)
        \,+\,\nu\, t\left(\mathcal{F}(t)\, \mathcal{U}'(t)
        \,- \,\mathcal{U}(t)\mathcal{F}'(t)\right)
        \,\,=\,\,0 \quad {\rm where} \quad t\,\mathcal{U}(t)\mathcal{F}(t)\neq 0.
    \end{equation}
     We  analyze how a solution to \eqref{eq:critPtEqTwoProps} can approach the boundary where
          $\, t\,\mathcal{U}(t)\mathcal{F}(t)  \in \{0,\infty\}$.
    \begin{itemize}
        \item[(a)] A critical point tends to $t=0$. Then
        \eqref{eq:critPtEqTwoProps} implies
                 $\mathcal{U}_0\mathcal{F}_0=0$. This gives two factors
        \begin{equation}
            \mathcal{U}_0\,=\,\det Q_1\,=\,\Delta_1 \quad\, {\rm and} \quad\, 
            \mathcal{F}_0\,=\,C_1 \det Q_1-\tr(L_1\mathrm{adj}(Q_1)L_1^T)\,=\,\Delta_4.
        \end{equation}
        \item[(b)] Similarly, a critical point can approach $t=\infty$. This leads to the factors
        \begin{equation}
            \mathcal{U}_2\,=\,\det Q_2\,=\,\Delta_2 \quad\, {\rm and} \quad\, 
             \mathcal{F}_3\,=\,C_2 \det Q_2-\tr(L_2\mathrm{adj}(Q_2)L_2^T)\,=\,\Delta_5.
        \end{equation}
        \item[(c)] A critical point could approach the boundary where $\mathcal{U}(t)=0$ or $\mathcal{F}(t)=0$. By plugging these into the equation in \eqref{eq:critPtEqTwoProps} we find three possibilities:
        \begin{itemize}
            \item[(i)] The critical point satisfies $\mathcal{U}(t)=\mathcal{U}'(t)=0$, i.e., $\mathcal{U}$ has a double root.
            \item[(ii)] The critical point satisfies $\mathcal{F}(t)=\mathcal{F}'(t)=0$, i.e., $\mathcal{F}$ has a double root.
            \item[(iii)] The critical point satisfies $\mathcal{U}(t)=\mathcal{F}(t)=0$, i.e., $\mathcal{U}$ and $\mathcal{F}$ have a common root.
        \end{itemize}
        For a univariate polynomial to have a double root, its discriminant has to vanish:
        \begin{equation}
        \begin{split}
            \mathrm{Disc}(\mathcal{U})&\,\,=\,\,\mathcal{U}_1^2-4\mathcal{U}_0 \mathcal{U}_2 \,\,=\,\, \Delta_3, \\ 
            \mathrm{Disc}(\mathcal{F})&\,\,=\,\,\mathcal{F}_1^2\mathcal{F}_2^2-4\mathcal{F}_0\mathcal{F}_2^3-4\mathcal{F}_1^3\mathcal{F}_3+18\mathcal{F}_0\mathcal{F}_1\mathcal{F}_2\mathcal{F}_3-27\mathcal{F}_0^2\mathcal{F}_3^2\,\, =\,\, \Delta_7.
        \end{split}
        \end{equation}
        For two univariate polynomials to have a common root, their \emph{resultant} must vanish:
        \begin{equation}
\!        \begin{split}
            \mathrm{Res}(\mathcal{U},\mathcal{F})&\,\,=\,\,\mathcal{U}_2^3\mathcal{F}_0^2-\mathcal{U}_1\mathcal{U}_2^2\mathcal{F}_0\mathcal{F}_1+\mathcal{U}_0\mathcal{U}_2^2\mathcal{F}_1^2+\mathcal{U}_1^2\mathcal{U}_2\mathcal{F}_0\mathcal{F}_2-2\mathcal{U}_0\mathcal{U}_2^2\mathcal{F}_0\mathcal{F}_2 \\
            & \qquad -\mathcal{U}_0\mathcal{U}_1\mathcal{U}_2\mathcal{F}_1\mathcal{F}_2 + \mathcal{U}_0^2\mathcal{U}_2\mathcal{F}_2^2-
            \mathcal{U}_1^3\mathcal{F}_0\mathcal{F}_3 + 3\mathcal{U}_0\mathcal{U}_1\mathcal{U}_2\mathcal{F}_0\mathcal{F}_3 \\ 
            & \qquad  + \mathcal{U}_0\mathcal{U}_1^2\mathcal{F}_1\mathcal{F}_3 
            -2\mathcal{U}_0^2\mathcal{U}_2\mathcal{F}_1\mathcal{F}_3-
            \mathcal{U}_0^2\mathcal{U}_1\mathcal{F}_2 \mathcal{F}_3 
            + \mathcal{U}_0^3\mathcal{F}_3^2 \,\, = \,\, \Delta_6.
        \end{split}
        \end{equation}
    \end{itemize}
    This explains all seven factors of the Euler discriminant.
     Even the largest factor $\Delta_7$  with $101700$ terms has a very friendly interpretation as the discriminant of a cubic polynomial.
\end{example}

The Euler discriminant is important for physics because
the  singularities of a Feynman integral can be used to simplify its computation. 
Indeed, there is a workflow for evaluating integrals from the knowledge of their Landau singularities. This is known as the
\emph{Landau bootstrap} \cite{Hannesdottir:2024hke}. An important intermediate target is the \emph{symbol} of the integral \cite{Goncharov:2010jf,Duhr:2012fh}. The symbol is an element of a tensor product space with the individual entries given by algebraic functions 
on $\mathfrak{X}$. The symbol encodes iterated derivatives and discontinuities of the integral.
Hence the symbol entries (the so-called  \emph{letters}) are intimately related to the Landau singularities \cite{Dlapa:2023cvx,Lee:2024kkm,Hannesdottir:2024hke,Correia:2025wtb}. One can thus aim to construct the possible letters from the knowledge of the Landau singularities, make an ansatz for the most general possible symbol and then try to constrain it from physical and mathematical input \cite{Papathanasiou:2022lan}. From the symbol one can then reconstruct the full function by imposing further boundary conditions.

Symbol letters also appear in the differential equation systems that are satisfied by Feynman integrals.
The \emph{canonical differential equations} \cite{Henn:2013pwa} are the most common way of computing Feynman integrals analytically. One can use knowledge of the Landau singularities to obtain these differential equations.
 For some cutting-edge examples see \cite{Henn:2024ngj}.

\subsection{The Landau Equations}
\label{sec:landauEqs}

While the Euler discriminant provides an efficient tool for Landau analysis, the relation to the Landau equations is not obvious.
 We will now explain this. Our point of departure is
    the following general setup. Let $\mathbb{F}_x=\mathbb{C}^n\setminus V(f_1\cdots f_m)$ be the arrangement given by $m$ polynomials $f_1,\dots ,f_m$ in $n$ variables $y_1,\dots ,y_n$,
    where $d_i = {\rm degree}(f_i)$. We assume that the  $f_i$ and hence the arrangement 
$ \mathbb{F}_x$ depend on some parameters $x \in \mathfrak{X}$. First of all, we move to a projective compactification. 
    Namely, 
    we write $\,\mathbb{F}_x=\mathbb{P}^n\setminus V(g_0g_1\cdots g_m)$, 
    where $g_0=y_0$ is the homogenizing variable and
     $g_1,\dots , g_m$ are the homogenizations of $f_1,\dots ,f_m$.
    
    The {\em Landau equations} are equations in the variables $(y,\alpha,x)$. They~are given by
\begin{equation}
\label{eq:genLandauEqs}
    \sum_{i=0}^m \alpha_i \, (\partial_{y_j}g_i)(y)\,=\,0 
   \, \,\,\, \text{for $\,j=0,\dots ,n$} \quad \text{and} \quad \alpha_i \, g_i(y)\,=\,0\, \,\,\, \text{for $\,i=0,\dots ,m$}.
\end{equation}
See \cite[eq.~(2.1.22)]{Eden:1966dnq}.
To ensure that the polynomials in (\ref{eq:genLandauEqs}) are
homogeneous,
 we can view $(y,\alpha)$ as coordinates on a suitable \emph{weighted projective space} $W$. For that,
  we assign weight $1$ to all $y_j$ and weight 
$-d_i+ \sum_{k=1}^n d_k $ to $\alpha_i$.
The Landau equations hence live on the product space $W\times \mathfrak{X}$. We shall derive (\ref{eq:genLandauEqs})
 from the perspective of the Euler discriminant.

The critical point equations for the integrand $g_0^{\nu_0} g_1^{\nu_1} \cdots g_m^{\nu_m}$ on 
the arrangement $\mathbb{F}_x$ are
\begin{equation}
\label{eq:homGenCritPtsEqs}
    \sum_{i=0}^m\frac{\nu_i}{g_i(y)}(\partial_{y_j}g_i)(y)\,\,=\,\,0 
\quad \hbox{for $j=0,\ldots ,n$.}
\end{equation}
 Here $\nu_1,\dots ,\nu_m$ are generic and $\nu_0=-\nu_1 d_1-\cdots -\nu_m d_m$.
 Consider a smooth algebraic curve $t \mapsto x(t)$ in the parameter space $\mathfrak{X}$
 such that $x(0)$ lies on the Euler discriminant. In symbols,
          $\Delta(\mathbb{F}_x)(x(0))=0$. The critical points on $\mathbb{F}_{x(t)}$ vary smoothly with $t$.
    They are algebraic functions $ t \mapsto y^{*,(i)}(t)$ for $i=1,\dots ,M^*$, where $M^*$ is the generic ML degree.
          
We view this as a   {\em likelihood degeneration} \cite{Agostini:2021rze}.          
For $t\rightarrow 0$, at least one critical point approaches the boundary $V(g_0g_1\cdots g_m)$ of $\mathbb{F}_x$. 
Let $y^*(t)$ be that curve.
We denote its limit value by $y^*_0=y^*(0)\in V(g_0g_1\dots g_m)$. As $t\rightarrow 0$, we can consider the leading behavior
\begin{equation}
    g_i(y^*(t)) \,\sim \, t^{c_i} \quad \text{for }\,\, t\,\rightarrow\, 0.
\end{equation}
In nonlinear algebra, these are {\em Puiseux series} \cite[\S 7.1]{MS}.
In particular, the exponents $c_i$ are rational numbers.
As is customary in {\em tropical geometry}, we consider the set
$I$  of all indices $i \in \{0,\ldots,m\}$ for which $c_i=c_{\mathrm{max}}$ attains the maximum value $c_{\mathrm{max}}=\mathrm{max}(c_0,\dots ,c_m)$. 

After a suitable rescaling, we take the limit $t\rightarrow 0$ in \eqref{eq:homGenCritPtsEqs}, and we obtain
\begin{equation}
\label{eq:landauEqsGen}
    \sum_{i\in I}\alpha_i \,(\partial_j g_i)(y^*_0)\,=\,0 \qquad {\rm where} 
    \quad \alpha_i\,:=\,\nu_i \,\lim_{t\rightarrow 0}\frac{t^{c_{\mathrm{max}}}}{g_i(y^*(t))}.
\end{equation}
We have $g_i(y^*_0)=0$ for $i\in I$. Note that we can also have $g_i(y^*_0)=0$ for $i \notin I$, namely when $0<c_i<c_{\mathrm{max}}$. We  now see that the limit tuple $(\alpha,y_0^*)$ is a solution to \eqref{eq:genLandauEqs}. 
We conclude that 
every escaping critical point creates a solution to the Landau equations.

This conclusion applies to Feynman integrals in all their representations. The limit of a critical point that escapes to the boundary
of $\mathbb{F}_x$ becomes a solution to the relevant Landau equations in that representation. We illustrate this with two concrete examples.

\begin{example}[Loop-momentum representation]
\label{ex:loopMomLandau}
    We start with an affine arrangement of propagators $D_1,\dots ,D_m$. Consider their homogenizations $\overline{D}_1,\dots ,\overline{D}_m$ and the hyperplane at infinity $\overline{D}_0=w$, where $w$ is the homogenizing variable. The Landau equations are
    \begin{equation}
        \alpha_0+\sum_{i=1}^m\alpha_i \partial_w\overline{D}_i=0, \quad \sum_{i=1}^m\alpha_i \partial_Y\overline{D}_i=0, \quad \alpha_0w=0, \quad \alpha_j\overline{D}_j=0, \quad j=1,\dots ,m.
    \end{equation}
    We eliminate $\alpha_0$ by solving the first equation and plugging into $\alpha_0w=0$. This yields
    \begin{equation}
        w\sum_{i=1}^m\alpha_i \partial_w\overline{D}_i=0.
    \end{equation}
    This equation is however redundant. Using Euler's relation, it can be derived from
        \begin{equation}
    \label{eq:homLoopMomLandauEqs}
        \sum_{i=1}^m\alpha_i \,\partial_Y\overline{D}_i\,=\,0 \quad {\rm and} \quad \alpha_j \overline{D}_j\,=\,0 \quad
        {\rm for} \,\,\, j=1,\dots ,m.
    \end{equation}
    These are the usual Landau equations in homogeneous form; see e.g.~\cite[eqs.~(2.2.6),~(2.2.7)]{Eden:1966dnq}.
\end{example}

\begin{example}[Lee-Pomeransky representation]
    The homogenized polynomials are
    \begin{equation}
        g_0=a_0,\quad g_1=a_1,\quad \dots \,\, , \quad g_m=a_m, \quad g_{m+1}=\mathcal{G}.
    \end{equation}
Here the Landau equations take the following form,  where $i$ runs from $1$ to $m$:
    \begin{equation}
        \alpha_0+\alpha_{m+1}\mathcal{U}=0, \quad \alpha_i+\alpha_{m+1}\partial_{a_i}\mathcal{G}=0, \quad \alpha_0a_0=0, \quad \alpha_ia_i=0, \quad \alpha_{m+1}\mathcal{G}=0.
    \end{equation}
   We see that if $\alpha_{m+1}=0$ then  $\alpha_0=\alpha_i=0$ for all $i$. This is not possible. Hence we can set 
    $\alpha_{m+1}=1$ without loss of generality. Solving the first equations for $\alpha_0$ and $\alpha_i$ we find
    \begin{equation}
        a_0\,\mathcal{U}(a)=0, \qquad \mathcal{G}(a)=0, \qquad a_i\, \partial_{a_i}\mathcal{G}(a)=0, \quad i=1,\dots ,m.
    \end{equation}
    These are  the familiar Landau equations in Lee-Pomeransky representation \cite[eq.~(2.20)]{Dlapa:2023cvx}.
\end{example}

We have shown that critical points approaching the boundary create solutions to the Landau equations.
However, not every solution needs to arise in this way. A single Landau singularity can correspond to a continuous family of solutions to the Landau equations and the escaping critical points might only reach a subset of those. For example, 
\emph{permanent pinches} are Landau solutions  which persist throughout kinematic space. These 
need not come from escaping critical points. The above argument depends on the choice of kinematic space $\mathfrak{X}$. It is an interesting question whether there is an enlargement of the kinematic space such that all solutions to the Landau equations arise from escaping critical points.

\subsection{A Landau Analysis Dictionary}

We here recast terminology from the 
Landau analysis literature in terms of critical points. Our dictionary should
be useful for readers from nonlinear algebra.
We follow the conventions of \cite[\S 2]{Hannesdottir:2022xki}. 
We focus on the loop-momentum representation in Example \ref{ex:loopMomLandau}. This is only for illustrative purposes.
Similar statements can be made for the other representations.

First consider a singularity $Y^*$ on a boundary component but not on the hyperplane at infinity.
Hence $\overline{D}_0(Y^*)\neq 0$ and $\alpha_0=0$. Such points $Y^*$ are known as \emph{first-type} Landau singularities. 
The set $I$ in \eqref{eq:landauEqsGen}
characterizes which $\alpha_i$ with $i>0$ are non-zero. Since this determines which normals have a dependence (see \eqref{eq:homLoopMomLandauEqs}), we can view $I$ as the set of propagators that contribute to the singularity. 
If $I=\{1,\dots ,m\}$ then $Y^*$ is a \emph{leading (first-type) singularity}. If $I \subsetneq\{1,\dots ,m\}$ then the 
singularity is \emph{subleading}. It becomes leading after
   removing all propagators with $i\notin I$.
   We also consider the set $J$ of all indices $i$ for which $c_i>0$. This determines which propagators vanish on the singularity.
   These propagators are \emph{on shell}. The singularities with fixed $J$ form the \emph{Pham loci}. In addition to the 
   $Y^*$ discussed, one also has those with $c_0>0$. They are called \emph{second-type singularities}.

The curves of critical points $y^*(t)$ provide plenty of useful information about Landau singularities.
The rates $c_i$ tell us about the type of the singularity (leading/subleading and first/second type). 
The index set $I$ determines the \emph{Landau exponent} 
which governs the nature of the singularity (logarithmic, square root, etc.), see e.g., \cite[\S 2.2]{Eden:1966dnq} or \cite[eq.~(7)]{Hannesdottir:2021kpd}. We can obtain more information by not only tracking the rates but also the projective limit point $[\alpha_0:\alpha_1:\dots :\alpha_m]$, which is obtained as in \eqref{eq:landauEqsGen}. If the 
point $[\alpha_1:\dots :\alpha_m]$ lies in the positive orthant $\mathbb{RP}_{\geq 0}^{m-1}$ of 
real projective space, then we can conclude (under certain assumptions) that the associated singularity is \emph{$\alpha$-positive}. This means that it can appear on the first (``physical'') Riemann sheet of the integral, see e.g.,
 \cite[\S 2.2]{Hannesdottir:2022xki}.\footnote{The converse of this statement is not true since a physical singularity needs only one associated $\alpha$-positive solution to the Landau equations, i.e., not every associated solution has to be $\alpha$-positive. The limit point can also land on a permanent pinch in which case we need extra information to conclude $\alpha$-positivity.}

Beyond introducing some terminology, we see that tracking the critical points can yield a lot of useful information.
To monitor how some of them escape to the boundary, the numerical techniques in
\cite[\S 8]{Agostini:2021rze} are especially useful.
Our discussion here should be seen as a starting point for further studies, which we plan to pursue in the near future. 
For now we end this section and our discussion of Landau analysis with an illustrative example.

\begin{example}[Equal-mass sunrise]
\label{ex:sunriseLandau}
    Let $d=\ell=2$ and consider the $m=3$ propagators
    \begin{equation}
        D_1=y_1^2-m^2, \qquad D_2=(y_1-y_2)^2-m^2, \qquad D_3=(y_2-p)^2-m^2.
    \end{equation}
    Here $y_1,y_2$ are the columns of the $2\times2$ matrix $Y$, and $p\in \CC^2$ and $m\in \CC$ are parameters, as in
    Example \ref{ex:masslessKite1}.
        We start with the affine setup and only homogenize later when necessary.

    We first compute the critical points of  $I_U$. There are $\mathrm{MLdeg}(\mathbb{U}_x)=7$ of them. To make their expressions more manageable, we set $\nu_1=\nu_2=\nu_3=1$. This does not alter any conclusion. The critical points 
      $Y_i^*=p \,v_i^T$ are matrices of rank one (Remark \ref{rmk:lowrank}).
We~find
\begin{equation*}
    \mbox{\small \( 
 v_1=\begin{pmatrix} \frac{1}{3} \\ \frac{2}{3} \end{pmatrix}, 
        v_2=\begin{pmatrix} \frac{1+r}{4} \\ \frac{1+r}{2} \end{pmatrix}, 
        v_3=\begin{pmatrix} \frac{1-r}{4} \\ \frac{1-r}{2} \end{pmatrix}, 
        v_4=\begin{pmatrix} \frac{1+r}{4} \\ \frac{3-r}{4} \end{pmatrix}, 
        v_5=\begin{pmatrix} \frac{1-r}{4} \\ \frac{3+r}{4} \end{pmatrix}, 
        v_6=\begin{pmatrix} \frac{1+r}{2} \\ \frac{3+r}{4} \end{pmatrix}, 
        v_7=\begin{pmatrix} \frac{1-r}{2} \\ \frac{3-r}{4} \end{pmatrix},  
    \)}
\end{equation*} 
    with $r=\sqrt{1+8m^2/s}$ and $s=p^2$. Using the methods of \cite{Chestnov:2026mpo}, we find the Euler discriminant
        \begin{equation}
        \Delta(\mathbb{U}_x)=s\,m^2(s-m^2)(s-9m^2).
    \end{equation}
    Let us now consider what happens to the critical points in the different kinematic limits. 
    \begin{itemize}
        \item[(a)] Let us start with the threshold singularity $s=9m^2$. Here, precisely one critical point $Y_1^*$ escapes to the boundary.
        The propagators attain the same values at this point:
    \begin{equation}
         D_1(Y_1^*)\,=\,D_2(Y_1^*)\,=\,D_3(Y_1^*)\,=\,\frac{s-9m^2}{9}.
    \end{equation}
    Hence, for $s=9m^2$, we have $D_1(Y_1^*)=D_2(Y_1^*)=D_3(Y_1^*)=0$.
    Moreover, all propagators approach zero at the same rate. Furthermore we associate the coefficients
    \begin{equation}
        \alpha=[0: 1:1:1].
    \end{equation}
    The pair $( [1\!:\!1\!:\!1],Y_1^*)$ is a solution to \eqref{eq:homLoopMomLandauEqs} in the chart $w=1$. 
    The associated singularity at $s=9m^2$ is a leading first-type Landau singularity, which is  $\alpha$-positive.
    \item[(b)] We continue with the singularity $s=m^2$. In this limit, three critical points escape:
    \begin{equation}
        Y_2^*\rightarrow \begin{pmatrix} p & 2p \end{pmatrix}, \quad 
        Y_4^*\rightarrow \begin{pmatrix} p & 0 \end{pmatrix}, \quad 
        Y_7^*\rightarrow \begin{pmatrix} -p & 0 \end{pmatrix}.
    \end{equation}
    We have $D_1=D_2=D_3=0$ at all three limit points. For the three curves we find
    \begin{equation}
        \alpha\,=\, [0:1:1:-1]\, \,\,{\rm or} \,\,\,         [0:1:-1:1] \,\, \, {\rm or} \,\,\, [0:-1:1:1].
    \end{equation}
    Hence  $s=m^2$ is also a leading first-type singularity, but it is not $\alpha$-positive. 
    This singularity comes from three distinct solutions of the Landau equations.
        \item[(c)] Next, consider the massless limit $m^2=0$. Here six critical points $Y_2^*,\dots Y_7^*$ escape:
    $$
Y_2^*\rightarrow \begin{pmatrix} \frac{p}{2} & p \end{pmatrix}, \,
        Y_3^*\rightarrow 0, \,
        Y_4^*\rightarrow \begin{pmatrix} \frac{p}{2} & \frac{p}{2} \end{pmatrix}, \,
        Y_5^*\rightarrow \begin{pmatrix} 0 & p \end{pmatrix}, \,
        Y_6^*\rightarrow \begin{pmatrix} p & p \end{pmatrix}, \,
        Y_7^*\rightarrow \begin{pmatrix} 0 & \frac{p}{2} \end{pmatrix}.
$$
    We find that $Y_7^*,Y_4^*$ and $Y_2^*$ lie on the hypersurfaces $V(D_1)$, $V(D_2)$ and $V(D_3)$. The limits of the critical points $Y_3^*,Y_5^*$ and $Y_6^*$ lie on their intersections $V(D_i,D_j)$.
        Hence the singularity lies on lower Pham loci where only a subset of propagators is on shell. 
Here we find $ \alpha=[0:1:0:0]$ or $ \alpha=[0:1:1:0]$
    or permutations of the last three entries. In particular, the massless Landau singularity is subleading but $\alpha$-positive.    
    \item[(d)] We finally consider the lightlike limit $s=0$. 
    In this case, six critical points $Y_2^*,\dots Y_7^*$ run off to infinity.
     In homogeneous coordinates $[Y_{11}:Y_{21}:Y_{12}:Y_{22}:w]$, we find 
    $$        Y_2^*,Y_3^*\rightarrow [p:2p:0], \,\,\, Y_4^*,Y_5^*\rightarrow [p:-p:0], \,\,\, Y_6^*,Y_7^*\rightarrow [2p:p:0],\,
        {\rm where}       \,\, p = p_1:p_2.$$
     In the limit we have
    $\overline{D}_0(Y_i^*)=\cdots= \overline{D}_3(Y_i^*)=0$ for $i=2,\dots ,7$.
    This Landau singularity is of the second type, with
        $  \alpha = [0:2:2:-1]$ and permutations as before.
    \end{itemize}
\end{example}

\section{Arrangements of Spheres}
\label{sec:Spheres}

In this and the next section we investigate two amiable classes of arrangements. 
We here fix $m$ generic propagators for $\ell=1$. Geometrically, these are $m$ spheres in $d$-dimensional~space. This corresponds to the loop-momentum representation of a one-loop Feynman integral.

\subsection{One-Loop Propagators}
\label{sec:OneLoopProps}

Let us briefly review the setup. As in Example \ref{ex:l1Props}, we set $Q_i=1$ for $i=1,\dots ,m$, and we take the quadratic form $q$ to be the identity. We thus consider the set of propagators
\begin{equation}
\label{eq:sphereProps}
    D_i(Y)\,=\,y_1^2+\dots +y_d^2\,+\,2(l_{i1}y_1+\dots +l_{id}y_d)\,+\,C_i, 
\end{equation}
for some $l_{ij},C_i\in \mathbb{K}$ with $i=1,\dots m$ and $j=1,\dots ,d$. While one thinks of a sphere as the solution set to the equation $D_i(Y)=0$ over $\RR$, what we mean here is the variety over~$\CC$. It makes sense to consider spheres of zero radius $\sum_{j=1}^d l_{ij}^2-C_i=0$, and we will do so in Section \ref{sec:Grassmannian}. While such a sphere is a point over $\RR$, it is a (singular) hypersurface over $\CC$.

To be fully explicit, our spheres are  the propagators of a one-loop Feynman integral (in Euclidean signature) in $d$ dimensions. The correspondence is particularly clear in dual-momentum variables, $p_i=x_i-x_{i+1}$.
 The dual momenta $x_i$ correspond to the centers of the spheres, $x_i=(-l_{i1},\dots ,-l_{id})$. The masses are  the radii 
 $\,m_i^2=\sum_{j=1}^d l_{ij}^2-C_i$.
 
 \begin{example}[$d=2$] \label{ex:complexcircles}
The coefficients in (\ref{eq:sphereProps}) are complex numbers.
Consider the circles
$$ D_1(Y) =\, \,y_1^2+y_2^2\,-\,1 , \quad
D_2(Y) = y_1^2+y_2^2\,+\,y_1-iy_2\,-2, \quad
D_3(Y) = y_1^2+y_2^2\,+\,x y_1 -ixy_2\,-\,3,
$$
where $i = \sqrt{-1}$ and $x$ is a parameter. The
Euler discriminant is $\Delta(\mathbb{U}_x) = x(x-1)(x-2)$.
We note that the parameter $x$ does not appear at all in the Symanzik polynomials 
$\,\mathcal{U}(a) = a_1+a_2+a_3\,$ and $\,\mathcal{F}(a) = (a_1 + 2 a_2 + 3 a_3) \,\mathcal{U}(a)$.
This implies $\Delta(\mathbb{W}_x) = 1$, which is a
 highly degenerate situation. It arises because   the sum of squares on the right in (\ref{eq:symanzikPolys}) is zero.
 \end{example}

Our starting point is the ML degree of the generic arrangement $\mathbb{U}_x$ of $m$ spheres in $d$-dimensional space. 
This is most easily found by its connection to the Euler characteristic:
\begin{equation}
    \mathrm{MLdeg}(\mathbb{U}_x)\,\,=\,\,|\chi(\mathbb{U}_x)| .
\end{equation}
This holds even though $\mathbb{U}_x$ is in general not very affine, as will be shown in Theorem \ref{thm:MLDegEulerChar1L}. The Euler characteristic on the right hand side can be computed by using the inclusion-exclusion property. 
Namely, the intersection of $k$ generic spheres in $\CC^d$ defines a sphere of dimension $d-k$. The Euler characteristic of such a sphere is given by $1+(-1)^{d-k}$. Hence
\begin{equation} 
\label{eq:sphereMLDeg0}
    \chi(\mathbb{U}_x)\,\,=\,\,1+\sum_{k=1}^{\mathrm{min}(m,d)}(-1)^k
    \binom{m}{k}(1+(-1)^{d-k})\,\,=\,\, (-1)^d\left(2  \sum_{k=0}^d \binom{m-1}{k} -1 \right).
\end{equation}

The final equality uses Pascal's identity $\binom{m}{k}=\binom{m-1}{k}+\binom{m-1}{k-1}$. We conclude that
\begin{equation}
\label{eq:sphereMLDeg}
    \mathrm{MLdeg}(\mathbb{U}_x)\,\,=\,\,2  \sum_{k=0}^d \binom{m-1}{k} -1 .
\end{equation}
Note that this matches the results given in Tables \ref{tab:MLdegvalues} and  \ref{tab:comparison}. Furthermore, the stabilization of the ML degree for $d\geq m-1$ discussed in Remark \ref{rmk:stastny} is manifest in the formula \eqref{eq:sphereMLDeg}.

\subsection{Special Positions}
\label{sec:CircleEulerDiscr}

Starting from the generic ML degree in (\ref{eq:sphereMLDeg}), we can now ask when it drops.
This amounts to computing
the Euler discriminant of our sphere arrangement $\mathbb{U}_x$. We do this explicitly in an illustrative example. Namely, we will focus on the case $d=2$, i.e., the arrangement of $m$ circles in the Euclidean plane. From the perspective of Feynman integrals this case might seem somewhat uninteresting, since every one-loop (unit-exponent) Feynman integral in two dimensions can be expressed as a linear combination of integrals with $m=2$ (as already noticed in \cite{Kallen:1964zz}). As we are focusing on the geometry of the integrand arrangement, $d=2$ provides a useful example anyway, illustrating the main points that generalize to higher $d$. 

\begin{figure}
    \centering
    \includegraphics[width=0.6\linewidth]{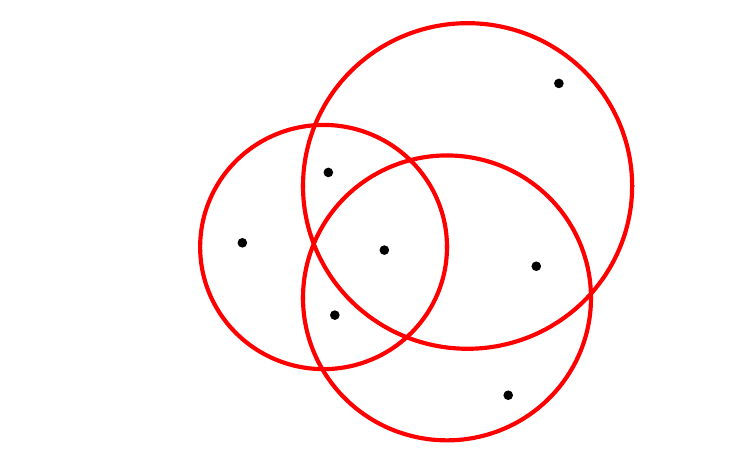}
    \caption{Three circles in the plane and the seven critical points of their arrangement.}
    \label{fig:threeCircles}
\end{figure}

To be fully explicit we consider the arrangement $\mathbb{U}_x=\CC^2\setminus V(D_1\cdots D_m)$ of $m$ circles 
\begin{equation}
    D_i(Y)\,=\,y_1^2+y_2^2\,  + \,2(l_{i1}y_1+l_{i2}y_2)\,+\,C_i.
\end{equation}
The arrangement depends on $3m$ parameters $\,x=\bigl(l_{i1},l_{i2},C_i\bigr)_{i=1,\dots ,m}$. By specializing \eqref{eq:sphereMLDeg} we see that the generic ML degree for $m$ circles in the plane is given by
\begin{equation}
\label{eq:MLDegGenCircles}
    \mathrm{MLdeg}(\mathbb{U}_x)\,=\,m^2-m+1.
\end{equation}
Figure \ref{fig:threeCircles} shows $m=3$ real circles with the maximal number of real intersection points. The circles form $\mathrm{MLdeg}(\mathbb{U}_x)=7$ bounded chambers, each hosting precisely one critical point.

The Euler discriminant  encodes how genericity can fail. We glean the failure modes~from the inclusion-exclusion decomposition of the Euler characteristic. Schematically, we have
\begin{equation}
\label{eq:eulerCharCirclesIncExc}
    \chi(\mathbb{U}_x)\,\,=\,\,1-m\,\chi(\mathrm{circle})+\binom{m}{2}\chi(\{2\text{ points}\}) .
\end{equation}
Using $\chi(\mathrm{circle})=0$ and $\chi(\{2\text{ points}\})=2$, this recovers the formula \eqref{eq:MLDegGenCircles}. We can now see that there are four basic ways of changing the Euler characteristic, corresponding to four different degenerations. Each of them comes with a discriminant, i.e., a polynomial in the parameters $x$ which vanishes on this degeneration. The degenerations are the following:
\begin{itemize}
\item[(a)] The second term in \eqref{eq:eulerCharCirclesIncExc} changes. This happens when the circle becomes singular, i.e., when its radius vanishes. In physics language, a propagator becomes massless:
\begin{equation}
    l_{i1}^2 + l_{i2}^2 - C_i \,=\, 0.
\end{equation}
\item[(b)] The third term in \eqref{eq:eulerCharCirclesIncExc} changes. This happens when two of the circles are tangent, so they
have only one intersection point in the complex affine plane. Here we find
\begin{equation}
\label{eq:tangDiscr}
    4l_{i1}^2 l_{j2}^2-8 l_{i1} l_{i2} l_{j1} l_{j2}+ \cdots 
+2 C_i C_j-C_j^2 \,=\,0 \quad (14 \text{ terms}).
\end{equation}
In terms of the physical variables this factorizes into the two-particle threshold and pseudo-threshold singularities of the bubble with propagators given by the two circles. 
\item[(c)] The number of (affine) intersection points of two circles can also drop by the intersection points running off to infinity. This happens when two circles become concentric: 
\begin{equation}
\label{eq:concDiscr}
    (l_{i1}-l_{j1})^2 + (l_{i2}-l_{j2})^2 \,=\, 0.
\end{equation}
Here the external momentum of a bubble subgraph becomes light-like. We use the term ``concentric'' in a complex sense.
This constraint has codimension one over $\CC$.
It would have codimension two over $\RR$, expressing that two midpoints are equal.
\item[(d)] Finally there can be additional contributions in \eqref{eq:eulerCharCirclesIncExc} when three circles intersect:
\begin{equation}
\label{eq:tripleIntDiscr}
\quad    4C_i l_{i1} l_{j1} l_{j2} l_{k2}-4C_i l_{i1} l_{j1} l_{k2}^2
+ \cdots +C_k^2 l_{j2}^2 \,=\, 0 \qquad (75 \text{ terms}).
\end{equation}
Physically this is the leading singularity of a triangle with three circles as propagators.
\end{itemize}
Multiplying all such discriminants, one for every appropriate subset of circles, yields the Euler discriminant $\Delta(\mathbb{U}_x)$.
  The discussion in Section \ref{sec:LandauAnalysis} suggests that these factors correspond to the singularities of the two-dimensional one-loop integrals.
  For an illustration, consider
     the integral with $m$ propagators and unit exponents, i.e., $\nu_i=1$. 
These can be expanded in terms of integrals with $m=2$ (so-called bubble integrals), as shown in \cite{Kallen:1964zz}. The factors (a) and (b)  correspond to the singularities of the bubble integrals in the decomposition.
The factors (d) correspond to singularities of the coefficients. The factors (c) are not singularities of two-dimensional unit-exponent bubble integrals and hence not of any unit-exponent one-loop integral, see e.g., \cite[Table I]{Hannesdottir:2024hke}. They are only singularities of the integrals for more general values of the exponents. This illustrates that the Euler discriminant can overestimate the singularities of the integrals with integer exponents. 

\subsection{Principal Minors}
\label{sec:53}

We now pass from the loop-momentum to the Lee-Pomeransky representation, as explained in Section \ref{sec:cayleyFeynman}.
The Symanzik polynomials  \eqref{eq:symanzikPolys} for the arrangement of $m$ spheres \eqref{eq:sphereProps} are
\begin{equation}
\label{eq:syml1}
    \mathcal{U}(a)\, =\,\sum_{i=1}^m a_i \quad {\rm and} \quad 
   \mathcal{F}(a)\,=\,\frac{1}{2}\sum_{i=1}^m \sum_{j=1}^m \left(C_i + C_j - 2l_{i1} l_{j1} - \cdots -  2l_{id} l_{jd} \right) a_i a_j.
\end{equation}
Let us now consider the arrangement $\mathbb{W}_x$. This was defined 
in \eqref{eq:Warrangement} with the Lee-Pomeransky polynomial $\mathcal{G}(a)$ as in \eqref{eq:LPpoly}.
 This is a homogeneous quadratic polynomial in $m+1$ variables. We can thus represent it by a symmetric $(m+1)\times(m+1)$ matrix
\begin{equation}
    \mathcal{H}\,=\, \mbox{\small \(\begin{pmatrix}
        0 & 1 & \dots & 1 \\
        1 & \mathcal{H}_{11} & \dots & \mathcal{H}_{1m}    \\
        \vdots & \vdots & & \vdots \\
        1 & \mathcal{H}_{m1} & \dots & \mathcal{H}_{mm}
    \end{pmatrix}\)}, \qquad
    \mathcal{H}_{ij}=C_i + C_j - 2\sum_{k=1}^d l_{ik}l_{jk} ,
\end{equation}
via $\mathcal{G}(a)=\frac{1}{2}a^T \mathcal{H}a$ with $a=(a_0,\dots ,a_m)$. 
We first compute the generic ML degree of the arrangement $\mathbb{W}_x$. Since the arrangement is very affine, we can determine it by computing the Euler characteristic. To this end, we use the inclusion-exclusion property to write
\begin{equation}
\label{eq:oneLoopLPEulerCharInclExcl}
    \chi(\mathbb{W}_x)\,\,=\,\,(-1)^{m+1} \!\!\! \sum_{\substack{ I\subset \{0,1,\dots ,m\} \\ I\neq \emptyset,\{0\}}} (-1)^{|I|}\chi(\PP^{|I|-1}\setminus V(\mathcal{G}_{I})).
\end{equation}
Here $\mathcal{G}_I(a)$ is the polynomial $\mathcal{G}(a)$ with $a_i=0$ for $i\notin I$. These quadrics correspond to the principal minors $\mathcal{H}_I$ where we retain  the rows/columns 
indexed by $I \subset \{0,\dots ,m\}$. The complement of a projective quadric of rank $r$ has Euler characteristic $\frac{1}{2}(1-(-1)^r)$. With
\begin{equation}
    \mathrm{rank}(\mathcal{H}_I)=\min(|I|,d+2) ,
\end{equation}
and Pascal's identity, we find that the Euler characteristic of our arrangement equals
$$
    \chi(\mathbb{W}_x)\,=\,
    \frac{1}{2}(-1)^m\sum_{k=1}^m(-1)^k\binom{m}{k}\left[ (-1)^{\min(k,d+2)}-(-1)^{\min(k+1,d+2)}\right] 
     \,=\,(-1)^m\sum_{k=1}^{d+1}\binom{m}{k}.
$$
Since $\mathbb{W}_x$ is very affine, we have $|\chi(\mathbb{W}_x)| =   \mathrm{MLdeg}(\mathbb{W}_x)$.
By applying Pascal's identity once more, we compare this number to the ML degree
of $\mathbb{U}_x$, computed in \eqref{eq:sphereMLDeg}, to find 
\begin{equation}
\label{eq:distinction}
    \mathrm{MLdeg}(\mathbb{W}_x)\,\,=\,\,\mathrm{MLdeg}(\mathbb{U}_x)\,+\,\binom{m-1}{d+1}.
\end{equation}
The ML degrees disagree for $m \geq d+2$. This provides a concrete example for a mismatch between these two ML degrees, even for generic propagator arrangements (here for $\ell=1$).

The formula \eqref{eq:oneLoopLPEulerCharInclExcl} together with the fact that 
$\chi(\mathbb{W}_x)$ is determined by the ranks of~$\mathcal{H}_I$ shows that the Euler discriminant of $\mathbb{W}_x$ is given 
 by the non-vanishing minors of $\mathcal{H}_I$. These are minors of
  size at most $d+2$, excluding the $1\times 1$ minor in the top left. We conclude
  \begin{equation}
\label{eq:oneLoopEulerDiscLP}
    \Delta(\mathbb{W}_x)\quad = \! \prod_{\substack{ I\subset \{0,1,\dots ,m\} \\ 1\leq |I|\leq d+2, \,I \neq \{0\}}}\!\!\!\! \det(\mathcal{H}_I) .
\end{equation}
We should here really take the square-free part of the right-hand side. We note 
 that rank drops of submatrices $\mathcal{H}_I$ with $|I|>d+2$ do not contribute additional factors to $\Delta(\mathbb{W}_x)$.

We can compare  \eqref{eq:oneLoopEulerDiscLP} to the corresponding result  in \cite{Fevola:2023fzn}. Our result agrees with \cite[Theorem 4.3]{Fevola:2023fzn} for large $d$ but uses only a subset of the factors for $m\geq d+2$. This is due to the fact that in our analysis the external kinematics are $d$-dimensional, while \cite{Fevola:2023fzn} consider kinematics in generic dimensions. This corresponds to 
making $d$ arbitrarily large.
Finally, we compare  \eqref{eq:oneLoopEulerDiscLP}  to the Euler discriminant of $\mathbb{U}_x$. 
We focus on $d=2$ as in
Section~\ref{sec:CircleEulerDiscr}.

\begin{example}[$d=2$]
\label{ex:differentkinds}
    By \eqref{eq:oneLoopEulerDiscLP}, the Euler discriminant has six different kinds of factors:
    \begin{itemize}
        \item[(a)] $|I|=1$ and $I\neq \{0\}$: We have 
          $  \det(\mathcal{H}_I)=\mathcal{H}_{ii}=2(C_i-l_{i1}^2-l_{i2}^2)$
        for $I=\{i\}$. 
        \item[(b)] $|I|=2$: If $0\in I$ then $\det (\mathcal{H}_I)=-1$. We consider the case $I=\{i,j\}$ with $i,j\neq 0$. 
        Here $\det (\mathcal{H}_I)$ yields \eqref{eq:tangDiscr} and hence matches the degeneration (b) in Section \ref{sec:CircleEulerDiscr}.
        \item[(c)] $|I|=3$ and $0\in I$: In this case, $\det (\mathcal{H}_I)$ is proportional to the polynomial in \eqref{eq:concDiscr}.
                \item[(d)] $|I|=3$ and $0\notin I$: In this case, $\det (\mathcal{H}_I)$ is proportional to the polynomial in \eqref{eq:tripleIntDiscr}.
        \item[(e)] $|I|=4$ and $0\in I$: Here,
        $ \det( \mathcal{H}_I) =-4(l_{i2}l_{j1}-l_{i1}l_{j2}-l_{i2}l_{k1}+l_{j2}l_{k1}+l_{i1}l_{k2}-l_{j1}l_{k2})^2$.
        This is not a factor of $\Delta(\mathbb{U}_x)$. It vanishes when the centers of three circles are~collinear. Physically it corresponds to a collinear singularity in the triangle subgraph $i,j,k$.
        \item[(f)] $|I|=4$ and $0\notin I$: In this case,
$\,\det \mathcal{H}_I=-4(C_kl_{i2}l_{j1}+C_hl_{i1}l_{j2}+\dots + C_i l_{k1}l_{h2})^2$.
        This is the square of a polynomial with $24$ terms in total. Also these factors did not appear in $\Delta(\mathbb{U}_x)$. They measure when four circles have a common radical center, i.e., a point $y\in \CC^2$ satisfying $D_i(y)=D_j(y)=D_k(y)=D_h(y)$. Physically this corresponds to the leading singularity of a box subgraph with propagators $i,j,k,h$.
    \end{itemize}

We have seen that, for $m\geq 3$ circles, the Euler discriminant of $\mathbb{W}_x$ has genuinely new factors relative to that
of $\mathbb{U}_x$. As mentioned in Section \ref{sec:LandauAnalysis}, this happens because
$\Delta(\mathbb{W}_x)$ detects the singularities of the dimensionally regulated integral, while the dimension is a fixed integer 
for $\mathbb{U}_x$. The  singularities (e) and (f) only arise at higher orders in the expansion in the dimensional regulator $\varepsilon$. 
     Indeed, we can repeat the analysis of the unit-exponent integral discussed at the end of Section \ref{sec:CircleEulerDiscr}. Namely, every
      $m$-propagator integral in dimensional regularization with external momenta in two dimensions can be expanded in terms of integrals with $m=3$ (i.e., triangle integrals), see e.g., \cite{Jehu:2020xip}. The triangle integrals in this expansion admit the singularities (a)-(e), while the coefficients are singular on (f). 
\end{example}

The discussion above concerns arrangements of generic circles.
When the circles are special, it can happen that
$\Delta(\mathbb{U}_x)$ does not  divide  $\Delta(\mathbb{W}_x)$.
We saw this in Example \ref{ex:complexcircles}.

\section{Arrangements in the Grassmannian}
\label{sec:Grassmannian}

In this section we turn to another interesting family of arrangements, namely Schubert and incidence arrangements in products of the Grassmannian $\mathrm{Gr}(2,4)$. Such arrangements naturally originate from planar massless Feynman integrals in $d=4$, when expressed in momentum twistor variables. They furthermore arise in the amplituhedron geometry \cite{Arkani-Hamed:2017vfh}, and hence also appeal to readers who like
positive geometry or cluster algebras. 

The Grassmannian formulation of Feynman integrals was the setting of the recent article \cite{Hollering:2026gjz} on Landau analysis. Readers of that article might wonder how this formulation
relates to the ones presented e.g., in~\cite{Weinzierl:2022eaz}. We already hinted at the answer in Example \ref{ex:momentumtwistor} and we describe it in more detail in this section. In particular we explain the relation between these formulations from the point of view of Landau analysis and hence provide an answer to the question posed in the
following paragraph which tops the list of 
the {\em Future Directions}  in \cite[Section~13]{Hollering:2026gjz}. That question was the motivation which started this project.

\smallskip

{\em \quad
Fevola, Mizera, and Telen {\rm \cite{Fevola:2023fzn, Mizera:2021icv}}
also used methods from algebraic geometry to \\ 
\phantom{xxx} \quad  conduct Landau 
analysis. Their work uses the Lee-Pomeransky representation \\ 
\phantom{xxx} \quad
of a Feynman integral whereas we use momentum twistors. We presently do \\
\phantom{xxx} \quad not understand the connection between these two approaches
    at the level  \\ \phantom{xxx} \quad of the underlying algebraic geometry. This is an
	important open question.}

\smallskip

We first introduce the setup more explicitly. The \emph{Grassmannian} $\mathrm{Gr}(2,4)$ arises from the
space of rank $2$ complex $2\times 4$ matrices by taking the quotient modulo row operations:
\begin{equation}
    \mathrm{Gr}(2,4)\,\,=\,\,\left\{ M\in \CC^{2\times 4}\,\middle|\,\, \mathrm{rank}(M)=2 \right\}/\,\mathrm{GL}(2,\CC) .
\end{equation}
Here $\mathrm{GL}(2,\CC)$ acts by left multiplication. The $2 \times 2$ minors of $M$ satisfy the {\em Pl\"ucker relation} $p_{12} p_{34} - p_{13} p_{24} + p_{14} p_{23} = 0$.
This embeds $ \mathrm{Gr}(2,4)$ into $\PP^5$ as a quadratic hypersurface \cite[Example 5.7]{MS}.
The two rows of $M$ are points in $\PP^3$, and these span a line.
 We hence view $\mathrm{Gr}(2,4)$ as the space of lines in~$\PP^3$.
Given two lines $M_1,M_2 \in \mathrm{Gr}(2,4)$, we stack their associated matrices,
and, as in \eqref{eq:momTwistorProps}, we consider the resulting $4\times 4$ determinant
\begin{equation}
    \langle M_1M_2\rangle \,\,=\,\,\det \begin{pmatrix} M_1 \\ M_2 \end{pmatrix}.
\end{equation}
This  is the workhorse in  \cite{Hollering:2026gjz}. It is zero if and only if the two lines $M_1$ and $M_2$ meet in~$\PP^3$.

The Grassmannian $\mathrm{Gr}(2,4)$ 
compactifies $4$-dimensional dual momentum space,
whose points $x_i\in \CC^4$ arise from the external momenta via $p_i=x_i-x_{i+1}$. 
See \cite[Section~2]{Hollering:2026gjz}.
Massless external and internal propagators take the form $\langle Y_iU_j\rangle$ and $\langle Y_i Y_j\rangle$, respectively, where $Y_i,Y_j$ 
are integration points/dual loop momenta and $U_j$ represents an external point. We already saw in
Example  \ref{ex:momentumtwistor} that $\langle Y_iU_j\rangle$ and $\langle Y_i Y_j\rangle$
    are indeed propagators as in (\ref{eq:propDef}).
 
\subsection{Schubert Arrangements}
\label{sec:schubert}

We start with a simple setting, namely arrangements of Schubert divisors in $\mathrm{Gr}(2,4)$. 
A {\em Schubert divisor} is a section of $\mathrm{Gr}(2,4) $ with a special hyperplane in $ \PP^5$,
namely, it equals $\{Y\in \mathrm{Gr}(2,4)\,|\,\langle YM\rangle =0\}$ for some fixed $M\in \mathrm{Gr}(2,4)$. 
All $4$-dimensional massless one-loop integrals give rise to Schubert arrangements.
Note that such arrangements typically contain another Schubert divisor in addition to those associated to the external points of the integral, i.e., the usual propagators. This additional divisor is 
$\{\langle YI\rangle=0\}$, corresponding to the hyperplane at infinity
in $\PP^5$. The line $I$ is defined by the condition that $\langle YI\rangle=0$ if and only if the dual momentum point $Y$ is at infinity. 
The open set in (\ref{eq:loopMomArr}) now equals\footnote{Note that in \cite{Hollering:2026gjz}, the letter $M_i$ was used for the external line $U_i$, and $L$ was used for $Y$.}
\begin{equation}
\label{eq:schubertarr}
    \mathbb{U}_x\,\,=\,\, \CC^4 \setminus V \bigl(\, D_1(Y)\,\cdots \,D_m(Y) \,\bigr) \,\,
    \simeq \,\, \mathrm{Gr}(2,4) \setminus V \bigl( \,\langle YI\rangle\, \langle YU_1\rangle \,\cdots\, \langle YU_m\rangle \,\bigr) .
\end{equation}
Here, the propagators
 $D_1(Y),\dots ,D_m(Y)$ are written in dual loop-momentum variables on the left, and in twistor variables on the right. Apart from massless Feynman integrals, Schubert arrangements are also related to the   amplituhedron, see e.g., \cite[Section~10]{Hollering:2026gjz}.

In Section \ref{sec:Spheres} we have also studied one-loop integrals, which gave rise to sphere arrangements. The situation here is a special case thereof, where we put the masses to zero. Said otherwise, we now consider spheres of radius zero, as the following remark illustrates.

\begin{remark}[$d=4$]
Two general lines in $\PP^3$ can be written in the following form:
\begin{equation}
\label{ex:YU2}
\!\!    Y = \begin{pmatrix}
        \,1\, & 0 \,&   y_1\!+\!i y_2 & -y_3\!-\! i y_4 \\
       \, 0\, &  1 \,&  y_3 \!-\! i y_4 & \phantom{-}y_1\!-\! i y_2 \\
    \end{pmatrix}, \,\,
    U = \begin{pmatrix}
       \,1 \, & 0 \,&   u_1 \!+\! i u_2 & -u_3 \!-\! i u_4 \\
        \, 0 \,&  1 \,&  u_3 \!-\! i u_4 & \phantom{-} u_1\!-\! i u_2 \\
    \end{pmatrix},
    \,\, {\rm where} \,\, i = \sqrt{-1}.
\end{equation}
This is precisely (\ref{ex:YU1}) after a linear change of coordinates. Now the propagator equals
$$ \langle YU \rangle \,\,=\,\, (y-u)^2 \,\, = \,\,
(y_1-u_1)^2+(y_2-u_2)^2 + (y_3-u_3)^2+(y_4-u_4)^2.
$$
The equation $ \langle YU \rangle = 0$ defines the
sphere with radius zero around the point $u$.
This is a complex hypersurface in $\CC^4$ with only one
real point, at which the hypersurface is singular.
\end{remark}

In the following we assume that $U_1,\ldots,U_m$ are generic lines in $\PP^3$. 
In particular, the $m$ external legs of the associated Feynman integral are off-shell. 
On-shell conditions can be imposed by external  incidences  $\langle U_iU_{i+1}\rangle=0$.
As before, we consider the  ML degree of $\mathbb{U}_x$.
Since the $U_i$ are generic,  and ${\rm dim}(\mathbb{U}_x)$ is even,
the ML degree coincides with the Euler characteristic of $\mathbb{U}_x$. This holds for $m\geq 5$ since then $\mathbb{U}_x$ is very affine, and it can be checked directly for $1\leq m\leq 4$. The Euler characteristic of $\mathbb{U}_x$
was computed in \cite[Example 4.3]{Mazzucchelli:2024ueh}. From the formula given there,
 for $d=m+1$ Schubert divisors, we find 
\begin{equation}
\label{eq:MLschubert}
    {\rm MLdeg}(\mathbb{U}_x)\,=\,\frac{1}{12}\bigl(12-30m+23m^2-6m^3+m^4 \bigr)\, \,=\,\,  2\cdot \sum_{k=0}^4 \binom{m\!-\!1}{k} - 1 - m .
\end{equation}
This is $m$ less than the value for generic spheres given in (\ref{eq:sphereMLDeg}). We can view this as the ML degree drop from critical points leaving $\mathbb{U}_x$ in the massless limit. In Section \ref{sec:Spheres} we have seen explicitly that the masses/radii are indeed factors in the associated Euler discriminant.

The Euler discriminant for a Schubert arrangement is computed as in Section \ref{sec:Spheres}:
\begin{equation}
    \Delta(\mathbb{U}_x)\,\,\, = \prod_{\substack{I\subset \{0,\dots ,m\}  \\ 2\leq |I| \leq 5}}\!\! \det \mathcal{S}_I. 
\end{equation}
Here $\mathcal{S}_I$ are principal submatrices of $\mathcal{S} = (\langle U_iU_j\rangle)_{0\leq i,j\leq m}$ with $U_0=I$. Note that the minors of sizes two and three factorize into entries of the matrix $\mathcal{S}$, i.e., measure line incidences. The minors with $|I|=4$ 
vanish when the two transversals to the four associated lines coincide. Here the transversals are the lines that meet the four given lines, of which there are exactly two, as known from Schubert calculus \cite[Section 5.3]{MS}. The associated discriminant factors were called \emph{LS discriminants} in  \cite[Equation (10)]{Hollering:2026gjz}. The minors with $|I|=5$ 
vanish when five lines admit a common transversal, i.e., a line intersecting all five of them. 
These factors were referred to as \emph{SLS resultants} in \cite[Equation (17)]{Hollering:2026gjz}.

\subsection{Two Loops}

We now go beyond the case $\ell=1$, i.e., we go beyond Schubert arrangements. For $\ell=2$, the columns of the $4 \times 2$ matrix $Y = (Y_1,Y_2)$ represent
two lines in $\PP^3$. We consider $m_1$ external lines
$U_1,\ldots,U_{m_1}$, and $m_2$ external lines
$V_1,\ldots,V_{m_2}$, and we set $m=m_1+m_2+1$. The (compactified) arrangement 
we associate to such a Feynman integral takes the form
\begin{equation}
\label{eq:m1m2}
    \mathbb{U}_x\simeq \mathrm{Gr}(2,4)^2\setminus V\bigl(\, \langle Y_1 Y_2 \rangle \,
\langle Y_1 U_1 \rangle   \cdots \langle Y_1 U_{m_1} \rangle \langle Y_1I\rangle\,
\langle Y_2 V_1 \rangle \cdots \langle Y_2 V_{m_2} \rangle  \langle Y_2I\rangle\, \bigr),
\end{equation}
with the line $I$ as in the previous subsection. 
The ambient space is a product of Grassmannians, which is where the geometry in \cite{Hollering:2026gjz} takes place.
The ``leading singularity setting''  in \cite[equation (11)]{Hollering:2026gjz}
has $m=8$, $m_1 = 4$, $m_2 = 3$. Our
arrangement now has an incidence divisor $\{\langle Y_1Y_2\rangle =0\}$ in addition to the Schubert divisors of the two Grassmannian factors.

If the lines $U_i$ and $V_j$ are generic then we expect the ML degree of 
the propagator arrangement in \eqref{eq:m1m2} to equal its Euler characteristic.
 This number is given by the following
 explicit formula, which will be derived in Appendix \ref{app:m1m2Proof}:
\begin{equation} 
\label{eq:m1m2b} \! {\rm MLdeg}(\mathbb{U}_x) \,\, = \,\,
\left[\,2 \,\binom{m_1\!+\!1}{4}+m_1^2 \,\right] \cdot \left[\,2\, \binom{m_2\!+\!1}{4}+m_2^2 \,\right] \,+ \,\, 
4  \,\binom{m_1\!+\!1}{3} \binom{m_2\!+\!1}{3}. \,\,
\end{equation}
Table \ref{tab:m1m2} displays the number of critical points in (\ref{eq:m1m2b})
 for various values of $m_1$ and $m_2$.

\begin{table}[H]
\centering
\begin{tabular}{c|rrrrrrr}
\toprule
$m_1 \backslash m_2$ & 1 & 2 & 3 & 4 & 5 & 6 \\
\midrule
1 & 1 & 4 & 11 & 26 & 55 & 106  \\
2 & 4 & 20 & 60 & 144 & 300 & 564 \\
3 & 11 & 60 & 185 & 446 & 925 & 1726 \\
4 & 26 & 144 & 446 & 1076 & 2230 & 4156 \\
5 & 55 & 300 & 925 & 2230 & 4625 & 8630 \\
6 & 106 & 564 & 1726 & 4156 & 8630 & 16136 \\
\bottomrule
\end{tabular}
\caption{ML degrees for the arrangements in ${\rm Gr}(2,4)^2$ given in \eqref{eq:m1m2}.}
\label{tab:m1m2}
\end{table}

The Euler discriminant of $\mathbb{U}_x$ has many irreducible factors, corresponding to the
ways in which a critical point can escape from $\mathbb{U}_x$. Among them are
the {\em LS discriminants} for all subsets of $m= 8$ propagators that define leading singularities (LS).
For instance, the LS discriminant for $m_1=4, m_2=3$ is the large
polynomial described in \cite[Proposition~4.2]{Hollering:2026gjz}.
Any subset of $m=9$ propagators yields an {\em SLS resultant}  \cite[Theorem 5.1]{Hollering:2026gjz}.
Finally, any  $m=7$ propagators  define a curve in the $8$-dimensional
ambient space ${\rm Gr}(2,4)^2$. These contribute {\em NLS discriminants}, which are
the polynomials which vanish when the curve becomes singular.
The Euler discriminant encompasses all of these special loci and many more.
  It summarizes
how the critical points, counted in Table \ref{tab:m1m2},
 can disappear from~$\mathbb{U}_x$.

\subsection{Comparing Landau Analyses}

In the previous subsections we introduced arrangements in the Grassmannian,
and we discussed their ML degrees and Euler discriminants. This was motivated
by \cite[Question~1]{Hollering:2026gjz}, which we stated at the
beginning of Section \ref{sec:Grassmannian}. In what follows we present our answer.

The integrand in \cite{Hollering:2026gjz} is represented by a decorated graph $G_u$ on $\ell$
vertices. The underlying graph $G$ is identified with  its set of edges $\{i,j\}$,
which are unordered pairs in $\{1,2,\ldots,\ell\}$. Thus $G$ has $|G|$ edges.
Its vertices correspond to lines $Y_1,\ldots,Y_\ell \in {\rm Gr}(2,4)$, serving as integration variables.
The edge $\{i,j\}$ represents the propagator $\langle Y_i Y_j \rangle$.

We associate $m_i$ external lines $U^{(i)}_1,\ldots,U^{(i)}_{m_i}
\in {\rm Gr}(2,4)$ to the vertex $i$ of $G$. For each external line, we 
consider the propagator
$\langle Y_i \,U^{(i)}_k \rangle$. Here $i$ runs from $1$ to $\ell$,
and $k$ runs from $1$ to $m_i$. Thus the total number of
propagators specified by the decorated graph $G_u$ equals $m = |G| + \sum_{i=1}^\ell m_i$.
The (inverse) product of these $m$ propagators gives the Feynman integrand in the momentum twistor representation
\cite[eq.~(2)]{Hollering:2026gjz}.
It defines an arrangement of $m$
quadratic hypersurfaces, either in affine space $\CC^{4\ell}$, or in its
compactification ${\rm Gr}(2,4)^\ell$. 

Schubert arrangements ($\ell = 1$) correspond to the
graph $G$ with one vertex and no edges. For the
arrangement in (\ref{eq:m1m2}), the graph $G$
has $\ell = 2$ vertices and one edge $\{1,2\}$.

Our question asks for the connection to Landau analysis in the
 Lee-Pomeransky representation, as derived in Section
 \ref{sec:cayleyFeynman}. Namely, as in (\ref{eq:summedProp}), we form the
 linear combination
\begin{equation}
\label{eq:LaYGrassmann}
 \mathcal{L}(a,Y) \,\,\,=\, \sum_{\{i,j\} \in G} \! a_{ij}\, \langle Y_i Y_j \rangle \,
      \,+ \,\, \sum_{i=1}^\ell \sum_{k=1}^{m_i} \, a^{(i)}_k \langle Y_i \, U^{(i)}_k \rangle. 
\end{equation}      
   This is an inhomogeneous quadric in $4\ell$ unknowns, namely the
   entries of $Y_1,\ldots,Y_\ell$. As in (\ref{eq:nicematrix}), we represent this quadric by
   a symmetric $(4 \ell + 1) \times (4 \ell +1)$ matrix. Now, the entries
   are linear forms in the $m$ variables $a = \bigl( a_{ij}, a^{(i)}_k \bigr)$.
   Its  determinant equals $\mathcal{U}(a)^3 \mathcal{F}(a)$.
   This gives the Symanzik polynomials for $G_u$.
   The first Symanzik polynomial $\mathcal{U}(a)$ has degree $\ell$.
It is a sum of square-free monomials in $a$.
   The second Symanzik polynomial $\mathcal{F}(a)$ has degree $\ell+1$.
   It  is a linear combination of  square-free monomials  in $a$.
The Lee-Pomeransky polynomial $ a_0 \mathcal{U}(a) + \mathcal{F}(a)$ is
  of degree $\ell+1$ in $m+1$ variables.
The Landau analyses in \cite{Fevola:2023fzn, Mizera:2021icv}        
compute discriminants in the kinematic space $\mathfrak{X}$ from this square-free polynomial.

\begin{example}[$\ell=2$]
Consider the propagators in (\ref{eq:m1m2}). The new unknowns in (\ref{eq:LaYGrassmann}) are
$$ a = \bigl( \,a_{12}\,, \,a^{(1)}_1, \ldots, a^{(1)}_{m_1} , \,
a^{(2)}_1, \ldots, a^{(2)}_{m_2}\, \bigr). $$
The quadratic form $\mathcal{U}(a)$ is the sum of 
$\binom{m}{2}- \binom{m_1}{2} - \binom{m_2}{2}$ monomials,
namely the $m_1$ products $a_{12} a^{(1)}_k$, 
the $m_2 $ products $a_{12} a^{(2)}_k$, and the $m_1 m_2$ products $a^{(1)}_k a^{(2)}_l $.
The cubic form $\mathcal{F}(a)$ is a linear combination of 
$\binom{m}{3}- \binom{m_1}{3} - \binom{m_2}{3}$ monomials, namely
the $\binom{m_1}{2} m_2$ products $a^{(1)}_k  a^{(1)}_{k'} a^{(2)}_l $,
the $m_1 \binom{m_2}{2}$ products $a^{(1)}_k a^{(2)}_l a^{(2)}_{l'}$,
and the $\binom{m_1 + m_2}{2}$ squarefree cubics that contain $a_{12}$.
The Lee-Pomeransky polynomial $\mathcal{G}(a) =  a_0\, \mathcal{U}(a) + \mathcal{F}(a) $ is a cubic.
\end{example}

The principal Landau determinant \cite{Fevola:2023fzn} of $\mathcal{G}(a)$  is derived from
its Newton polytope. It is an approximation to the
Euler discriminant of the very affine variety
$\mathbb{W}_x$. By contrast, the Landau analysis in \cite{Hollering:2026gjz}
concerns the set $\mathbb{U}_x$, which can fail to be very affine.
We generally expect the Euler discriminant of $\,\mathbb{U}_x$ to divide the Euler discriminant of 
$\mathbb{W}_x$, but they are often not equal. This happens because of
the subtle relationships between the sets in (\ref{eq:critPtBijections}).

If $m$ exceeds $4 \ell$ then ${\rm MLdeg}(\mathbb{W}_x)$
is generally larger than ${\rm MLdeg}(\mathbb{U}_x)$.
We shall now make this precise for Schubert arrangements ($\ell=1$).
Here $\mathbb{U}_x$ is the complement of
$m$ generic zero-radius spheres in $\CC^4$.
Without the zero-radius hypothesis, 
the distinction was studied in Subsection \ref{sec:53}.
In particular, we saw in (\ref{eq:distinction}) how
the numbers of critical points are related.
In Table \ref{tab:schubert} we see that
this distinction persists when all radii are zero.

The Symanzik polynomials for (\ref{eq:schubertarr}) are
$\mathcal{U} = \sum_{i=1}^m a_i$ and $\mathcal{F}(a) = \sum_{1 \leq i < j \leq m} \lambda_{ij} a_i a_j$,
where $(\lambda_{ij})$ is a symmetric $m \times m$ matrix of rank at most $6$ with zero diagonal.
The very affine variety $\mathbb{W}_x$ is defined in (\ref{eq:Warrangement}) by the
Lee-Pomeransky quadric $\mathcal{G}(a) = a_0 \mathcal{U}(a) + \mathcal{F}(a)$.
Its Newton polytope 
is the second hypersimplex $\Delta(2,m+1) = {\rm conv}\{e_i + e_j : 0 \leq i < j \leq m\} \subset \RR^{m+1}$, where the $e_k$ are standard basis vectors.
The ML degree of $\mathbb{W}_x$ would be
the normalized volume ${\rm vol}(\Delta(2,m+1)) = 2^m-m-1$ 
if $\mathcal{G}(a)$ were generic for its Newton polytope.
But it is not, by the rank constraint on $(\lambda_{ij})$.
This explains the difference between the second row and the third row in Table \ref{tab:schubert}.

\begin{table}[H]
\centering
\begin{tabular}{c|rrrrrrrr}
\toprule
${\rm degrees} \ \backslash \ m$ & 
3 & 4 & 5 & 6 & 7 & 8 & 9 & 10\\
\midrule
${\rm MLdeg}(\mathbb{U}_x)$  & 4 & 11 & 26 & 55 & 106 & 189 & 316 & 501  \\
${\rm MLdeg}(\mathbb{W}_x)$ & 4 & 11 & 26 & 56 & 112 & 210 & 372 &  627 \\
$2^m-m-1$                                & 4 & 11 & 26 & 57 & 120 & 247 & 502 &  1013 \\
\bottomrule
\end{tabular}
\caption{ML degrees for Schubert arrangements}
\label{tab:schubert}
\end{table}

The crux of the matter is the difference between the second and first row in Table~\ref{tab:schubert}.
That difference equals $\binom{m-1}{d+1} = \binom{m-1}{5}$. This is
precisely the identity in (\ref{eq:distinction}), which holds
for both general spheres and for spheres of  zero radius. Hence we see
that the two Landau analyses, for $\mathbb{U}_x$ and for  $\mathbb{W}_x$,
are closely related but different. The latter has more
critical points than the former. The Euler discriminant of
$\mathbb{U}_x$ properly divides that of $\mathbb{W}_x$.
The additional factors are analogues of those described in parts (e) and (f) of Example \ref{ex:differentkinds}.

Our answer to \cite[Question 1]{Hollering:2026gjz}
is the culmination of the first six sections of this~paper.
A decorated graph $G_u$ defines an arrangement complement
$\mathbb{U}_x  \subset \CC^{4\ell} \subset {\rm Gr}(2,4)^\ell$.
Its aggregated  propagator  $\mathcal{L}(a,Y)$ leads us to
the Lee-Pomeransky polynomial $\mathcal{G}(a)$.
This gives the very affine variety
$\mathbb{W}_x \subset (\CC^*)^m \subset \PP^m$.
We conclude by phrasing our answer~succinctly:

\smallskip

{\em \quad
Landau analysis in the Grassmannian  \cite{Hollering:2026gjz} identifies changes in 
 \\ \phantom{xxx} \quad the topology of $\,\mathbb{U}_x$ as $x \in \mathfrak{X}$ varies.
 Landau analysis in \cite{Fevola:2023fzn, Mizera:2021icv}
\\ \phantom{xxx} \quad
does the same, but for $\,\mathbb{W}_x$.
 They are different but closely related.
}

\section{Dimensional Regularization}
\label{sec:DimReg}

In Section \ref{sec:cayleyFeynman} we saw that the critical points of the different Feynman integrands 
need not be in bijection. Hence, the different integral representations have different Euler discriminants.
We saw this explicitly in Section \ref{sec:Spheres}. As already hinted at in Section \ref{sec:LandauAnalysis}, the main reason for these mismatches is that the Euler discriminant detects the singularities of the integral with generic exponents of the integrand (at least for very affine arrangements). In particular, in the Lee-Pomeransky representation this means that we are considering generic spacetime dimension, i.e., dimensional regularization. The loop-momentum representation is however defined for fixed integer spacetime dimension. Thus it is to be expected to see mismatches in the Euler discriminant, related to the fact that a Feynman integral can have more singularities at higher orders in the dimensional regulator than it has in integer dimension. We have seen this explicitly in the case of two-dimensional one-loop integrals in Section \ref{sec:Spheres}.

In this section we retrace the steps of Section \ref{sec:cayleyFeynman}, but starting from a dimensionally regulated loop-momentum 
integrand. This leads in Theorem \ref{thm:dimregBijections}
 to perfect bijections between the critical points of all involved representations. 
 Now, the Euler discriminants are equal, so Landau analysis provides the same answer in every representation, as one would expect.

\subsection{Dimensionally Regulated Loop-Momentum Representation}

In dimensional regularization we choose the loop momenta to take values not in $d\in \mathbb{Z}_{>0}$ dimensions, but we deform the spacetime dimension to a generic parameter $\delta$. It is common to parametrize this deformation through a different generic parameter $\varepsilon$, given by $\delta=d-2\varepsilon$. In order to represent this choice via a finite-dimensional integral, we split the matrix of loop momenta up into the $d$-dimensional components (still denoted by $Y$) and the extra $(\delta-d)$-dimensional components.
The  integrand only depends on the $\ell\times \ell$ Gram matrix of these extra dimensions, denoted by $Z$. 
The integrand can then be shown to take the form
\begin{equation}
\label{eq:dimRegIntegrand}
    \widetilde{I}_U\,\,=\,\,\widetilde{D}_1(Y,Z)^{-\nu_1}\cdots \widetilde{D}_m(Y,Z)^{-\nu_m}\,(\det Z)^{\sigma} .
\end{equation}
With $D_i(Y)$ and $Q_i$ as in \eqref{eq:propDi}, the
dimensionally regulated propagators are here given by
\begin{equation}
    \widetilde{D}_i(Y,Z)\,\,=\,\,D_i(Y)\,+\,\tr(Q_iZ).
\end{equation}
The new exponent $\sigma$ in  \eqref{eq:dimRegIntegrand}
is related to $\delta$ via $\sigma=(\delta-d-\ell-1)/2$. We refer to e.g., \cite[\S 2]{Mastrolia:2016dhn}, for more details on the splitting into $d$- and $(\delta-d)$-dimensional components.

To the integrand \eqref{eq:dimRegIntegrand} we  now associate 
a ``dimensionally regulated version'' of the loop-momentum arrangement $\mathbb{U}_x$. 
Our new arrangement  for Section \ref{sec:DimReg} is defined as
\begin{equation}
    \widetilde{\mathbb{U}}_x\,\,=\,\,\left(\CC^{d\times \ell}\times \CC^{\frac{\ell(\ell+1)}{2}}\right)\setminus
     V\bigl( \widetilde{D}_1(Y,Z)\cdots \widetilde{D}_m(Y,Z)\det Z \bigr) .
\end{equation}
We now relate the critical points of $\widetilde{I}_U$ in $\widetilde{\mathbb{U}}_x$ to those of other integrands in their own arrangements. To this end, we start by applying the Cayley-Feynman trick in Section \ref{sec:cayleyFeynman}. This establishes a bijection between the critical points of $\widetilde{I}_U$ in $\widetilde{\mathbb{U}}_x$ and the critical points~of 
\begin{equation}
\label{eq:dimRegHybridRep}
    \widetilde{I}_T\,\,=\,\,a_1^{\nu_1}\cdots a_m^{\nu_m}\,\widetilde{\mathcal{L}}(a,Y,Z)^{-\nu}\,(\det Z)^\sigma 
\end{equation}
\begin{equation} \!\!\!\!
{\rm in} \qquad
    \widetilde{\mathbb{T}}_x\,=\,\left( \PP^{m-1}\times \CC^{d\times \ell}\times\CC^{\frac{\ell(\ell+1)}{2}}\right)\setminus 
    V\bigl(a_1\cdots a_m \,\widetilde{\mathcal{L}}(a,Y,Z)\,\det Z \bigr) .
\end{equation}
Here, following \eqref{eq:summedProp} and \eqref{eq:summedPropParams}, 
 the dimensionally-regulated aggregated propagator equals
 \begin{equation}
 \label{eq:dimRegAggProp}
    \widetilde{\mathcal{L}}(a,Y,Z)\,=\,\sum_{i=1}^m a_i\widetilde{D}_i(Y,Z)\,=\,\mathcal{L}(a,Y)+\tr(Q(a)Z) .
\end{equation}
Furthermore, we set $\nu=\nu_1+\dots +\nu_m$.  As in \eqref{eq:cayleyFeynmanBij}, the bijection of critical points is
\begin{equation}
\label{eq:dimRegHybridCritPtBij}
    a_i^*\,\,=\,\,\frac{\nu_i}{\widetilde{D}_i(Y^*,Z^*)}.
\end{equation}

\subsection{Critical Point Bijections}
\label{sec:dimRegCritPtBij}

The integrand \eqref{eq:dimRegHybridRep} now depends on three sets of variables, namely $a,Y$ and $Z$. As in Section \ref{sec:cayleyFeynman}, we will successively eliminate the $Y$ and $Z$ variables to arrive at the Feynman and Lee-Pomeransky representations. We  start by eliminating the $Z$ variables. For this, we consider the critical point equations of \eqref{eq:dimRegHybridRep} in the new variables~$Z$:
\begin{equation}
\label{eq:critEqsZ}
    \sigma Z^{-1}\,-\,\frac{\nu}{\widetilde{\mathcal{L}}(a,Y,Z)}\,Q(a)\,\,=0 .
\end{equation}
This equation implies that $Q(a^*)$ is invertible for every critical point. We can solve the equation \eqref{eq:critEqsZ} for $Z$ to obtain the relation
\begin{equation}
\label{eq:critPtBijZ}
    Z^*\,=\,\frac{\sigma}{\nu-\ell\sigma}\mathcal{L}(a^*,Y^*)Q(a^*)^{-1}.
\end{equation}
Plugging this back into the remaining critical point equations of \eqref{eq:dimRegHybridRep}, we identify the result as the critical point equations of the new integrand
\begin{equation}
\label{eq:dimregSIntegrand}
    \widetilde{I}_S\,\,=\,\,a_1^{\nu_1}\cdots a_m^{\nu_m}\,\mathcal{L}(a,Y)^{\sigma\ell-\nu}\,\mathcal{U}(a)^{-\sigma} .
\end{equation}
This only depends on the $a$ and $Y$ variables. It is of a similar form as the hybrid representation integrand $I_T$ (see \eqref{eq:hybridRep}) with a shift in the exponent of $\mathcal{L}(a,Y)$ and the important additional factor of $\mathcal{U}(a)$ (defined as in \eqref{eq:symanzikPolys}). In particular, in the associated arrangement
\begin{equation}
\label{eq:Sarr}
    \widetilde{\mathbb{S}}_x\,\,=\,\,\left( \PP^{m-1}\times \CC^{d\times \ell}\right) \setminus
     V\bigl(a_1\cdots a_m \,\mathcal{L}(a,Y)\,\mathcal{U}(a) \bigr),
\end{equation}
the locus $\{\mathcal{U}(a)=0\}$, which led to mismatches in Section \ref{sec:cayleyFeynman}, is excised.

We now continue by eliminating the $Y$ variables. This works in the same way as the corresponding calculation in Section \ref{sec:cayleyFeynman}. It establishes a bijection between the critical points of $\widetilde{I}_S$ in $\widetilde{\mathbb{S}}_x$ and those of the dimensionally-regulated Feynman integrand
\begin{equation}
\label{eq:dimRegFeynmanIntegrand}
    \widetilde{I}_V=a_1^{\nu_1}\cdots a_m^{\nu_m}\,\mathcal{U}(a)^{\nu-\sigma(\ell+1)}\mathcal{F}(a)^{\sigma\ell-\nu} ,
\end{equation}
in the arrangement $\mathbb{V}_x$ of \eqref{eq:feynmanRepArr}. The bijection is again given by \eqref{eq:critPtYElim}. Now the bijection holds for all critical points, since $Q(a^*)$ is invertible for all $a^*$. Furthermore, the integrand $\widetilde{I}_V$ has the same form as the modified integrand $I_V$ in \eqref{eq:feynmanIntegrand} with $\mu=\sigma$. Here, we did not need to shift the exponents, but we find the general likelihood function of $\mathbb{V}_x$ on the~nose. Hence the second mismatch in \eqref{eq:critPtBijections} is not present in this dimensionally regulated scenario. 

This final step to the Lee-Pomeransky representation is now as before, with the replacement $\mu=\sigma$. Namely, the critical points of $\widetilde{I}_V$ in $\mathbb{V}_x$ are in bijection with those~of
\begin{equation}
    \widetilde{I}_W\,=\,a_0^{\lambda}a_1^{\nu_1}\cdots a_m^{\nu_m}\,\mathcal{G}(a)^{-\sigma}, \quad \lambda\,=\,(\ell+1)\sigma-\nu.
\end{equation}
 See~\eqref{eq:lpIntegrand}. The set
 $\mathbb{W}_x$ is that defined in \eqref{eq:Warrangement}. The bijection is given by (cf.~\eqref{eq:LPCritPtBij})
\begin{equation}
\label{eq:dimRegLPCritPtBij}
    a_0^*\,=\,\frac{\lambda}{\sigma-\lambda}\frac{\mathcal{F}(a^*)}{\mathcal{U}(a^*)}.
\end{equation}
We summarize our results in the next theorem. This should be compared with Theorem~\ref{th:critPtBijections}.
\begin{theorem}
\label{thm:dimregBijections}
    We have the following bijections between sets of critical points
    \begin{equation}
        \mathrm{Crit}(\widetilde{I}_U) \,\simeq \,
        \mathrm{Crit}(\widetilde{I}_T) \,\simeq\,
        \mathrm{Crit}(\widetilde{I}_S) \,\simeq\,
        \mathrm{Crit}(\widetilde{I}_V) \,\simeq\,
        \mathrm{Crit}(\widetilde{I}_W) .
    \end{equation}
    The bijections are given in \eqref{eq:dimRegHybridCritPtBij}, \eqref{eq:critPtBijZ}, \eqref{eq:critPtYElim}, \eqref{eq:dimRegLPCritPtBij}.
    In particular, we have the~equalities
    \begin{equation}
        \mathrm{MLdeg}(\widetilde{\mathbb{U}}_x) \,=\,
        \mathrm{MLdeg}(\widetilde{\mathbb{T}}_x) \,=\,
        \mathrm{MLdeg}(\widetilde{\mathbb{S}}_x) \,=\,
        \mathrm{MLdeg}(\mathbb{V}_x) \,=\,
        \mathrm{MLdeg}(\mathbb{W}_x) .
    \end{equation}
\end{theorem}

\begin{example}[Massless two-dimensional kite]
\label{ex:masslessKite3}
    We illustrate Theorem \ref{thm:dimregBijections} by returning to Examples \ref{ex:masslessKite1} and \ref{ex:masslessKite2}.
     We studied the critical points of the associated integrands in the different arrangements and found mismatches between the loop-momentum, the reduced Feynman, and the Feynman representation. Let us now repeat this analysis in the dimensionally regulated setting. To this end we consider the dimensionally regulated propagators
    \begin{equation}
    \begin{split}
        \widetilde{D}_1&=D_1+z_{11}, \quad \widetilde{D}_2=D_2+z_{22}, \quad \widetilde{D}_3=D_3+z_{11}+z_{22}-2z_{12}, \\
        &\qquad \qquad\quad\,\,\, \widetilde{D}_4=D_4+z_{11}, \quad 
        \widetilde{D}_5=D_5+z_{22}.
    \end{split}
    \end{equation}
    The three additional variables $z_{11},z_{22},z_{12}$ are the independent entries of the symmetric $2\times 2$ matrix $Z$. Computing the critical points of $\widetilde{I}_U$ we find three solutions
    \begin{equation}
    \begin{split}
        Y_1^*&=\frac{1}{2}\begin{pmatrix} p & p 
        \end{pmatrix}, \qquad Z_1^*=\frac{s}{4(5-2\sigma)}\mbox{\small \(
        \begin{pmatrix}            2\sigma-1 & 1 \\ 1 & 2\sigma-1        \end{pmatrix}\)},  \\
        Y_2^*&=\frac{1}{2}\begin{pmatrix} (1+R)p & (1-R)p \end{pmatrix}, \quad
        Y_3^*=\frac{1}{2}\begin{pmatrix} (1-R)p & (1+R)p \end{pmatrix}, \\
        Z_2^*&=Z_3^*=\frac{s\sigma(1-\sigma)}{(3-2\sigma)(5-3\sigma)^2}\mbox{\small \(
        \begin{pmatrix}
            2(2-\sigma) & 1-\sigma \\ 1-\sigma & 2(2-\sigma)
        \end{pmatrix} \)}, 
    \end{split}
    \end{equation}
    with the abbreviation
    \begin{equation}
        R=\sqrt{\frac{(3-\sigma)(2\sigma^2-5\sigma+5)}{(3-2\sigma)(5-3\sigma)^2}}.
    \end{equation}
    As in Example \ref{ex:masslessKite2} we present the results for $\nu_i=1$ for all $i$. The conclusions are identical for generic $\nu_i$. 
    For $\sigma=0$, the critical points $Y_2^*,Y_3^*$ recover the last two of the critical points in \eqref{eq:kiteLoopMomCritPts}, which are precisely those that do not lie over the locus $\{\mathcal{U}=0\}$ in $\mathbb{T}_x$.

    From the above computed critical points we can now compute the associated critical points of $\widetilde{I}_T$,  $\widetilde{I}_S$, and $\widetilde{I}_V$. To this end we use the relation \eqref{eq:dimRegHybridCritPtBij} to compute
    \begin{equation} 
    \begin{split}
        a_1^*&\,=\,\left[1:1:\frac{1}{\sigma-1}:1:1\right], \\
        a_2^*&\,=\,\left[1: \frac{1+\widetilde{\Delta}}{1-\widetilde{\Delta}}:\frac{3-2\sigma}{2}(1+\widetilde{\Delta}):\frac{1+\widetilde{\Delta} }{1-\widetilde{\Delta}}:1 \right], \qquad \widetilde{\Delta}=\frac{5-3\sigma}{3-\sigma}R,\\
        a_3^*&\,=\,\left[1: \frac{1-\widetilde{\Delta}}{1+\widetilde{\Delta}}:\frac{3-2\sigma}{2}(1-\widetilde{\Delta}):\frac{1-\widetilde{\Delta} }{1+\widetilde{\Delta}}:1 \right] .
    \end{split} 
    \end{equation}
    This precisely recovers the result in \eqref{eq:kiteFeynmanCritPts} with the identification $\sigma=\mu$.
\end{example}

Note that there is again a topological version of Theorem \ref{thm:dimregBijections}. The proof is delegated to Appendix \ref{app:proofEulerCharRelsDimReg} to keep the focus of the main text on nonlinear algebra and the ML degree.
\begin{theorem}
\label{thm:eulerCharRelsDimReg}
The arrangements in this section have the same signed Euler characteristic:
    \begin{equation}
    \label{eq:eulerCharRelsDimReg}
      |\chi(\widetilde{\mathbb{U}}_x)|\,=\,|\chi(\widetilde{\mathbb{T}}_x)|\,=\,
      |\chi(\widetilde{\mathbb{S}}_x)|\,=\,|\chi(\mathbb{V}_x)|\,=\,|\chi(\mathbb{W}_x)| .
    \end{equation} 
\end{theorem}

\subsection{Consequences for Landau Analysis}

The preceding theorems have direct consequences for the relation between Landau analysis in the different representations. Namely, in the Feynman representation $\widetilde{I}_V$ or the Lee-Pomeransky representation $\widetilde{I}_W$, the number of critical points equals the signed Euler characteristic $|\chi(\mathbb{V}_x)|=|\chi(\mathbb{W}_x)|$, since these arrangements are very affine. In particular in these cases our definition of the Euler discriminant precisely captures the singularities of the associated integrals (for generic exponents $\nu_i,\sigma$). Theorem \ref{thm:dimregBijections} now enables us to compute the same Euler discriminant by tracking the critical points
of $\widetilde{I}_U$ or $\widetilde{I}_T$ or $\widetilde{I}_S$.

The limits of these critical points should generate solutions to a set of ``dimensionally regulated Landau equations'' in the extended set of variables $(\alpha,Y,w,Z)$. Let us derive these equations by specializing \eqref{eq:landauEqsGen} to the polynomials $\widetilde{D}_0,\widetilde{D}_1, \ldots ,\widetilde{D}_m$ and $\det Z$. Here we abuse notation by letting $\widetilde{D}_1, \dots ,\widetilde{D}_m$ denote the homogenized dimensionally regulated propagators, and $\widetilde{D}_0=w$ is the homogenizing variable. We find the equations
\begin{equation}
\begin{split}
    &\alpha_0+\sum_{i=1}^m \alpha_i \partial_w\widetilde{D}_i=0, \quad \sum_{i=1}^m \alpha_i\partial_Y \widetilde{D}_i=0, \quad w\, Q(\alpha)+\alpha_{Z}\,\mathrm{adj}(Z)=0, \\
    &\qquad \quad \alpha_0w=0, \qquad \alpha_Z\det Z=0, \qquad \alpha_j\widetilde{D}_j=0, \quad j=1,\dots ,m,
\end{split}
\end{equation}
where we use the notation $\alpha_Z=\alpha_{m+1}$. Eliminating $\alpha_0$ and using Euler's identity, the equation $\alpha_0 w=0$ becomes $w\tr(Z Q(\alpha))=0$, which can be shown to be redundant. 
Hence we arrive at the following new set of
{\em dimensionally regulated Landau equations}:
\begin{equation}
\label{eq:dimRegLandauEqs}
\!    \sum_{i=1}^m \alpha_i\partial_Y \widetilde{D}_i=0, \,\,\,
    w\, Q(\alpha)+\alpha_{Z}\,\mathrm{adj}(Z)=0, \,\,\, \alpha_Z\det Z=0, \,\,\, \alpha_j \widetilde{D}_j=0,
    \,j=1,\ldots,m.
\end{equation}

The computation in Section \ref{sec:landauEqs} together with the relation between the critical points in $\widetilde{\mathbb{U}}_x$ and the very affine arrangements $\mathbb{V}_x$ and $\mathbb{W}_x$ says that every singularity of the dimensionally regulated integral should
correspond to at least one solution of \eqref{eq:dimRegLandauEqs}. 
As far as we know, 
such equations have only been considered in the literature for $\ell=1$ so far, 
namely in \cite{Flieger:2022xyq}. In that case, our equations agree with those given in \cite{Flieger:2022xyq}. Indeed for $\ell=1$ we have $\mathrm{adj}(Z)=1$ and we can eliminate $\alpha_Z$ to obtain the equations
\begin{equation}
\label{eq:dimRegLandaEqs1Loop}
    \sum_{i=1}^m \alpha_i\partial_Y \widetilde{D}_i=0, \qquad z w\,Q(\alpha)=0, \qquad \alpha_i \widetilde{D}_i=0, \quad i=1,\dots ,m.
\end{equation}
This matches \cite[eq.~(25)]{Flieger:2022xyq} in the affine chart $w=1$. In this one-loop case, it is  clear that every solution $(\alpha,Y,w)$ to the (homogeneous) Landau equations \eqref{eq:homLoopMomLandauEqs} gives rise to a solution $(\alpha,Y,w,z)$ to \eqref{eq:dimRegLandaEqs1Loop} with $z=0$. For $\ell>1$ the relation between \eqref{eq:dimRegLandauEqs} and \eqref{eq:homLoopMomLandauEqs} seems more subtle and we leave the further study of the equations \eqref{eq:dimRegLandauEqs} to future work.

\section{The Euler Characteristic}
\label{sec:EulerCharacteristic}

In this section we return to a subtlety which we have so far deferred. Namely, we have been using the ML degree as an algebraic proxy for the Euler characteristic. This is justified because the  equality ${\rm MLdeg}(\mathbb{F}_x) = |\chi(\mathbb{F}_x)|$ holds
when $\mathbb{F}_x$ is very affine \cite{huhMLDeg}, and also when
$\mathbb{F}_x$ admits a normal crossing compactification with desirable properties \cite[\S 6]{cataneseMLDeg}.
However, in general, they need not be equal, and the ML degree can even be infinite. In this section we illustrate these subtleties both in general and for Feynman integrals. We also discuss some conditions under which the two quantities agree. This will
lead us to the criterion in Theorem \ref{thm:beyondhu}, which is a slight generalization of Huh's theorem \cite{huhMLDeg}.

\subsection{Cautionary Examples}

The ML degree plays a central role in our paper. It is a proxy for the Euler characteristic, which 
gave us tools for Landau analysis in Section \ref{sec:LandauAnalysis}.
 This rested on three assumptions:
\begin{itemize}
    \item[(a)] The ML degree is finite.
    \item[(b)] For generic exponents $\nu_i$, every critical point is reduced, i.e.~it has multiplicity one.
    \item[(c)] The ML degree equals the signed Euler characteristic.
\end{itemize}
For a very affine arrangement, such as $\mathbb{V}_x$ or $\mathbb{W}_x$, all three statements are true by \cite{huhMLDeg}. The following examples show that, even in simple cases, each of these assumptions can fail.
\begin{example} \label{ex:fourarrangements}
\begin{enumerate}
\item[(a)] Fix two concentric circles, like $D_1 = y_1^2+y_2^2-1$ and $D_2 = y_1^2+y_2^2-4$.
The arrangement $\mathbb{U}_x=\CC^2\setminus V(D_1D_2)$ appears in Section \ref{sec:Spheres}.
The one-loop integrand $D_1^{-\nu_1}D_2^{-\nu_2}$ 
has a curve of critical points, even for generic exponents $\nu_1,\nu_2$. Therefore,
\begin{equation}
    \mathrm{MLdeg}(\mathbb{U}_x)=\infty .
\end{equation}
This can clearly not equal the signed Euler characteristic, which equals $|\chi(\mathbb{U}_x)| = 1$.
\item[(b)] Fix the quadrics $f_1 = y_1 y_2 -1$ and $f_2 = y_1 y_2 + y_1 - 2$ and consider
$\mathbb{F}_x=\CC^2 \setminus V(f_1f_2)$.
 Here the Euler characteristic is $|\chi(\mathbb{F}_x)| = 2$. The ML degree is also finite but different.
 It equals $\mathrm{MLdeg}(\mathbb{F}_x) = 1$ because the integrand $f_1^{\nu_1} f_2^{\nu_2}$ has a unique critical point:
\begin{equation}
    (y_1^*,y_2^*)=\left( 0, - \frac{\nu_2}{2 \nu_1 + \nu_2}\right).
\end{equation}
\item[(c)] Consider the cubic $f=1+y_1^3+y_2^2$ in $\CC^2$. The critical point equations take the form
\begin{equation}
    y_1^2=0, \quad y_2=0, \quad \text{for } 1+y_1^3+y_2^2\neq 0 .
\end{equation}
The unique critical point is $(y_1^*,y_2^*)=(0,0)$. This has multiplicity two, so (b) fails.
\item[(d)] Further relevant aspects are the irreducibility of the  polynomials and the genericity of the exponents.
  To see this, consider the quadrics $f_1 =  y_1^2 + y_1 y_2 + 1$ and $f_2 = y_1 y_2$. Then $\mathbb{F}_x=\CC^2\setminus V(f_1f_2)$ is very affine.  The number of critical points of $f_1^{\nu_1}f_2^{\nu_2}$ is zero, which does not match the Euler characteristic $|\chi(\mathbb{F}_x)| = 2$. To meet the requirements of \cite{huhMLDeg}, we factor $f_2$ into $y_1$ and $y_2$, and we assign 
  generic exponents to both factors. The resulting integrand $f_1^{\nu_1} y_1^{\nu_2}y_2^{\nu_3}$ 
  has two critical points for generic $\nu_1,\nu_2,\nu_3$.
\end{enumerate}
\end{example}

We saw some simple examples where the three hypotheses fail.
This raises the question if there is something special about integrands in physics which ensures (a), (b) and~(c).
This is clear for the Feynman and Lee-Pomeransky arrangements, since these are very affine. We 
therefore focus on the loop-momentum integrand $I_U$ in (\ref{eq:loopMomIntegrand}).
 Here there is one immediate simplification: the assumption (b) will always be satisfied, as long as (a) holds.

\begin{proposition}
\label{prop:redCritPts}
    Consider any arrangement $\mathbb{F}_x$ of quadrics in complex affine space $\mathbb{C}^n$.
     If the ML degree is finite, then the critical points are always reduced for generic exponents.
\end{proposition}

\begin{proof}
    Let $f_1,\dots ,f_m$ be quadrics in $y_1,\ldots,y_n$. The arrangement has the critical equations 
        \begin{equation}
    \label{eq:critPtSchemeEqs} \qquad
        \sum_{i=1}^m\alpha_i \,\partial_{y_j}f_i=0 \quad {\rm for} \quad j=1,\dots ,n, \qquad {\rm with} \quad \alpha_i=\nu_i/f_i(y).
    \end{equation}
        We view these as equations defining a variety $W\subset \mathbb{F}_x\times \CC^{m}$, where we treat the $\alpha_i$ as affine variables, retaining the common scale of the $\nu_i$. We then consider the map 
    \begin{equation}
        \pi:W\rightarrow \CC^{m}, \quad (y,\alpha)\mapsto (\alpha_1f_1(y),\dots ,\alpha_mf_m(y)).
    \end{equation}
    The fiber $\pi^{-1}(\nu)$ over a given vector of exponents is  the set of critical points. Since we are interested in generic exponents, let us denote by $p=(y,\alpha)\in \pi^{-1}(\nu)$ a general point in $W$, lying over a generic exponent vector $\nu$. This $\nu$
    evades special loci in $\CC^m$. Hence $p$ lies in a component of $W$ on which $\pi$ is a dominant morphism, i.e., where its image is dense in $\CC^m$. We apply \cite[Theorem 21.6.4]{vakilRisingSea} to conclude that $\pi$ is an \emph{étale morphism} at $p$.
    This implies that $\mathrm{d}\pi$ is an isomorphism at $p$. Here we use our assumption that the fibers of $\pi$ are finite.

    Now consider the $n \times (n+m)$ Jacobian matrix of the system of equations \eqref{eq:critPtSchemeEqs}:
    \begin{equation}
        J\,\,=\,\,\begin{pmatrix}
            \sum_{i=1}^m \alpha_i \mathrm{Hess}(f_i) & \nabla f_1 & \cdots & \nabla f_m
        \end{pmatrix}.
    \end{equation}
    Here $\mathrm{Hess}(f_i)=(\partial_{y_j}\partial_{y_k}f_i)_{1\leq j,k\leq n}$ is the Hessian, and $\nabla$ is the gradient with respect to~$y$. Assume that $\mathrm{rank}(J)<n$ at $p=(y,\alpha)$ as above. For some non-zero vector $v\in \CC^n$, we~have
    \begin{equation}
        \sum_{i=1}^m \alpha_i \mathrm{Hess}(f_i)\cdot v\,=\,0, \qquad (\nabla f_j)^T(y)\cdot v\,=\,0, \quad j=1,\dots ,m.
    \end{equation}
    Since the $f_i$ are quadratic, $\gamma(t)=(y+tv,\alpha)$ lies in $W$, at least for small enough $t$. Hence there is a curve through $p$ that lies in $W$ with tangent vector $(v,0)$. By differentiating $\pi(\gamma(t))$ with respect to $t$ at $p$ and using that $(\nabla f_j)^Tv=0$, we find $(\mathrm{d}\pi)_p(v,0)=0$.
    This is a contradiction to $\mathrm{d}\pi$ being an isomorphism at $p$. Hence $J$ has full rank: $\mathrm{rank}(J(p))=n$.

    The fact that the Jacobian matrix $J$ has full rank at $p$ means that $p$ is a smooth point of 
    our variety $W$. This implies that there is no multiplicity structure in a neighborhood of $p$, by \cite[Prop.~13.2.13]{vakilRisingSea}.\footnote{More precisely this means that the variety $W$ agrees with the associated \emph{scheme}, a generalization that carries additional information about multiplicities.} Since $\pi$ is étale, the statement then carries over to the fiber $\pi^{-1}(\nu)$ of $\nu=\pi(p)$, and hence to the critical points.\footnote{Technically one performs a base change from $\pi$ to a map from the fiber to a point, and uses the étale property of the resulting map \cite[Exercise 13.6.C]{vakilRisingSea}.} This proves the claim.
\end{proof}

The assumptions (a) and (c) can fail for propagator arrangements in physics. Let us illustrate this with some Feynman integral examples. 

\begin{example}
\label{ex:eulerChatVsMLFeynmanInts}
    \begin{itemize}
        \item[(a)] Consider the sunrise integral in Example \ref{ex:sunriseLandau}. The associated arrangement is not very affine, since $d\ell=4>m=3$. Nonetheless we will see that Euler characteristic and ML degree match. A direct calculation establishes that
        \begin{equation}
            \mathrm{MLdeg}(\mathbb{U}_x)=7.
        \end{equation}
        We compute the Euler characteristic with the code \texttt{CharacteristicClasses.m2}~\cite{CharacteristicClassesSource} in \texttt{Macaulay2} \cite{M2} and find $\chi(\mathbb{U}_x)=7$. We expect agreement to occur quite frequently.
        \item[(b)] 
                It can happen that the ML degree is infinite, even for natural Feynman integrals. But this seems to be rare.
        Consider the equal-mass kite integral in three dimensions,~where
        \begin{equation}
        \begin{split}
            D_1&=y_1^2-m^2, \quad D_2=y_2^2-m^2, \quad D_3=(y_1-y_2)^2-m^2, \\
            &\qquad D_4= (y_1-p)^2-m^2, \quad D_5=(y_2-p)^2-m^2.
        \end{split}
        \end{equation}
        This is similar to Example \ref{ex:masslessKite1}, with the difference being the addition of a mass parameter $m^2\neq 0$ and the fact that $y_1,y_2,p$ are now three-dimensional vectors. A direct computation shows that
          $  \mathrm{MLdeg}(\mathbb{U}_x)=\infty$. The same holds in four dimensions.
        \item[(c)] It is more difficult to find an example, but there are  Feynman integrals where the ML degree is finite but does not match the Euler characteristic. The simplest example we could find is the following arrangement of $m=7$ propagators with $\ell=3$ and $d=2$:
        \begin{equation}
        \begin{split}
            D_1&=y_1^2-m^2, \quad D_2=y_2^2-m^2, \quad D_3=(y_1-y_2)^2-m^2, \\
            &D_4=(y_1-y_3)^2-m^2, 
            \quad D_5=(y_2-y_3)^2-m^2,  \\
            &
            D_6=(y_3-p_1)^2-m^2, \quad D_7=(y_3-p_2)^2-m^2.
        \end{split}
        \end{equation}
        Here $Y = (y_1,y_2,y_3) \in \CC^{2 \times 3}$, and $p_1,p_2\in \CC^2$, $m\in \CC$ are parameters. We have
                \begin{equation}
            \mathrm{MLdeg}(\mathbb{U}_x)\,=\,281\,\,\neq \,\,287 \,=\,|\chi(\mathbb{U}_x)|.
        \end{equation}
        We computed the Euler characteristic by applying inclusion-exclusion, decomposing individual varieties into smooth components, and then applying \cite[Theorem 3.1]{botongEulerCharSlicing}.
    \end{itemize}
\end{example}

\subsection{ML Degree and Euler Characteristic}
Following the examples studied in the previous subsection, we will now initiate a more systematic study of the relation between ML degree and Euler characteristic of the loop-momentum space arrangement $\mathbb{U}_x$. The title of this subsection is taken from \cite[\S6]{cataneseMLDeg}. 

Our main result of this subsection concerns the one-loop case. It turns out that here ML degree and Euler characteristic always match, at least for generic kinematics. This is shown in the following theorem, by reducing the problem to a very affine setup.

\begin{theorem}
\label{thm:MLDegEulerChar1L}
    Consider an arrangement of generic spheres $D_1,\dots ,D_m$ in $d$ dimensions, as in \eqref{eq:sphereProps}. Then
    all the critical points are reduced, and we have
    \begin{equation} \label{eq:MLEsphere}
        \mathrm{MLdeg}(\mathbb{U}_x)\,=\,|\chi(\mathbb{U}_x)|.
    \end{equation}
\end{theorem}
\begin{proof}
We first assume $d \leq m-1$. We claim that
     the arrangement is very affine, so the result follows from \cite{huhMLDeg}. To see this, we explicitly derive the equations cutting out the arrangement as a subvariety of $(\CC^*)^m$. We shall describe the image of the map
    \begin{equation}
    \label{eq:embeddingMapProps}
        \phi:\mathbb{U}_x\rightarrow (\CC^*)^m, \quad Y\mapsto (D_1(Y),\dots ,D_m(Y)),
    \end{equation}
    proving that $\phi$ is a closed embedding. Note that the difference of sphere equations is linear:
    \begin{equation}
        D_i(Y)-D_j(Y)\,=\,2(L_i-L_j)^TY+C_i-C_j.
    \end{equation}
    The $L_i-L_j$ are generic vectors, and $d$ of them are linearly independent since $d\leq m-1$. Hence, we can recover $Y$ from these equations. 
    This provides a unique candidate element $Y(z)$ in the fiber $\phi^{-1}(z)$ for every point $z\in(\CC^*)^m$ in the image. Whether this point is actually in the fiber and hence $z$ in the image is then determined by the equations
    \begin{equation}
        D_i(Y(z))\,=\,z_i \quad  {\rm for} \quad i=1,\dots ,m.
    \end{equation}
    This provides an explicit realization of the image of $\phi$ as a closed subvariety of $(\CC^*)^m$ and hence establishes that $\phi$ is a closed embedding. We conclude that $\mathbb{U}_x$ is very affine.

    The result extends to $d \geq m$. This is essentially the saturation observed in Theorem \ref{thm:mulm} and in particular the bound in Remark \ref{rmk:stastny}. We claimed that $\mathrm{MLdeg}(\mathbb{U}_x)$ is independent of dimension for $d\geq m-1$. To get the same result for the signed Euler characteristic, we use Theorem \ref{th:eulerCharRelations}. To this end we need to show $\chi(\mathcal{Q}_x)=0$ in our setting. Here we have
    \begin{equation}
        \mathcal{Q}_x\,\,=\,\,\left\{(a,Y)\in \PP^{m-1}\times \CC^d\,|\, a_1\cdots a_m (2Y^TL(a)+C(a))\neq 0, \,\,\mathcal{U}(a)=0 \right\}.
    \end{equation}
    We compute the Euler characteristic as in Appendix \ref{app:eulerCharComps}, i.e., we consider the projection $\pi:\mathcal{Q}_x\rightarrow \{a\in \PP^{m-1}\,|\,a_1\dots a_m \neq 0, \,\mathcal{U}(a)=0\}$. The fiber over any point $a$ in the image is
    \begin{equation}
        \pi^{-1}(a)\,\,=\,\,\{Y\in \CC^d\,|\, 2Y^TL(a)+C(a)\neq 0 \}.
    \end{equation}
    We have  $L(a)\neq 0$ since the $L_i$ are affinely independent for $d\geq m-1$. Thus the fiber is the complement of one hyperplane and hence isomorphic to $\CC^{d-1}\times \CC^*$, which implies $\chi = 0$.  By \eqref{eq:eulerCharFibration}, we have $\chi(\mathcal{Q}_x)=0$ for generic sphere arrangements with $d\geq m-1$. As in Theorem \ref{thm:mulm}, we have $|\chi(\mathbb{U}_x)|=|\chi(\mathbb{V}_x)|$, and
    this is independent of $d$ for $d\geq m-1$. In particular, since we have shown the claim for $d\leq m-1$, it now follows also for $d>m-1$.
\end{proof}

\begin{remark}
    The Cayley-Feynman trick played a role in proving (\ref{eq:MLEsphere}).
    Here is an alternative argument. We know from \eqref{eq:critPtYElim} that the critical points of $I_U$ take the form
   \begin{equation}
       Y^*\,\,=\,\,-\frac{\alpha_1^*L_1+\dots +\alpha_m^*L_m}{\alpha_1^*+\dots +\alpha_m^*}.
   \end{equation}
   All critical points lie in the affine span $S$ of the sphere centers $-L_1,\dots ,-L_m$, and hence
      \begin{equation}
       \mathrm{MLdeg}(\mathbb{U}_x)\,=\,\mathrm{MLdeg}(\mathbb{U}_x\cap S).
   \end{equation}
   A topological argument establishes $|\chi(\mathbb{U}_x)|=|\chi(\mathbb{U}_x\cap S)|$, which then leads to the claim.
\end{remark}

A similar argument should work for generic spheres of zero radius, and hence for
the Schubert arrangements in Section \ref{sec:schubert}. Also for some higher-loop integrals, it should be possible to prove equality of ML degree and Euler characteristic by reducing the arrangement to a lower-dimensional one. Indeed, it is a general feature of Feynman integral calculus that the spacetime dimension $d$ is not very significant. A better measure for the ``dimensionality'' is the dimension of the span of the external momenta. See Section \ref{sec:Baikov} for a formulation in the framework of our general propagators. We leave a
more systematic exploration of ML degree and Euler characteristic for higher-loop Feynman integrals for future work.  

\subsection{Finite Morphisms}
\label{sec:finiteMorphisms}

The relationship between Euler characteristic and ML degree is delicate. In this subsection we explore
under which assumptions the two quantities agree. The most established criterion is due to \cite{huhMLDeg}: 
the arrangement should be very affine.
Let us discuss this requirement in more detail. An arrangement $\mathbb{F}_x=\CC^n\setminus V(f_1\cdots f_m)$ is \emph{very affine} if the map (cf.~\eqref{eq:embeddingMapProps})
\begin{equation}
\label{eq:embeddingMap}
    \phi:\mathbb{F}_x\rightarrow (\CC^*)^m , \quad y\mapsto (f_1(y),\dots ,f_m(y)),
\end{equation}
is a closed embedding. This means that $\phi$ realizes the arrangement $\mathbb{F}_x$ as a closed subvariety of $(\CC^*)^m$. We already used this in the proof of Theorem \ref{thm:MLDegEulerChar1L}. A different characterization is the following: $\phi$ is a closed embedding if and only if the fibers $\phi^{-1}(z)$ of $\phi$ are of size at most one (including multiplicity) for all $z\in (\CC^*)^m$ and  $\phi$ is proper (i.e., the preimage $\phi^{-1}(K)$ of every compact set $K\subset(\CC^*)^m$ is compact in $\mathbb{U}_x$). It is clear that this can only be the case if $m\geq d\ell$, since otherwise even the generic fiber of $\phi$ has positive dimension.

In this subsection we relax the condition of very affineness in the following way. We continue to assume that $\phi$ is proper, but we drop the requirement on the fiber size. It turns out that, for the map $\phi$ as in \eqref{eq:embeddingMap}, properness is equivalent to \emph{finiteness}. This means that if $\phi$ is proper, then its fibers are automatically finite but need not have size at most one.
\begin{theorem}

\label{thm:beyondhu}
    If the morphism $\phi$ is proper, and hence finite, then $|\chi(\mathbb{F}_x)|=\mathrm{MLdeg}(\mathbb{F}_x)$.
\end{theorem}
\begin{proof}
    Consider a simple normal crossing compactification $\mathbb{X}$ of $\mathbb{F}_x$ with boundary $B=\mathbb{X}\setminus \mathbb{F}_x$. Now consider an arbitrary irreducible component $E$ of $B$ and assume that $f_i$ is non-zero and finite along $E$ for all $i=1,\dots ,m$. This means that there is a sequence $(y_k)$ in $\mathbb{X}$ converging to a point on the boundary component $E$, such that $\phi(y_k)$ converges to a point in $(\CC^*)^m$. But properness then implies that there is a subsequence of $(y_k)$ which converges to a point in the arrangement complement $\mathbb{F}_x$, which is a contradiction. 
    
    Properness or finiteness thus ensure that,  for every irreducible component $E$ of $B$,
    \begin{equation}
        (\mathrm{ord}_E f_1,\dots ,\mathrm{ord}_E f_m)\,\neq\, 0.
    \end{equation}
    This is the analogue of \cite[Lemma 2.3]{huhMLDeg}. As in \cite[Lemma 2.4]{huhMLDeg}, it follows that the support $D$ of the divisor of $f_1^{\nu_1}\cdots f_m^{\nu_m}$ (i.e., the poles and zeros of the function for integer exponents) is precisely $B$. In particular this means that $D$ is a simple normal crossing divisor.

    We can then invoke \cite[Theorem 5]{cataneseMLDeg} (using the fact that the complement of $D$ is $\mathbb{F}_x$, and hence affine) to establish that the ML degree of $\mathbb{F}_x$ is finite and equals the degree of the top Chern class $c_n(\Omega_{\mathbb{X}}^1(\log D))$.\footnote{This is a topological invariant associated to the vector bundle of one-forms on $\mathbb{X}$ with logarithmic singularities along $D$. The precise definition is immaterial for our argument.} The {\em logarithmic Poincar\'e-Hopf theorem}, as used in \cite[\S 2.4]{huhMLDeg},
     then relates this to the Euler characteristic. This proves the assertion.
\end{proof}

While finiteness seems like an abstract condition, it can 
be tested in practice with a computer algebra system.
To do this, we consider the polynomial ideal
\begin{equation}
\label{eq:finitenessIdeal}
    I=\langle z_1-f_1(y),\dots ,z_m-f_m(y),1-z_0z_1\dots z_m\rangle \subset \CC[y_1,\dots ,y_n,z_0,z_1,\dots ,z_m] .
\end{equation}
This is an ideal in the polynomial ring of both domain and target variables. 
Here we introduced a new variable $z_0$, which together with the relation 
$z_0z_1\dots z_m=1$, allows us to express Laurent polynomials in $z_1,\dots ,z_m$ as polynomials in $z_0,z_1,\dots ,z_m$. 
We will show in Appendix \ref{app:checkingFiniteness} that
finiteness of $\phi$ is equivalent to the condition that the elimination ideal
\begin{equation}
\label{eq:finitenessElimIdeal}
    I_j\,\,=\,\, I \, \cap \, \CC[z_0,\dots ,z_m,y_j]
\end{equation}
contains a monic polynomial of positive degree in $y_j$ for all $j=1,\dots ,n$. 
Here {\em monic} means that the highest degree term in $y_j$ has a scalar coefficient, i.e., does not depend on the $z_i$. We can check this by a Gröbner basis calculation. Namely we compute a Gröbner basis with respect to a lexicographic ordering such that $y_1,\dots ,y_{j-1},y_{j+1},\dots ,y_n$ are eliminated and $y_j>z_i$ for all $i$. 
This can be done in standard computer algebra systems.

\begin{example}[Two circles]
    As a simple illustration of this test, consider the two circles
    \begin{equation}
        D_1(Y)\,=\,y_1^2+y_2^2+2y_1-1 \quad {\rm and} \quad D_2(Y)\,=\,y_1^2+y_2^2-4.
    \end{equation}
    We compute the elimination ideals $I_1$ and $I_2$ as above, and we find
    \begin{equation}
        2y_1-z_1+z_2+3 \,\in\, I_1 \quad {\rm and} \quad 4y_2^2+z_1^2+z_2^2-2z_1z_2-6z_1+2z_2-7\,\in\, I_2.
    \end{equation}
    Both $I_1$ and $I_2$ contain a monic polynomial, and thus the map $\phi$ is finite. By dropping the linear term in $D_1$ we recover the case of two concentric circles in Example \ref{ex:fourarrangements} (a), where the ML degree of $\mathbb{U}_x$ was infinite. Indeed a Gröbner basis for $I_1$, for example, is given by
    \begin{equation}
        I_1=\langle z_1-z_2-3,z_0z_2^2+3z_0z_2-1\rangle.
    \end{equation}
    Hence $I_1$ contains no monic polynomial of positive degree in $y_1$, and $\phi$ is  now not finite.
\end{example}

While the criterion of finiteness is simple to check, it does not suffice to explain the many instances of equality between ML degree and Euler characteristic observed for Feynman integrals in the loop-momentum representation. There is also a commonly used variant of the Lee-Pomeransky representation where the coordinate hyperplanes are not removed, see e.g., \cite{Lee:2013hzt,Chestnov:2026mpo}. This also leads to arrangements which are not very affine. Still, also in this setup, it is frequently seen in practice that Euler characteristic and ML degree agree. 

Very affineness and finiteness are practical criteria, but they are too weak for the application to Feynman integrals.
 The criterion in \cite[Theorem 19]{cataneseMLDeg} is stronger but difficult to check in practice. This calls for a systematic study of the relation between Euler characteristic and ML degree with the goal of finding a middle ground, i.e., a more powerful criterion that is still simple to check, and hence of use for Feynman integral practitioners. 
 
\section{Baikov Geometry}
\label{sec:Baikov}

We now turn to a Feynman integral representation which we have not considered so far: the \emph{Baikov representation}. We 
introduce this representation in our general setup of propagators. Throughout this section we will assume that $d$ is large. To this end we need a notion of dimension $e$ of the span of the external momenta. A good guess is the definition
\begin{equation}
\label{eq:eBaikovDefNaive}
    e\,=\,\mathrm{rank}\begin{pmatrix}
        L_1 & L_2 & \cdots & L_m
    \end{pmatrix}.
\end{equation}
This definition depends on our choice of origin in the affine space $\CC^{d\times \ell}$. Namely, if we shift $Y\rightarrow Y+A$ for some $A\in \CC^{d\times \ell}$ then this leads to an effective shift $L_i\rightarrow L_i+AQ_i$ (and an irrelevant shift of $C_i$). This shift can change the rank in \eqref{eq:eBaikovDefNaive}. In the following we assume that the $L_i$ are chosen such that $e$ in \eqref{eq:eBaikovDefNaive} attains its minimum. This is our  definition of $e$. For completeness we note that an invariant formula for this value is the
   \emph{relative rank}
\begin{equation}
    \mathrm{rank}(Q|L)\,\,:=\,\,\mathrm{rank}\begin{pmatrix}
        Q_1 & \dots & Q_m \\ L_1 & \dots & L_m
    \end{pmatrix}\, -\, \mathrm{rank} \begin{pmatrix}
        Q_1 & \dots & Q_m \end{pmatrix}.
\end{equation}

We factor the $d\times m\ell$ matrix in \eqref{eq:eBaikovDefNaive}   according to its rank:
\begin{equation}
\label{eq:according}
    \begin{pmatrix}
        L_1 & \cdots & L_m
    \end{pmatrix}\,\,=\,\,U \begin{pmatrix}
        N_1 & \cdots & N_m
    \end{pmatrix}.
\end{equation}
Here $U$ is a $d\times e$ matrix of rank $e$, and $N_1,\dots ,N_m$ have size $e\times \ell$. We view
 $U$ as the matrix of independent external momenta. The $N_i$ record how they enter the $m$ propagators.

We now define the Baikov polynomial as follows. Its number of variables equals
\begin{equation}
    n\,\,=\,\,\frac{\ell(\ell+1)}{2}+\ell e .
\end{equation}
For $\ell=1$ (and generic $L_i$) we have $n=e+1=m$ since $d$ is large. For $\ell>1$ we generally have $n\geq m$. We next choose $n-m$ auxiliary propagators $D_{m+1},\dots ,D_n$.
 The number $n$ of propagators is the number of independent entries of the matrices $Y^TY$ and~$Y^TU$. 
 The auxiliary  propagators should be chosen such that the following linear system is invertible:
\begin{equation}
\label{eq:baikovVarsAsProps}
    z_i\,\,=\,\,\tr(Y^TYQ_i)\,+\,2\tr(Y^TUN_i)\,+\,C_i \quad {\rm for} \quad i=1,\dots ,n.
\end{equation}
Thus we can express $Y^TY$ and $Y^TU$ as affine-linear polynomials in $z_1,\ldots ,z_n$ with coefficients depending on the
parameters $Q_i,N_i$ and $C_i$. The \emph{Baikov polynomial} is defined~as 
\begin{equation}
\label{eq:baikovPoly}
    B(z_1,\dots ,z_n)\,\,=\,\,\det\begin{pmatrix}
        Y^TY \,& \,Y^T U \\ U^TY \,&\, U^T U
    \end{pmatrix},
\end{equation}
where the matrices $Y^TY$ and $Y^TU$ are replaced by their expressions in terms of the $z_i$. 
The symmetric determinant $B$ is an  inhomogeneous polynomial in $z_1,\ldots,z_n$. It has
 degree $\ell+e$ if $e \leq \ell$ and degree $2\ell$ if $e \geq \ell$. Note that $U^TU$ is invertible since $U$ is of full rank $e$.

\subsection{The One-Loop Case}

We first examine the case of $\ell=1$, where $D_1,\dots ,D_m$ are
generic spheres in $\CC^d$. 
Here the Baikov polynomial has a nice description.
Using the notation from Section \ref{sec:Spheres}, let $l_{ij}$ be the $j$th entry of vector $L_i$. The idea of the Baikov representation is to change variables from the loop momenta to the propagators themselves. It is hence natural to consider the map
\begin{equation}
    \phi\,:\,\CC^{d}\setminus V(D_1\dots D_m)\rightarrow (\CC^*)^m, \quad Y\mapsto (D_1(Y),\dots ,D_m(Y)).
\end{equation}
In the following we assume $d\geq m$, so the map $\phi$ has generically non-empty fibers. 
For a generic point $z\in (\CC^*)^m$, the fiber is a sphere of dimension $d-m$. The Baikov polynomial 
 captures when the fibers become singular. The \emph{branch locus} of the map $\phi$ is defined to be
\begin{equation}
    \mathcal{B}(\phi)=\left\{ z\in (\CC^*)^m\,\middle| \, \exists Y\in \phi^{-1}(z):\mathrm{rank}(J_\phi(Y))<m \right\},
\end{equation}
where $J_\phi$ is the $m \times d$ Jacobian matrix of the map $\phi$. Then we have the following result.
\begin{theorem}

    The branch locus $\mathcal{B}(\phi)$ is a hypersurface in $(\CC^*)^m$, defined by the polynomial
    \begin{equation}
    \label{eq:oneLoopBaikov}
        B(z_1,\dots ,z_m)\,\,=\,\,\det \left[\frac{z_i - C_i + z_j -C_j}{2} +  \sum_{k=1}^d l_{ik} l_{jk} \right]_{1 \leq i,j \leq m} .
    \end{equation}
    This $m \times m$ determinant agrees with the Baikov polynomial \eqref{eq:baikovPoly} for $\ell=1$.
\end{theorem}

\begin{proof}
The rows of the matrix $J_\phi$ are the vectors $2(Y+L_i)^T$ for $i=1,\dots ,m$. 
This matrix drops rank precisely when $-Y$ is in the affine span of the $L_i$, i.e., for some $\lambda_i$ we have
    \begin{equation}
        Y=-\sum_{i=1}^m \lambda_i L_i, \qquad \sum_{i=1}^m\lambda_i=1.
    \end{equation}
    One way to see this is to subtract one of the rows of $J_\phi(Y)$ from the others. 
    
    Using this we can now obtain a parametrization of the image, i.e., of the branch locus
    \begin{equation}
    \label{eq:branchLocusParam}
        \mathcal{B}(\phi)=\{z\in (\CC^*)^m\,\,|\,\,\exists\lambda \in \CC^m : \lambda^T \boldsymbol{1}=1 \text{ and } z=\lambda^TH\lambda \, \boldsymbol{1}-2H\lambda+C\},
    \end{equation}
    where $\boldsymbol{1}=(1,\dots ,1)^T\in \CC^m$, $C=(C_1,\dots ,C_m)^T$ and $H=(\sum_{k=1}^dl_{ik}l_{jk})_{1\leq i,j\leq m}$. To turn this parametrization into an equation defining the variety we need to eliminate the $\lambda_i$. Using $\lambda^T H\lambda=\lambda^TC-\lambda^Tz$ we can rewrite the second equation in \eqref{eq:branchLocusParam} in the matrix form
    \begin{equation} \label{eq:2Hmatrix}
        \left[ \,2H+(z-C)\boldsymbol{1}^T+\boldsymbol{1}(z-C)^T\,\right]\lambda\,\,=\,\,0.
    \end{equation}
    This has a non-zero solution (which can be normalized to satisfy $\lambda^T\boldsymbol{1}=1$) precisely when the 
matrix in        \eqref{eq:2Hmatrix} is singular.
    We claim that its determinant is the Baikov polynomial  $B(z)$ in  \eqref{eq:baikovPoly}. 
We can lower the rank of the matrix (\ref{eq:according})      by shifting $Y$ by  $L_1$. This gives
    \begin{equation}
        e\,=\,\mathrm{rank}\begin{pmatrix}
            0 \,& \, L_2-L_1 \,&\, \cdots\,&\, L_m-L_1 
        \end{pmatrix}\,= \, m-1.
    \end{equation}
    Setting $U=\begin{pmatrix} L_2-L_1 & \cdots L_m-L_1  \end{pmatrix}$, 
    the rank $e$ factorization of the above matrix is simply
    \begin{equation}
        \begin{pmatrix}
            0 & L_2-L_1 & \cdots L_m-L_1 
        \end{pmatrix} \,\, = \,\, U\,
        \begin{pmatrix}
            0 & I_{e\times e}
        \end{pmatrix}.
    \end{equation}
    The matrix in \eqref{eq:baikovPoly} is then the Gram matrix of the vectors $Y,L_2-L_1,\dots ,L_m-L_1$. Its determinant precisely equals  \eqref{eq:oneLoopBaikov}, after we express $z_1,\ldots,z_n$ as in \eqref{eq:baikovVarsAsProps}. 
\end{proof}

The theorem interprets the Baikov polynomial geometrically: it defines the branch locus of $\phi$.
We could take this as the definition, at least for $\ell=1$.
 A geometric study of the Baikov hypersurface at higher loops, and in the regime of small $d$, 
is left for future work.

\subsection{Baikov Polynomials are Homaloidal}
\label{sec:baikovHomaloidal}

While the Baikov representation is close in spirit to the loop-momentum representation, there is a very direct and surprising connection to the Lee-Pomeransky representation, first pointed out in \cite{Chen:2023eqx}. In what follows we give a self-contained review of this result,
and we develop a connection to the concept of \emph{homaloidal polynomials} from algebraic geometry~\cite{dolgachevHomaloidal}.

Consider a homogeneous polynomial $f$ in $n\!+\!1$ variables $z_0,z_1,\dots ,z_n$. Its \emph{polar map} is
\begin{equation}
\label{eq:polarMap}
    \PP^n\,\rightarrow \,\PP^n, \quad z\,\mapsto\, \nabla f(z)=[\partial_{z_0}f(z):\cdots :\partial_{z_n}f(z)].
\end{equation}
This is a rational map. It is undefined at the singular points of $V(f)$, where all $\partial_{z_i}f$ vanish.
  The polynomial $f$ is \emph{homaloidal} if the polar map is \emph{birational}, i.e.~it has a rational inverse.

There is an interesting equivalent characterization of homaloidal polynomials, based on the \emph{multiplicative Legendre transform}
\cite[\S 2]{dolgachevHomaloidal}.
 This is a transformation on homogeneous polynomials $f$ in $n+1$ variables which is defined as follows. Given $f$ as above, we set
\begin{equation} \label{eq:wz}
    w_i\,\,=\,\,\frac{\partial_{z_i}f(z)}{f(z)} \quad {\rm for} \quad i=0,1,\ldots,n.
\end{equation}
Define $z(w)$ by inverting (\ref{eq:wz}).  The multiplicative Legendre transform of $f$ is the~function
\begin{equation}
\label{eq:multLegTransf}
    f_*(w)\,\,=\,\,\frac{1}{f(z(w))}.
\end{equation}
Etingof {\it et al.} \cite{ekpFourier} showed that
homaloidal polynomials are precisely those for which the multiplicative Legendre transform is a rational function.
For a proof see \cite[Theorem 2]{dolgachevHomaloidal}.

The first interesting observation is that all Baikov polynomials
of Feynman integrals are homaloidal after homogenization.
Indeed, they belong to an interesting class of homaloidal polynomials given by determinants. 
Let us first state and prove the general result, and then come back to $\mathcal{B}(z)$.
   Let $M$ be a symmetric $\ell \times \ell$ matrix, and let $X$ be an $\ell \times e$ matrix, both with entries that are variables. We also fix a symmetric $e \times e$ matrix $G$ whose entries are complex numbers. Define the polynomial $F(M,X,t)$ given by the homogenization of 
\begin{equation}
\label{eq:blockMatF}
    F(M,X,t=1)\,\,=\,\,\det \begin{pmatrix} M & X \\ X^T& G \end{pmatrix},
\end{equation}
where $t$ is the homogenizing variable. The key statement is  the following. This was essentially shown by Chen \cite{Chen:2023eqx},
albeit in a rather different language.
\begin{theorem}[Chen]
\label{thm:baikovHomaloidal}
    The polynomial $F(M,X,t)$ is homaloidal as long as $G$ is invertible. Its multiplicative Legendre transform is given by the rational function (with $r = {\rm min}(\ell,e)$)
    \begin{equation}
    \label{eq:multLegTransfF}
        F_*(Q,N,C)\,\,=\,\,\frac{\det(Q)}{r^r \,\det(G)}\, \left( C - \frac{1}{4}\tr( Q^{-1} N^T G N) \right)^r.
    \end{equation}
\end{theorem}
\begin{proof}
    Using the Schur complement, our homogeneous polynomial~is
\begin{equation}
\label{eq:Fdef}
F(M,X,t) \,\, =\,\, {\rm det}(G) \, t^r\, {\rm det}(Z),
\quad {\rm where} \,\,
Z \, = \, M - \frac{1}{t} X G^{-1} X^T. 
\end{equation}
We claim that the polar map  \eqref{eq:polarMap} is birational. It suffices to show this 
for the logarithmic gradient  $\nabla {\rm log}(F)$, and this is what we shall do.
The logarithmic derivatives are
\begin{equation}
\label{eq:logder}
\begin{matrix} \nabla_M {\rm log}(F) & = &  Z^{-1} & =:& Q , \smallskip \\
\nabla_X {\rm log}(F) & = & - \frac{2}{t} Z^{-1} X G^{-1} &=: & N^T, \smallskip \\
\partial_t {\rm log}(F) & = & \frac{r}{t} \,+ \, \frac{1}{t^2} \tr( Z^{-1} X G^{-1} X^T) & =: & C.
\end{matrix}
\end{equation}
Our claim says that $M,X,t$ can be recovered rationally from $Q,N,C$. 
To prove this, we~set
\begin{equation}
\label{eq:firstset}
 \, h \, = \,
\frac{1}{4}\tr( Q^{-1} N^T G N)
\,\,= \,\, \frac{1}{t^2} \tr( Z^{-1} X G^{-1} X^T) .
\end{equation}
The identity on the right is checked by direct computation.
We see that $C = r/t + h$. With this, we can recover the homogenizing coordinate
$t$ from the triple $Q,N,C$ as follows:
$$ t \,=\, \frac{r}{C-h}. $$
Now that we know $t$, the rectangular block in our matrix \eqref{eq:blockMatF} is recovered as follows:
$$ X\, =\, -\frac{t}{2} Q^{-1} N^T G. $$
Finally, we find the upper left block in \eqref{eq:blockMatF} from
the equation on the right in (\ref{eq:Fdef}):
$$ M\,\,=\,\, Z \,+\, \frac{1}{t} X G^{-1} X^T.$$
By combining the last three formulas, we get the rational inverse to
$\,\nabla {\rm log}(F)$.

Finally we must show that \eqref{eq:multLegTransfF} is the multiplicative Legendre transform of $F$, which we now know to be rational. To check the defining equation \eqref{eq:multLegTransf}, we use (\ref{eq:firstset}) to~write
$$ F_*(Q,N,C) \, = \, \frac{{\rm det}(Z^{-1}) }{r^r \,{\rm det}(G)} \bigl(C-h \bigr)^r \,\, = \,\, \frac{t^{-r}} {{\rm det}(Z) \,{\rm det}(G)} \, .  $$
This is precisely the reciprocal of the Baikov polynomial $F$, as given on the left in (\ref{eq:Fdef}).
\end{proof}

Since the Baikov polynomial has the form \eqref{eq:blockMatF} up to a linear change of variables (which does not spoil the homaloidal property), we immediately conclude that the Baikov polynomial is  homaloidal. We can now furthermore relate the multiplicative Legendre transformation to the Lee-Pomeransky polynomial. To this end let us start from $F_*(Q,N,C)$ and perform a change of variables from the $n+1$ variables $(Q,N,C)$ to $a_0,\dots ,a_n$ by setting
\begin{equation}
\label{eq:summedParamsBaikov}
    Q\,=\,\sum_{i=1}^n a_i Q_i, \quad N\,=\,2\sum_{i=1}^n a_i N_i, \quad C\,=\,a_0+\sum_{i=1}^na_iC_i .
\end{equation}
Under this change of variables we find
\begin{equation}
    \det Q\,=\,\mathcal{U}(a), \qquad C - \frac{1}{4}\tr( Q^{-1} N^T G N)\,=\,\frac{a_0\mathcal{U}(a)+\mathcal{F}(a)}{\mathcal{U}(a)},
\end{equation}
using the expressions \eqref{eq:symanzikPolys} and by replacing $G=U^TU$. We hence find the Lee-Pomeransky polynomial $\mathcal{G}(a)$ in the multiplicative Legendre transform of the Baikov polynomial:
\begin{equation}
    B_*(a)\,\,=\,\,\frac{1}{r^r \det(U^TU)}\,\frac{\mathcal{G}(a)^r}{\mathcal{U}(a)^{r-1}} .
\end{equation}
We can make the connection more direct by starting from a different homogenization of the Baikov polynomial, namely $\widetilde{B}(z,t)=t^{1-r}B(z,t)$. This is a Laurent polynomial. By following the same steps as in the proof of Theorem \ref{thm:baikovHomaloidal},
we find that its multiplicative Legendre transform 
$\widetilde{B}_*(a) $ is as follows. This is precisely the relation found by Chen \cite{Chen:2023eqx}:
\begin{equation}
    \widetilde{B}_*(a)\,\,=\,\,\frac{\mathcal{G}(a)}{\det(U^TU)} .
\end{equation}
Here the Lee-Pomeransky polynomial corresponds to the enlarged $n$-propagator arrangement. We can recover $\mathcal{G}(a)$ of the original $m$ propagators by setting $a_{m+1}=\dots =a_n=0$.

\subsection{Relation to Dimensional Regularization}

Let us now close the circle from  Baikov geometry to our earlier sections where we investigated relations between critical points of various Feynman integrands. In this section, the Baikov representation led us to
 a new integrand with generic exponent $\sigma=(d-\ell-e-1)/2$:
 \begin{equation}
    I_B\,\,=\,\,B(z)^{\sigma}\, z_1^{-\nu_1}\cdots z_m^{-\nu_m}.
\end{equation}
Note that only $z_1,\dots ,z_m$ appear as factors. The integrand  yields the \emph{Baikov arrangement}
\begin{equation}
    \mathbb{B}_x\,\,=\,\,\CC^n\setminus V\bigl(z_1\cdots z_m B(z) \bigr).
\end{equation}
We now seek the relation between the ML degree and Euler characteristic of 
the Baikov arrangement $\mathbb{B}_x$ and those of the other arrangements we considered in this paper.

We can quickly establish the relations by using the following trick. We can understand the Baikov representation as the dimensionally regulated loop-momentum representation in disguise. To see this, let us change variables from $z_1,\dots ,z_n$ to the $n$ independent elements of the matrices $Z$ and $X$ which are defined as follows,
using the notation in Theorem \ref{thm:baikovHomaloidal}:
\begin{equation}
\label{eq:baikovZ}
    X=Y^TU, \qquad Z=Y^TY-XG^{-1}X^T, \quad \text{with} \quad G=U^T U.
\end{equation}
In terms of these new variables, the Baikov coordinates $z_i$ are expressed as follows:
\begin{equation}
    z_i\,=\,\tr(XG^{-1}X^TQ_i)\,+\,2\tr(XN_i)+C_i\,+\,\tr(ZQ_i).
\end{equation}
This is precisely the expression $\widetilde{D}_i(Y,Z)$  in Section \ref{sec:DimReg},
after identifying the $Z$ matrices and
\begin{equation}
\label{eq:baikovDimRegIdent}
    Y \leftrightarrow H^TX^T, \quad L_i \leftrightarrow H^{-1}N_i. 
\end{equation}
Here $H$ is any $e\times e$ matrix which satisfies $G^{-1}=HH^T$. 

By the Schur complement formula, the Baikov polynomial  in  $(Z,X)$ variables factors~as
\begin{equation}
    B(Z,X)\,\,=\,\,\det G \,\det Z.
\end{equation}
The Baikov arrangement thus equals the dimensionally regulated loop-momentum arrangement with the identifications \eqref{eq:baikovDimRegIdent} and with $e$ playing the role of $d$. We can thus follow the same steps as in Section \ref{sec:dimRegCritPtBij} and Appendix \ref{app:proofEulerCharRelsDimReg} to reach the Feynman/Lee-Pomeransky representation. 
The only thing to be checked is that we find the same Symanzik polynomials. While this is clear for the polynomial $\mathcal{U}$,
 for the polynomial $\mathcal{F}$ the crucial point~is 
\begin{equation}
    (H^{-1}N(a))^TH^{-1}N(a)\,=\,N(a)^TGN(a)\,=\,(UN(a))^TUN(a)\,=\,L(a)^TL(a).
\end{equation}
Thus the Symanzik polynomials indeed agree, and we can hence immediately conclude that
\begin{equation}
\label{eq:MLdegBaikovRels}
    \mathrm{MLdeg}(\mathbb{B}_x)=\mathrm{MLdeg}(\mathbb{V}_x)=\mathrm{MLdeg}(\mathbb{W}_x) \quad \text{and} \quad |\chi(\mathbb{B}_x)|=|\chi(\mathbb{V}_x)|=|\chi(\mathbb{W}_x)|.
\end{equation}

Let us further comment on the identification made above. While we have introduced it as a trick to recycle computations we already did, 
it is also very natural. Recall that the dimensionally regulated loop-momentum representation arises by splitting the full spacetime dimension $\delta$ into a ``physical part'' $d$ and a regulating part $\delta-d$. We viewed $\delta$ as arbitrarily large, and in the end it became a generic parameter. In this section, we 
focused on the case where $d$ is large. It hence plays a similar role as the $\delta$ in dimensional regularization. A natural choice for the physical dimension is then given by the dimension prescribed by the external momenta, i.e., by $e$. Thus it is natural to compare the Baikov representation to the dimensionally regulated representation with physical dimension $e$. Indeed we can view the matrix $U(U^TU)^{-1}U^T$ as projecting onto the $e$-dimensional physical subspace. 
The matrix $Z$ in \eqref{eq:baikovZ} plays the role of the Gram matrix in the unphysical extra dimensions.

\section{Conclusions and Outlook}
\label{sec:Conclusion}

In this paper we studied the hypersurface arrangements defined by Feynman integrands. We used  nonlinear algebra to
investigate the critical points of the integrands. 
Our point of departure was the loop-momentum representation and the associated arrangement of propagators. We  considered a general definition of propagators as a class of quadratic polynomials in a matrix argument $Y$, with their degree-two part constrained by rotational/Lorentz symmetry. While interesting  in their own right, our propagators $D(Y)$
encompass the standard Feynman propagators in many common choices of variables, such as loop momenta, dual momenta, embedding-space variables, or momentum twistors.

We related the loop-momentum representation to other familiar representations such as the Feynman and the Lee-Pomeransky representation. We have done so on a purely algebraic level, by using an algebraic version of the Feynman trick: the Cayley-Feynman trick. This
led to precise bijections between (subsets of) the critical points associated to the different integrands. In particular,
 we pointed out some subtle mismatches.

A second important part of this paper has been the study of Landau analysis from the perspective of the Euler discriminant, i.e., by tracking critical points. We established how this point of view relates to the Landau equations: critical points escaping to the boundary of the arrangement create solutions to the Landau equations. We provided a ``dictionary'' from the terminology of Landau analysis to the algebraic language of critical points.

Apart from our general discussion, we also presented two noteworthy case studies. We considered sphere arrangements associated to generic one-loop integrals, and we discussed Schubert and incidence arrangements in (products of) the Grassmannian $\mathrm{Gr}(2,4)$. The latter arise  from massless planar Feynman integrals in four dimensions, as well as from the amplituhedron geometry. In particular,
we answered a question posed in \cite{Hollering:2026gjz} on the relation between Landau analysis in the Grassmannian formulation of Feynman integrals, and Landau analysis in the Lee-Pomeransky representation, as considered in \cite{Mizera:2021icv,Fevola:2023fzn}.

An important subtlety underlying the discussion in our paper is the delicate relationship between Euler characteristic and ML degree. We 
reviewed and illustrated it with examples, some drawn from  Feynman integrals. We also established a slight improvement on the very affineness assumption of Huh's Theorem \cite{huhMLDeg}. In our view, Feynman integrals call for a bigger improvement in checkable criteria to establish equality between Euler characteristic and ML degree. This is an interesting question that we leave for future work.

Another topic we have only scratched the surface of is the geometry of the Baikov representation. We have reviewed a relation between the Baikov and the Lee-Pomeransky representation, due to \cite{Chen:2023eqx}, and pointed out a connection to homaloidal polynomials. Furthermore we have given a simple geometric interpretation of the one-loop Baikov polynomial as the branch locus of the natural map from the propagator arrangement to the algebraic torus. It is an interesting question how this generalizes to higher loop orders, both in the democratic, and in the loop-by-loop Baikov representations. Also the geometry of the Baikov representation in small integer dimensions is an interesting target for further study.

Apart from the directions above, it will be interesting to further explore the novel viewpoint on Landau analysis via critical points. As already sketched in the main text, one should properly formulate and implement how to extract not only the kinematic constraints leading to Landau singularities, but also their nature and on which Riemann sheet they occur. It would be interesting to understand which Landau solutions can be recovered from escaping critical points. A natural question would for example be, whether one can classify the infrared regions of the integrand arrangement from the point of view of critical points. 

Also the dimensionally regulated Landau equations \eqref{eq:dimRegLandauEqs} deserve further study. In particular their relation to the standard Landau equations does not seem obvious. A natural first question would be how we can generally lift a solution to the standard Landau equations to a solution to the dimensionally regulated Landau equations.

Finally, a mathematically interesting target for further study are the generic propagator arrangements considered in Section \ref{sec:genericarr}. As we have argued there, the propagators provide an interesting middle ground between linear hyperplanes and general quadratic hypersurfaces. In particular we have established a saturation phenomenon for the ML degree at high $d$. It would be interesting to rigorously prove the sharp bound $d\geq m-1$ as well.

\begin{appendix}

\section{Euler Characteristic Computations}
\label{app:eulerCharComps}

In this appendix we provide some topological Euler characteristic computations that are omitted in the main text, which 
emphasizes nonlinear algebra. In particular we will establish relations between the Euler characteristics of various arrangements considered in the main text, as stated in Theorems \ref{th:eulerCharRelations} and \ref{thm:eulerCharRelsDimReg}. Furthermore we will derive the Euler characteristic \eqref{eq:m1m2b} of the general two-loop Grassmannian propagator arrangement in \eqref{eq:m1m2}.

For convenience of the reader, we collect some useful properties of the Euler characteristic.
  The first  is the \emph{inclusion-exclusion} property: for topological spaces $M,N$ we~have
\begin{equation}
    \chi(M\cup N)\,=\,\chi(M)+\chi(N)-\chi(M\cap N).
\end{equation}
This implies
\begin{equation}
\label{eq:eulerCharIncExc2}
    \chi(M\setminus N)\,=\,\chi(M)-\chi(N).
\end{equation}
Another basic property is the \emph{homotopy invariance} of the Euler characteristic. This essentially means that smooth deformations do not change the Euler characteristic. In particular, if a topological space $M$ is $\emph{contractible}$, i.e., can be deformed to a point, 
then~$\chi(M)=1$.

The next property, which we make frequent use of in this appendix is \emph{fiber integration}. Namely, 
for a map $\phi:E\rightarrow B$, which we think of as a fibration, we have 
\begin{equation}
\label{eq:eulerCharIntegration}
    \chi(E)\,\,=\,\,\int_B \chi(\phi^{-1}(b))\mathrm{d}\chi(b).
\end{equation}
See e.g., \cite{viroEulerCharInt} or \cite[Corollary 3.13]{joyceConstructibleFcts} for details and precise technical assumptions.
In practice, the equality in (\ref{eq:eulerCharIntegration}) 
means that we sum over all fibers $F$ of $\phi$ with distinct Euler characteristics and multiply them by the Euler characteristic of the associated base $B_F$:
\begin{equation}
\label{eq:eulerCharFibration}
    \chi(E)\,\,=\,\,\sum_F\chi(F)\chi(B_F) .
\end{equation}
In all cases we will consider, the sum in \eqref{eq:eulerCharFibration} has only one term. In particular we can obtain the Euler characteristic $\chi(E)$ by computing that of the non-trivial fiber, and the Euler characteristic of the part of the base space over which this fiber lives. 

The final property we need is the \emph{localization formula}, see e.g., \cite[Corollary 2]{bialynickiEulerCharLoc}. To state it, assume that there is an action of a torus $T=(\CC^*)^r$ on a smooth variety $M$. Then
\begin{equation}
\label{eq:eulerCharLocalization}
    \chi(M)\,\,=\,\,\chi(M^T),
\end{equation}
where $M^T$ is the fixed point locus of the action of $T$ on $M$.

\subsection{Proof of Theorem \ref{th:eulerCharRelations}}
\label{app:proofEulerCharRels}

We now prove the relations between the Euler characteristics of the arrangements $\mathbb{U}_x,\mathbb{T}_x,\mathbb{V}_x$ and $\mathbb{W}_x$. To derive the first identity in \eqref{eq:eulerCharRelations}, we proceed very similarly as in the proof of \cite[Theorem 2.2]{Fevola:2024acq}. Namely, we consider the fibers of the projection to the loop momenta:
\begin{equation}
    \pi_2:\mathbb{T}_x\rightarrow \mathbb{C}^{d\times \ell}, \quad (a,Y)\mapsto Y \,.
\end{equation}
First suppose $Y\in \mathbb{U}_x$. The fiber $\pi_2^{-1}(Y)$ is 
defined by one linear equation with $m$ terms in $\PP^{m-1}\setminus V(a_1\cdots a_m)$.
Geometrically, it is  the complement of $m+1$ hyperplanes in $\PP^{m-1}$,
 which are in general position since $D_i(Y)\neq 0$ for all $i$.
Thus $\chi(\pi_2^{-1}(Y))=(-1)^{m-1}$. 
Next suppose $Y\in \mathbb{C}^{d\times \ell}\setminus\mathbb{U}_x $.
 Without loss of generality, we can assume $D_1(Y)=0$. Then 
\begin{equation}
    \pi_2^{-1}(Y)\,\simeq \,\mathbb{C}^* \times \left(\PP^{m-2}\setminus V(a_2 \cdots a_m \,(a_2D_2+\dots +a_mD_m))\right).
\end{equation}
The $\CC^*$-factor implies $\chi(\pi_2^{-1}(Y))=0$.
Using \eqref{eq:eulerCharFibration} we now conclude the first identity in \eqref{eq:eulerCharRelations}.
The second identity in \eqref{eq:eulerCharRelations} was shown in \cite[Theorem 3.14]{Fevola:2023fzn}, see also \cite[Cor.~49]{Bitoun:2017nre}.

We now turn to the third identity. Using \eqref{eq:eulerCharIncExc2}, we have
$\,  \chi(\mathbb{T}_x)=\chi(\widetilde{\mathbb{S}}_x)+\chi(\mathcal{Q}_x) $, with $\widetilde{\mathbb{S}}_x=\mathbb{T}_x\setminus\mathcal{Q}_x$, cf.~\eqref{eq:Sarr}.
We claim that $\chi(\widetilde{\mathbb{S}}_x) = (-1)^{d\ell}\chi(\mathbb{V}_x)$.
To prove this, we consider
\begin{equation}
    \pi_1:\widetilde{\mathbb{S}}_x \rightarrow \PP^{m-1}\setminus V(a_1\cdots a_m\,\mathcal{U}(a)), \quad (a,Y)\mapsto a .
\end{equation}
As above, we examine the fibers of this map. To this end, we first note that 
$$
  \!\!  \mathcal{L}(a,Y)=\tr\left( (Y+L(a)Q(a)^{-1})^T \!\! \cdot (Y+L(a)Q(a)^{-1}) \cdot Q(a)\right)+\frac{\mathcal{F}(a)}{\mathcal{U}(a)} 
\,\,\,\hbox{
for $(a,Y)\in \widetilde{\mathbb{S}}_x$.}
$$ Let $a\in \PP^{m-1}\setminus V(a_1\cdots a_m\,\mathcal{U}(a))$ with $\mathcal{F}(a)=0$, and replace
 $Y\rightarrow Y-L(a)Q(a)^{-1}$.
   Then $\pi_1^{-1}(a)$ is the complement of a contractible cone $\{\tr(Y^TYQ(a))=0\}$. Hence $\chi(\pi_1^{-1}(a))=0$.
   
Next, suppose  $a\in \PP^{m-1}\setminus V(a_1\cdots a_m\,\mathcal{U}(a))$ with $\mathcal{F}(a)\neq 0$.
This is equivalent to $a \in \mathbb{V}_x$.
After a suitable coordinate change, the fiber $\pi_1^{-1}(a)$  is the complement of
\begin{equation}
    \{z_1^2+ z_2^2 + \cdots + z_{d\ell}^2+1=0 \} \quad {\rm in} \,\,\,  \mathbb{C}^{d\ell}.
\end{equation}
Hence, $\chi(\pi_1^{-1}(a))=(-1)^{d\ell}$. This implies the assertion,
  again using \eqref{eq:eulerCharFibration}.

\subsection{Proof of Equation \texorpdfstring{\eqref{eq:m1m2b}}{(6.8)}}
\label{app:m1m2Proof}
Let us derive \eqref{eq:m1m2b} by a direct computation. Inclusion-exclusion gives the decomposition
\begin{equation}
\label{eq:grassmannEulerCharIncExc}
    \chi(\mathbb{U}_x)=S_{m_1+1}S_{m_2+1}-\sum_{a=0}^{m_1}\sum_{b=0}^{m_2}(-1)^{a+b}\binom{m_1}{a}\binom{m_2}{b}(F_{a,b}-F_{a+1,b}-F_{a,b+1}+G_{a,b}).
\end{equation}
Here $S_{k}$ denotes the Euler characteristic of a Schubert arrangement with $k$ divisors. Hence the first term is given by two copies of \eqref{eq:MLschubert}. This term is the sum of all contributions where $Y_1$ and $Y_2$ are not incident. Furthermore we define $F_{a,b}$ to be the Euler characteristic of the space of incident line pairs $Y_1,Y_2$ with $Y_1$ intersecting $a$ generic lines and $Y_2$ intersecting $b$ generic lines. The three terms in \eqref{eq:grassmannEulerCharIncExc} involving $F$ come from $Y_1$ and $Y_2$ not intersecting $I$, only $Y_1$ intersecting $I$ and only $Y_2$ intersecting $I$, respectively. Finally $G_{ab}$ denotes the Euler characteristic of the space of incident line pairs $Y_1,Y_2$ with $Y_1$ intersecting $a$ generic lines, $Y_2$ intersecting $b$ generic lines, and both $Y_1$ and $Y_2$ intersecting the line $I$. 

Since a line cannot intersect more than four generic lines, we have $F_{a,b}=0$ if $a\geq 5$ or $b\geq 5$ and similarly $G_{ab}=0$ if $a\geq 4$ or $b\geq 4$. The problem is thus reduced to a finite number of Euler characteristic computations. By projecting onto one of the lines in each case, we find the entries $F_{a,b}$ for $0\leq a,b \leq 4$ and $G_{a,b}$ for $0\leq a,b \leq 3$:
\begin{equation}
    F=\begin{pmatrix}
        30 & 25 & 20 & 10 & 10 \\
        25 & 20 & 16 & 8 & 8 \\
        20 & 16 & 10 & 8 & 4 \\
        10 & 8 & 8 & 0 & 4 \\
        10 & 8 & 4 & 4 & 0
    \end{pmatrix}, \qquad 
    G=\begin{pmatrix}
        21 & 16 & 8 & 8  \\
        16 & 12 & 6 & 6  \\
        8 & 6 & 2 & 4  \\
        8 & 6 & 4 & 0 
    \end{pmatrix}.
\end{equation}
By plugging these into \eqref{eq:grassmannEulerCharIncExc} we recover \eqref{eq:m1m2b}.

\subsection{Proof of Theorem \ref{thm:eulerCharRelsDimReg}}
\label{app:proofEulerCharRelsDimReg}

We now relate the Euler characteristics of the arrangements $\widetilde{\mathbb{U}}_x,\widetilde{\mathbb{T}}_x,\widetilde{\mathbb{S}}_x,\mathbb{V}_x,\mathbb{W}_x$ in the dimensionally regulated setting. The proof of the first equality in \eqref{eq:eulerCharRelsDimReg} is  analogous to that of the first relation in \eqref{eq:eulerCharRelations}. The fourth equality was already established in Theorem \ref{th:eulerCharRelations}. Also the third equality already follows from the proof of Theorem \ref{th:eulerCharRelations}
 in Appendix \ref{app:proofEulerCharRels}.

We are hence left to prove the equality $|\chi(\widetilde{\mathbb{T}}_x)|=|\chi(\widetilde{\mathbb{S}}_x)|$. To this end we define
    \begin{equation}
        \pi : \widetilde{\mathbb{T}}_x \rightarrow \left(\PP^{m-1}\times \mathbb{C}^{d\times \ell} \right)\setminus V(a_1\cdots a_m) , \quad (a,Y,Z)\mapsto (a,Y) \,,
    \end{equation}
    and we consider the fibers
    \begin{equation}
        \pi^{-1}(a,Y)\,=\,\left\{Z\in \mathbb{C}^{\frac{\ell(\ell+1)}{2}}\,\middle|\, \det Z\neq 0 \,\,\text{ and }\,\, \widetilde{\mathcal{L}}(a,Y,Z)\neq 0 \right\}.
    \end{equation} 
    The strategy is the same as in the proof of Theorem \ref{th:eulerCharRelations}. We will show that the Euler characteristic of the fibers over points with $\mathcal{L}(a,Y)=0$ or $\mathcal{U}(a)=0$ vanishes and takes the form of a constant sign over other points. This establishes the claimed result by \eqref{eq:eulerCharFibration}.
    
    First, consider fibers over points $(a,Y)$ with $\mathcal{L}(a,Y)=0$. In light of \eqref{eq:dimRegAggProp}, we have
    \begin{equation}
        \pi^{-1}(a,Y)\,\,=\,\, \mathbb{C}^{\frac{\ell(\ell+1)}{2}}\setminus V(\det Z  \tr(ZQ(a))) \,.
    \end{equation}
    Since both $\det Z$ and $\tr(ZQ(a))$ are homogeneous polynomials in the entries of 
    the matrix $Z$, the hypersurfaces in $\mathbb{C}^{\frac{\ell(\ell+1)}{2}}$ defined by them (as well as their intersection) are contractible and we can conclude that $\chi(\pi^{-1}(a,Y))=0$ for $(a,Y)$ with $\mathcal{L}(a,Y)=0$. 
    
    Next let us consider fibers over points with $\mathcal{U}(a)=0$. We may assume that $\mathcal{L}(a,Y)\neq 0$, without loss of generality. If $Q(a)=0$, then $\pi^{-1}(a,Y)$ is the complement of the contractible hypersurface $\det Z=0$ and hence has vanishing Euler characteristic. We may hence further assume that $Q(a)\neq 0$. Now using the inclusion-exclusion property and the fact that the hypersurfaces $\det Z=0$ and $\mathcal{L}(a,Y)+\tr(ZQ(a))=0$ are contractible we find
    \begin{equation}
    \label{eq:SfiberEulerChar}
        \chi(\pi^{-1}(a,Y))=\chi\left(\left\{Z\in \mathbb{C}^{\frac{\ell(\ell+1)}{2}}\,\middle|\, \det Z=0 \text{ and } \mathcal{L}(a,Y)+\tr(ZQ(a))=0 \right\}\right)-1 .
    \end{equation}
    
    Let $r=\dim \mathrm{Ker}\, Q(a)$, which satisfies $0\!<\!r\!<\!\ell$ by assumption. 
    Fix an invertible~matrix $G$ whose last $r$ columns are a basis for $\mathrm{Ker}\, Q(a)$. By changing variables $Z\rightarrow GZG^T$, we can write, without loss of generality,
    $\,   Q(a)= \left(\begin{smallmatrix}
             Q' & 0 \\ 0 & 0 
        \end{smallmatrix}\right) $. Here
         $Q'$ is a symmetric $(\ell-r)\times (\ell-r)$ matrix. 
    Consider the parametrization
    $\,
        Z= \left( \begin{smallmatrix}
            A & B \\ B^T & K 
        \end{smallmatrix}\right), $
    with $A$ a symmetric $(\ell-r)\times (\ell-r)$ matrix, $B$ an $(\ell-r)\times r$ matrix and $K$ a symmetric $r\times r$ matrix. Note that $\tr(ZQ(a))=\tr(AQ')$. Define a family of maps $F_t$ for $t\in [0,1]$, which act on the entries of $Z$ as $F_t(A,B,K)=(A,(1-t)B,(1-t)^2K)$. This 
     defines a deformation retraction of the space on the right hand side of \eqref{eq:SfiberEulerChar} onto the affine hyperplane
    \begin{equation}
        \left\{ A\in \mathbb{C}^{\frac{(\ell-r)(\ell-r+1)}{2}}\,\middle|\, \mathcal{L}(a,Y)+\tr(AQ')=0\right\} .
    \end{equation}
    Since this is contractible, we conclude that $\chi(\pi^{-1}(a,Y))=0$ for all $(a,Y)$ with $\mathcal{U}(a)=0$.
    
    Finally let us consider the fibers over points $(a,Y)$ with $\mathcal{U}(a)\mathcal{L}(a,Y)\neq 0$. By using the inclusion-exclusion property as above, and by changing variables, we can write 
    \begin{equation}
    \label{eq:SfiberEulerChar2}
        \chi(\pi^{-1}(a,Y))\,\,=\,\,\chi\left(\left\{Z\in \mathbb{C}^{\frac{\ell(\ell+1)}{2}}\,\middle|\,\det Z=0 \text{ and } \tr(Z)=1 \right\} \right)-1.
    \end{equation}
    The group $\mathrm{SO}(\ell,\mathbb{C})$ acts on the space on the right hand side of \eqref{eq:SfiberEulerChar2} by conjugation. The maximal torus of $\mathrm{SO}(\ell,\mathbb{C})$ can be represented by block diagonal matrices of the form
    \begin{equation}
        R=\mbox{\small \(\begin{pmatrix}
            R_1 & & \\ & \ddots & \\ & & R_{\ell/2} 
        \end{pmatrix} \) }
        \text{ for $\ell$ even,} \quad  \text{or} \quad
        R=\mbox{\small \(\begin{pmatrix}
            R_1 & & &\\ & \ddots & &\\ & & R_{(\ell-1)/2} & \\ &&& 1
        \end{pmatrix}\)}
        \text{ for $\ell$ odd},
    \end{equation}
    where the $R_i\in \mathrm{SO}(2,\mathbb{C})$ are $2\times 2$ rotation matrices:
    \begin{equation}
        R_i=\begin{pmatrix}
            a_i & -b_i \\ b_i & a_i
        \end{pmatrix}, \quad \text{with} \quad a_i^2+b_i^2=1 .
    \end{equation}
    We can now compute the right hand side of \eqref{eq:SfiberEulerChar2} by using the localization formula \eqref{eq:eulerCharLocalization}. Any fixed point of the torus action takes the form
    \begin{equation}
        Z=\mbox{\small \(\begin{pmatrix}
            z_1 I_{2\times 2} & & \\ & \ddots & \\ & & z_{\ell/2}I_{2\times 2}
        \end{pmatrix} \)}
        \quad \text{or} \quad 
        Z=\mbox{\small \(\begin{pmatrix}
            z_1I_{2\times 2}  & & &\\ & \ddots & &\\ & & z_{(\ell-1)/2}I_{2\times 2} & \\ & & & z_{(\ell+1)/2}
        \end{pmatrix}\)},
    \end{equation}
    for even and odd $\ell$, respectively, and for some $z_1,\dots ,z_{\lceil \ell/2\rceil}$. We hence have (after rescaling)
    \begin{equation}
        \chi(\pi^{-1}(a,Y))=\chi\left(\{z\in \mathbb{C}^{\lceil \ell/2\rceil}\,|\, z_1+\dots +z_{\lceil \ell/2\rceil}=1 \text{ and } z_1\dots z_{\lceil \ell/2\rceil}=0 \}\right)-1 .
    \end{equation}
    The Euler characteristic on the right hand side evaluates to $1+(-1)^{\lceil \ell/2\rceil}$, leaving us with
    \begin{equation}
        \chi(\pi^{-1}(a,Y))=(-1)^{\lceil \ell/2\rceil}=(-1)^{\frac{\ell(\ell+1)}{2}} .
    \end{equation}
    By applying \eqref{eq:eulerCharFibration} we have hence established $|\chi(\widetilde{\mathbb{T}}_x)|=|\chi(\widetilde{\mathbb{S}}_x)|$, which concludes the proof.

\section{Testing Finiteness of a Morphism}
\label{app:checkingFiniteness}

In this appendix we will derive the Gröbner basis check of finiteness stated in Section \ref{sec:finiteMorphisms}. Our starting point is an algebraic characterization of finiteness, which (for morphisms of the form \eqref{eq:embeddingMap}), is equivalent to the properness definition given in the main text.

To state the algebraic characterization let us first introduce the \emph{coordinate rings} $\CC[\mathbb{F}_x]$ and $\CC[(\CC^*)^m]$ of the varieties $\mathbb{F}_x$ and $(\CC^*)^m$. These are the rings of rational functions that are 
regular on the variety. We can represent them as quotients of polynomial rings:
\begin{equation}
\begin{split}
    R_1&:=\CC[\mathbb{F}_x]=\CC[y_0,y_1,\dots ,y_n]/\langle 1-y_0f_1(y)\cdots f_m(y)\rangle, \\
    R_2&:=\CC[(\CC^*)^m] = \CC[z_0,z_1,\dots ,z_m]/\langle 1-z_0z_1\cdots z_m\rangle.
\end{split}
\end{equation}

The map $\phi$  in \eqref{eq:embeddingMap}
induces a ring homomorphism 
\begin{equation}
    \phi^*:R_2 \rightarrow  R_1, \quad (\phi^*(p))(y)=p(\phi(y)).
\end{equation}
Using this homomorphism, we can view $R_1$ as a module over $R_2$ with multiplication
\begin{equation}
    (p\cdot q)(y)=p(\phi(y))q(y),
\end{equation}
where $p\in R_2$ and $q\in R_1$. With this setup, the morphism $\phi$ is \emph{finite} if and only if the module $R_1$ is finitely generated over $R_2$ \cite[Theorem 28.5.2]{vakilRisingSea}. One can reformulate this as every coordinate $y_i$ on $\mathbb{F}_x$ being \emph{integral} over $\phi^*R_2$, see e.g., \cite[\S 5]{atiyahMacdonaldCommAlg}. This means that 
\begin{equation}
    y_i^{d_i}+a_{d_i-1}(\phi(y))y_i^{d_i-1}+\dots +a_1(\phi(y))y_i+a_0(\phi(y))=0 \quad \text{in} \quad R_1,
\end{equation}
for some $d_i\in \mathbb{Z}_{>0}$ and $a_0,a_1,\dots ,a_{d_i-1}\in R_2$, for every $i=0,\dots ,n$. This is equivalent to 
\begin{equation}
    y_i^{d_i}+a_{d_i-1}(z)y_i^{d_i-1}+\dots +a_1(z)y_i+a_0(z)\,\,\in\,\, J_i\,:=\,J\cap \CC[z,y_i],
\end{equation}
\begin{equation}
\!\!\! {\rm with} \qquad    J=\langle z_1-f_1(y),\dots ,z_m-f_m(y),z_0-y_0, 1-y_0f_1(y)\cdots f_m(y) \rangle \subset \CC[y,z] \,.
\end{equation}
This is equivalent to the statement in Section \ref{sec:finiteMorphisms}. To see this note that the integrality property is trivial for $i=0$, since $y_0-z_0\in J_0$. We can hence eliminate $y_0$ from the ideal. This leads to the ideal $I$ in \eqref{eq:finitenessIdeal} and its elimination ideals in \eqref{eq:finitenessElimIdeal}. The integrality properties hence lead precisely to the monic polynomials mentioned in the main text.

\end{appendix}

\acknowledgments

We thank Iris Bree, Giulio Crisanti, Madeleine Goertz, Ben Hollering, Andrew McLeod, Cathrin Semper and Simon Telen for helpful discussions. We 
especially thank Ben Hollering for assistance with the computations in Table \ref{tab:MLdegvalues}, and Giulio Crisanti for providing us with the computation of \eqref{eq:eulerDiscTwoProps}. Furthermore we are grateful to Andrew McLeod, Cathrin Semper and Simon Telen for helpful comments on an earlier version of this manuscript. We acknowledge the use of GPT Codex models 5.6/6.0/6.2 (OpenAI) in the development and review of some of the arguments in the paper, as well as for exploratory calculations.
 Our research was supported by the European Research Council through the synergy grant UNIVERSE+, 101118787.
$\!\!$ \begin{scriptsize}Views~and~opinions expressed
are however those of the authors only and do not necessarily reflect those of the European Union or the 
European
Research Council Executive Agency. Neither the European Union nor the granting authority
can be held responsible for them.
\end{scriptsize}

\bibliographystyle{JHEP}
\bibliography{biblio.bib}

\end{document}